\documentclass[]{pasj02}%\draft
\usepackage[switch,mathlines]{lineno} % add line number to manuscript
\usepackage{xcolor}
\jyear{2024}
\Received{}%{yyyy/mm/dd}
\Accepted{}%{yyyy/mm/dd}
\def\be{\begin{equation}}\def\ee{\end{equation}}  
  
        \def\htwo{H$_2$}      \def\kms{km s$^{-1}$}       
 \def\htwo{H$_2$}       \def\epc{{\rm \ pc} }   \def\apj{ApJ} \def\aap{A\&A} \def\mnras{MNRAS} \def\pasj{PASJ} \def\aj{AJ}   \def\log{{\rm log}}       
\def\Msun{M_{\odot \hskip-4.8pt \bullet}}  
\def\Lsun{L_{\odot \hskip-4.8pt \bullet}}        
\def\kms{km s$^{-1}$}           \def\log{{\rm log}}
    \def\kpc{{\rm kpc}} \def\bc{\begin{center}}\def\ec{\end{center}} 
  \def\kpc{{\rm kpc}} 
  
 \def\x{\times}          
\def\Te{T_{\rm e}}\def\({\left(} \def\){\right)}\def\[{\left[} \def\]{\right]}       
\def\red{} 
\def\ss{\subsection}

\def\cs{CS (2--1)~}

\def\G02{G+0.02-0.02+100}

\def\ekpc{{\rm kpc}}

 \def\lw{\linewidth}
 \def\be{\begin{equation}} \def\ee{\end{equation}}
 \def\nH2{n_{\rm H_2}}
 \def\epc{{\rm pc}} 
  
 \def\h40{H40$\alpha$} 
\def\lw{\linewidth}
\def\Te{T_{\rm e}}

\def\e6{\times 10^6} \def\e7{\times 10^7}

\def\Te{T_{\rm e}} 
\def\Te{T_{\rm e}}

\def\be{\begin{equation}}\def\ee{\end{equation}}
 \def\Msun{M_\odot}   
     
      \def\kms{km s$^{-1}$}    
  \def\htwo{H$_2$}           \def\epc{{\rm pc} } 
 \def\apj{ApJ} \def\aap{AA} \def\mnras{MNRAS} \def\pasj{PASJ} \def\aj{AJ}
 
 \def\log{{\rm log}}

\def\Msun{M_{\odot \hskip-5.2pt \bullet}}    \def\kms{km s$^{-1}$}          
 
\def\log{{\rm log}}

\def\kpc{{\rm kpc}}
\def\bc{\begin{center}}\def\ec{\end{center}}

 \def\kpc{{\rm kpc}}

\def\HII{H{\sc II} }

\def\Jbeam{Jy~beam$^{-1}$}
\def\epc{~{\rm pc}~}
 \def\hs{\hskip}

\def\Ics{I_{\rm CS.integ.int.}}
 
\def\excsunit{{\rm H_2 ~cm^{-2} (K~km~s^{-1})^{-1}}} 

\def\hcop{HCO$^+$}
\def\usfr{$\Msun~{\rm kpc^{-2}~yr^{-1}}$}
\def\usigma{$\Msun ~\epc^{-2}$} 
\begin{document} 
\title{\red{The 3-mm continuum-to-molecular line intensity relation in the Galactic Center with new insights into the star formation law by ACES (ALMA CMZ Exploration Survey)} }
%%%%%%%%%%%%%%%%%%%%%%   
		
	\def\afmark{\altaffilmark}		
	\def\aftext{\altaffiltext} 	
	\def\scr{\scriptsize}  	
	\author{		
	%%%%%%%%%%%%%%%%%%%%%%%%%%%%%%%%%%%%%%%%	
	Yoshiaki \textsc{Sofue},\afmark{1}\orcid{0000-0002-4268-6499}\email{sofue@ioa.s.u-tokyo.ac.jp}\aftext{1}{Institute of Astronomy, The University of Tokyo, Mitaka, Tokyo 181-0015, Japan} 
	%E-mail: sofue@ioa.s.u-tokyo.ac.jp %%%%%%%%%%%%%%%%%%%%%%%%%%%%%%%%%%%%%%%%	
	%%%% ACES PI, CoI, WP Leads %%%%%%%%%%%%	
	%%%%%%%%%%%%%%%%%%%%%%%%%%%%%%%%%%%%%%%%	
	\orcid{0000-0001-6353-0170}{Steven~N. \textsc{Longmore}},\afmark{2,3} 
    \aftext{2}{Astrophysics Research Institute, Liverpool John Moores University, IC2, Liverpool Science Park, 146 Brownlow Hill, Liverpool L3 5RF, UK}	
	\aftext{3}{CCosmic Origins Of Life (COOL) , https://coolresearch.io} 
	% s.n.longmore@ljmu.ac.uk	
	%-----------------------------------------	
	\orcid{0000-0001-7330-8856}{Daniel \textsc{Walker}},\afmark{4} 
    \aftext{4}{UK ALMA Regional Centre Node, Jodrell Bank Centre for Astrophysics, Oxford Road, The University of Manchester, Manchester M13 9PL, United Kingdom} 
	%danielwalker274@gmail.com	
	%-----------------------------------------	
	\orcid{0000-0001-6431-9633}{Adam \textsc{Ginsburg}},\afmark{5} 
    \aftext{5}{Department of Astronomy, University of Florida, P.O. Box 112055, Gainesville, FL 32611, USA}	
	%adam.g.ginsburg@gmail.com	
	%-----------------------------------------	
	\orcid{0000-0001-9656-7682}{Jonathan D. \textsc{Henshaw}},\afmark{2,6} 
    \aftext{6}{Max Planck Institute for Astronomy, K\"{o}nigstuhl 17, D-69117 Heidelberg, Germany}	
	%jonathan.d.henshaw@gmail.com	
	%-----------------------------------------	
	\orcid{0000-0001-8135-6612}{John \textsc{Bally}},\afmark{7} 
    \aftext{7}{Center for Astrophysics and Space Astronomy; Department of Astrophysical and Planetary Sciences; University of Colorado, Boulder, CO 80389, USA}	
	%john.bally@colorado.edu	
	%-----------------------------------------	
	\orcid{0000-0003-0410-4504}{Ashley T. \textsc{Barnes}},\afmark{8} 
    \aftext{8}{European Southern Observatory (ESO), Karl-Schwarzschild-Strasse 2, D-85748 Garching, Germany}	
	%ashleybarnes.astro@gmail.com	
	%-----------------------------------------	
	\orcid{0000-0002-6073-9320}{Cara \textsc{Battersby}},\afmark{9} 
    \aftext{9}{Department of Physics, University of Connecticut, 196A Auditorium Road, Unit 3046, Storrs, CT 06269, USA}	
	%cara.battersby@uconn.edu	
	%-----------------------------------------	
	\orcid{0000-0001-8064-6394}{Laura \textsc{Colzi}},\afmark{10} 
    \aftext{10}{Centro de Astrobiolog{\'\i}a (CAB), CSIC-INTA, Carretera de Ajalvir km 4, Torrej{\'o}n de Ardoz, 28850 Madrid, Spain}	
	% lcolzi@cab.inta-csic.es	
	%-----------------------------------------	
	%Paul \textsc{Ho},\afmark{11} \aftext{11}{Inst. of Astron. and Astrophys., Academia Sinica, AS/NTU Astronomy-Mathematics Building,  Roosevelt Rd, Taipei 10617, Taiwan}	\orcid{0000-0002-3412-4306}		
	%-----------------------------------------	
	%Izaskun \textsc{Jimenez}-\textsc{Serra},\afmark{10} %\aftext{WP3}{WP3 CO PI}\orcid{0000-0003-4493-8714}	
	%ijimenez@cab.inta-csic.es	
    %------------------------------
	%Elizabeth \textsc{Mills},\afmark{12} \aftext{12}{Department of Physics and Astronomy, University of Kansas, 1251 Wescoe Hall Drive, Lawrence, KS 66045, USA}	\orcid{0000-0001-8782-1992}		
	%-----------------------------------------	
	%\orcid{0000-0002-6362-8159}Maya~A. \textsc{Petkova},\afmark{13} \aftext{13}{Space, Earth and Environment Department, Chalmers University of Technology, SE-412 96 Gothenburg, Sweden}	
	%maya.petkova28@gmail.com	
	%-----------------------------------------	
%	\orcid{0000-0001-6113-6241}{Mattia~C. \textsc{Sormani}},\afmark{14} \aftext{14}{Como Lake centre for AstroPhysics (CLAP), DiSAT, Universit{\`a} dell'Insubria, via Valleggio 11, 22100 Como, Italy}	
	%mattia.sormani@alumni.sns.it	
	%-----------------------------------------	
	\orcid{https://orcid.org/0009-0002-7459-4174}Jennifer \textsc{Wallace},\afmark{9} 
	%jennifer.2.wallace@uconn.edu
	%-----------------------------------------	
	%\orcid{0000-0002-9483-7164}Robin~G. \textsc{Tress},\afmark{15} \aftext{15}{ Institute of Physics, Laboratory for Galaxy Evolution and Spectral Modelling, EPFL, Observatoire de Sauverny, Chemin Pegasi 51, 1290 Versoix, Switzerland}	
	%%%%%%%%%%%%%%%%%%%%%%%%%%%%%%%%%%%%%%%%%%%	
	%%%%%%%%%%% ACES members %%%%%%%%%%%%%%%%%%	
	%%%%%%%%%%%%%%%%%%%%%%%%%%%%%%%%%%%%%%%%%%%	
	%------------------------------
	\orcid{0000-0003-3341-6144}{Jairo  \textsc{Armijos-Abenda\~no}},\afmark{11}
    \aftext{11}{Observatorio Astron\'omico de Quito, Observatorio Nacional, Escuela Polit\'ecnica Nacional, Interior del Parque La Alameda, 170136, Quito, Ecuador}	
	%jarmijos090@gmail.com 
    %--------------------------------
	% asanchez@ice.csic.es	
	%---------------------------	
	%\orcid{0000-0002-6398-7530}{N. \textsc{Bijas}},\afmark{36} \aftext{36}{Jodrell Bank Centre for Astrophysics, School of Physics and Astronomy, The University of Manchester, Manchester M13 9PL, UK.} 
	%bijasthejas@gmail.com	
	%-----------------------------------------	
	\orcid{0000-0002-0533-8575}{Nazar \textsc{Budaiev}},\afmark{5} 
	% nbudaiev@ufl.edu	
	%---------------------------	
	\orcid{0009-0004-0685-7678}{Rojita \textsc{Buddhacharya}},\afmark{2, 12} 
    \aftext{12}{Center for Astrophysics $\vert$ Harvard \& Smithsonian, 60 Garden Street, Cambridge, MA, 02138, USA}	
	%rojita.buddhacharya@cfa.harvard.edu	
	\orcid{0000-0001-0000-0000}{Rei \textsc{Enokiya}},\afmark{13}
    \aftext{13}{National Astronomical Observatory of Japan, 2-21-1 Osawa, Mitaka, Tokyo 181-8588, Japan}	
	% enokiya@a.phys.nagoya-u.ac.jp	
	%----------------------------------- 
	\orcid{0009-0004-0121-1560}{Christoph Federrath},\afmark{14}\aftext{14}{Research School of Astronomy and Astrophysics, Australian National University, Canberra, ACT2611, Australia}	
	%christoph.federrath@anu.edu.au	
	%-----------------------------------------	
	\orcid{0009-0004-0121-1560}{Zi-Xuan \textsc{Feng}},
    \afmark{15,16}
	\aftext{15}{Como Lake centre for AstroPhysics (CLAP), DiSAT, Universit{\`a} dell'Insubria, via Valleggio 11, 22100 Como, Italy}	
    \aftext{16}{Universit\"{a}t Heidelberg, Zentrum f\"{u}r Astronomie, Institut f\"{u}r Theoretische Astrophysik, Albert-Ueberle-Str.\ 2, 69120 Heidelberg, Germany}	
	% fengyzu@163.com zixuan.feng@uninsubria.it	
	%-----------------------------------------	
	\orcid{0000-0002-8586-6721}{Pablo \textsc{Garc\'ia}},\afmark{17} 
	\aftext{17}{Departamento de Astronom\'ia, Universidad de Concepci\'on, Casilla 160-C, 4030000 Concepci\'on, Chile}	
    %pgarcia@astro-udec.cl	
    %--------------------------------------
	\orcid{0000-0000-0000-0000}{Simon C. O. Glover},\afmark{16} 
    %glover@uni-heidelberg.de
    %--------------------------------------
	%\author[0000-0002-5811-0136]{Dylan M. Par\'e}	
	%\affiliation{Joint ALMA Observatory, Alonso de Cordova 3107, Vitacura, Casilla 19001, Santiago de Chile, Chile}	
	%\affiliation{National Radio Astronomy Observatory, 520 Edgemont Road, Charlottesville, VA 22903, USA}	
	%-----------------------------------------	
	%\orcid{0000-0002-9409-8322}{Karl \textsc{Fiteni}},\afmark{15,32},\aftext{32}{Institute of Space Sciences \& Astronomy, University of Malta, Msida MSD 2080, Malta}	
	%karl.fiteni.12@um.edu.mt 
	%-----------------------------------------	
	\orcid{0000-0003-0980-6871}{Katarzyna M. \textsc{Dutkowska}},\afmark{18,19},\aftext{18}{Transdisciplinary Research Area (TRA) ‘Matter’ - Hertz Chair for Astrochemistry,  Universit\"{a}t Bonn, Am Propsthof 49, 53121 Bonn, Germany}\aftext{19}{Leiden Observatory, Leiden University, P.O. Box 9513, 2300 RA Leiden, The Netherlands}	
	%katarzynadutkowska@protonmail.ch	
	%-----------------------------------------	
	%\orcid{0000-0002-8966-9856}{Yasuo \textsc{Fukui}},\afmark{20},\aftext{20}{Department of Physics, Nagoya University, Chikusa-ku, Nagoya 464-8602, Japan}	
	%-----------------------------------------	
	\orcid{0000-0002-1313-429X}{Savannah \textsc{Gramze}},\afmark{5} 
	%savannahgramze@ufl.edu	
	%-----------------------------------------	
	%Andres \textsc{Guzman},\afmark{23},\aftext{23}{Joint ALMA Observatory, Alonso de Cordova 3107, Vitacura 763-0355, Santiago de Chile, Chile}	
	%-----------------------------------------	
	\orcid{0000-0002-7495-4005}{Christian \textsc{Henkel}},\afmark{19} 
    \aftext{19}{MPIfR, Auf dem H\"ugel 69, Bonn, Germany}	
	%chenkel@mpifr-bonn.mpg.de	
	%-----------------------------------------	
	\orcid{0000-0001-9155-3978}{Pei-Ying \textsc{Hsieh}},\afmark{13}
	%pei-ying.hsieh@nao.ac.jp	
	%-----------------------------------------	
	%\orcid{0000-0001-5950-1932}{Fengwei \textsc{Xu}},\afmark{6} 
	%-----------------------------------------	
	Yue \textsc{Hu},\afmark{20}
    \aftext{20}{Cahill Center for Astronomy and Astrophysics, California Institute of Technology, Pasadena, CA 91125, USA}\orcid{0000-0002-8455-0805}	
	% yuehu@ias.edu	
	%\orcid{0000-0003-4140-5138}{Katharina \textsc{Immer}},\afmark{8} 
	%-----------------------------------------	
	%\orcid{0000-0002-9255-4742}{Yuhei \textsc{Iwata}},\afmark{26,27},\aftext{26}{Mizusawa VLBI Observatory, National Astronomical Observatory of Japan, 2-12 Hoshigaoka, Mizusawa, Oshu, Iwate 023-0861, Japan}\aftext{27}{Astronomical Science Program, Graduate Institute for Advanced Studies, SOKENDAI, 2-21-1 Osawa, Mitaka, Tokyo, 181-8588, Japan}	
	%yuhei.iwata@nao.ac.jp	
	%-----------------------------------------	
	%\orcid{0000-0003-0416-4830}{Desmond \textsc{Jeff}},\afmark{6,28},\aftext{28}{National Radio Astronomy Observatory, 520 Edgemont Road, Charlottesville, VA 22903, USA}	
	%-----------------------------------------	
	Ralf S.\ \textsc{Klessen},\afmark{16,21}
    %\aftext{16}{Universit\"{a}t Heidelberg, Zentrum f\"{u}r Astronomie, Institut f\"{u}r Theoretische Astrophysik, Albert-Ueberle-Str.\ 2, 69120 Heidelberg, Germany}
    \aftext{21}{Universit\"{a}t Heidelberg, Interdisziplin\"{a}res Zentrum f\"{u}r Wissenschaftliches Rechnen, Im Neuenheimer Feld 225, 69120 Heidelberg, Germany} \orcid{0000-0002-0560-3172}	
	%klessen@uni-heidelberg.de	 
	%-----------------------------------------	
	Janik \textsc{Karoly},\afmark{22}
    \aftext{22}{Department of Physics and Astronomy, University College London, Gower Street, London WC1E 6BT, UK}\orcid{0000-0001-5996-3600} %j.karoly@ucl.ac.uk	
    %------------------------------------
	Kotaro \textsc{Kohno},\afmark{1}
    \orcid{0000-0002-4052-2394}	
	%kkohno@ioa.s.u-tokyo.ac.jp	
	%-----------------------------------------	
	%\orcid{0000-0002-8804-0212}J.~M.~Diederik \textsc{Kruijssen},\afmark{50},\aftext{50}{Cosmic Origins Of Life (COOL) , https://coolresearch.io}
	%kruijssen@coolresearch.io	
	%-----------------------------------------	
	%Mark R. \textsc{Krumholz},\afmark{33},\aftext{33}{Research School of Astronomy and Astrophysics, Australian National University, Cotter Road, Weston ACT 2611, Australia}\orcid{0000-0003-3893-854X}	
	%-----------------------------------------	
	\orcid{0000-0002-5776-9473}{Dani \textsc{Lipman}},\afmark{9} 
	% dani.lipman@uconn.edu	
	%---------------------------	
	\orcid{0000-0002-0500-4700}{Dariusz C. Lis},\afmark{23} 
    \aftext{23}{Jet Propulsion Laboratory, California Institute of Technology, 4800 Oak Grove Drive, Pasadena, CA 91109, USA}	
	% dclis@jpl.nasa.gov	
	%-----------------------------	
	%\orcid{0000-0002-3078-9482}{\'Alvaro S\'anchez-Monge},\afmark{24,25} \aftext{24}{Institut de Ci\`encies de l'Espai (ICE), CSIC, Campus UAB, Carrer de Can Magrans s/n, E-08193, Bellaterra, Barcelona, Spain}	
	%\aftext{25}{Institut d'Estudis Espacials de Catalunya (IEEC), E-08860, Castelldefels, Barcelona, Spain}	
	%-----------------------------------------	
	Xing \textsc{Lu},\afmark{29} \aftext{29}{Shanghai Astronomical Observatory, Chinese Academy of Sciences, 80 Nandan Road, Shanghai 200030, P.\ R.\ China} \orcid{0000-0003-2619-9305}	
	%xinglv.nju@gmail.com
    %----------------------------------------	
	Mark~R. \textsc{Morris},\afmark{24} 
    \aftext{24}{Department of Physics and Astronomy, University of California, Los Angeles, CA 90095, USA} \orcid{0000-0002-6753-2066} 	
	%-----------------------------------------	
	Francisco \textsc{Nogueras-Lara},\afmark{25} 
    \aftext{25}{Instituto de Astrof\'isica de Andaluc\'ia (CSIC), Glorieta de la Astronom\'ia s/n, E-18008 Granada, Spain} \orcid{0000-0002-6379-7593}	
	%% fnogueras@iaa.es %%francisco.nogueraslara@eso.org	
	%-----------------------------------------	
	%\orcid{0000-0002-0000-0000}Cornelia C. \textsc{Lang},\afmark{51},\aftext{51}{Department of Physics \& Astronomy, 703 Van Allen Hall, University of Iowa, Iowa City, IA 52242, USA}	
	%-----------------------------------------	
	%\orcid{0000-0000-0000-0000}Mairi \textsc{Nonhebel},\afmark{9,35},\aftext{35}{SUPA,School of Physics and Astronomy, University of St. Andrews, North Haugh, St. Andrews KY16 9SS, UK}	
	%-----------------------------------------	
	\orcid{0000-0001-8224-1956}{J\"urgen \textsc{Ott}},\afmark{26} 
    \aftext{26}{National Radio Astronomy Observatory, P.O. Box O, 1011 Lopezville Road, Socorro, NM 87801, USA} 	
	%-----------------------------------------	
	%Tomoharu \textsc{Oka},\afmark{2}\orcid{0000-0002-5566-0634}\aftext{2}{\scr Department of Physics, Faculty of Science and Technology, Keio University, 3-14-1 Hiyoshi, Yokohama, Kanagawa 223-8522, Japan}, 
	%tomo@phys.keio.ac.jp	
	%-----------------------------------------	
	%\orcid{0000-0002-5811-0136}{Dylan M. Par\'e},\afmark{30,31} \aftext{30}{Joint ALMA Observatory, Alonso de Cordova 3107, Vitacura, Casilla 19001, Santiago de Chile, Chile}	
	%\aftext{31}{National Radio Astronomy Observatory, 520 Edgemont Road, Charlottesville, VA 22903, USA}	
	%dylanpare@gmail.com	
	%-----------------------------------------	
	%\orcid{0000-0002-3972-1978}{Jaime~E. \textsc{Pineda}},\afmark{32} \aftext{32}{MPI for Extraterrestrial Physics, Giessenbachstr. 1, D-85748, Garching, Germany}	
	%jaime.e.pineda@gmail.com	
	%-----------------------------------------	
	%\orcid{0000-0001-9281-2919}{Sergio \textsc{Mart\'in}},\afmark{38,39},\aftext{38}{European Southern Observatory, Alonso de C\'ordova, 3107, Vitacura, Santiago 763-0355, Chile}\aftext{39}{Joint ALMA Observatory, Alonso de C\'ordova, 3107, Vitacura, Santiago 763-0355, Chile}	
	%smartin@eso.org	
	%-----------------------------------------	
	%\orcid{0009-0009-5346-7329}{Miguel Angel \textsc{Requena-Torres}},\afmark{40},\aftext{40}{Department of Physics, Astronomy, and Geosciences, Towson University, Towson, MD 21252, USA} 
	%ma.requena.torres@gmail.com	
	%-----------------------------------------	
	\orcid{0000-0001-5389-0535}{Denise \textsc{Riquelme-V\'asquez}},\afmark{27} 
    \aftext{27}{Departamento de Astronom\'ia, Universidad de La Serena, Ra\'ul Bitr\'an 1305, La Serena, Chile}	
	%-----------------------------------------	
	\orcid{0000-0002-2887-5859}{V{\'\i}ctor M. \textsc{Rivilla}},\afmark{10} 
	%vrivilla@cab.inta-csic.es	
	%-----------------------------------------	
	Howard A.~\textsc{Smith},\afmark{12} %{Center for Astrophysics $\vert$ Harvard \& Smithsonian, 60 Garden Street, Cambridge, MA, 02138, USA}, 	
	%hsmith@cfa.harvard.edu	
	%-----------------------------------------	
	%\orcid{0000-0003-3341-6144}{Jairo \textsc{Armijos-Abenda\~no}},
    %\afmark{33} \aftext{33}{Observatorio Astron\'omico de Quito, Observatorio Nacional, Escuela Polit\'ecnica Nacional, Interior del Parque La Alameda, 170403, Quito, Ecuador}	
	%-----------------------------------------	
	%\orcid{0000-0002-3941-0360}{Miriam \textsc{G. Santa-Maria}},\afmark{6},	
	%miriam.garcias01@gmail.com	
	%-----------------------------------------	
	%Tabassum S \textsc{Tanvir},\afmark{44},\aftext{44}{Department of Physics and Astronomy, Iowa State University, 2323 Osborn Drive, Ames, IA 50010, USA} \orcid{0000-0002-0862-0701}	
	%  -----------------------------------------	
	%\orcid{0000-0003-1841-2241}Volker \textsc{Tolls},\afmark{31},	
	%vtolls@cfa.harvard.edu	
	%  -----------------------------------------	
	%\orcid{0000-0000-0000-0000}Zi-Xuan \textsc{Feng},\afmark{14},	
	% zixuan.feng@uninsubria.it	
	%-----------------------------------------	
	%\orcid{0009-0008-2210-4931}{Marco \textsc{Donati}},\afmark{14} 
	%------------------------------------------	
	%\orcid{0000-0000-0000-0000}
    {Tsutomu \textsc{Takamiya}},\afmark{1} 
	%Tsutomu Takamiya <ttakamiya@gmail.com
    %---------------------------------
	\orcid{0000-0002-9279-4041}{Q. Daniel \textsc{Wang}},\afmark{28} 
    \aftext{28}{Department of Astronomy, University of Massachusetts, Amherst, MA 01003, USA} 
	%wqd@umass.edu  
	%-----------------------------------------	
	and
    \orcid{0000-0003-2384-6589}{Qizhou Zhang}\afmark{12}%{Center for Astrophysics $\vert$ Harvard \& Smithsonian, 60 Garden Street, Cambridge, MA, 02138, USA}	
	%--------------------------------	
	%%%%%%%%%%%%%%%%%%%%%%%%%%%%%%%%%%%%%	 
    %and  
	%%%%%%%%%%%%%%%%%%%%%%%%%%%%%%%%%%%%%
}  % <=DON'T TOUCH		

%coeditors emails = who shared this draft.

%sofue@ioa.s.u-tokyo.ac.jp 
%grant.tremblay@cfa.harvard.edu 
%adam.g.ginsburg@gmail.com 
%katiesheriff07@gmail.com 
%ajschmie@nrao.edu 
%namiann@gmail.com 
%xingpan1017@gmail.com 
%glover@uni-heidelberg.de  
%kkohno@ioa.s.u-tokyo.ac.jp  
%skomugi@cc.kogakuin.ac.jp 
%fnogueras@iaa.es 
%vrivilla@cab.inta-csic.es 
%asanchez@ice.csic.es 
%ericfuhengliang@gmail.com 
%york378131769@gmail.com 
%qzhang@cfa.harvard.edu 
%chenkel@mpifr-bonn.mpg.de 
%lcolzi@cab.inta-csic.es 
%jonathan.d.henshaw@gmail.com 
%gww16@aber.ac.uk 
%dani.lipman@uconn.edu 
%jennifer.2.wallace@uconn.edu 
%pablo.garcia@nao.cas.cn 
%dcl@caltech.edu 
%savannahgramze@ufl.edu 
%cara.battersby@uconn.edu 
%cu120@uni-heidelberg.de 
%morris@astro.ucla.edu 
%ashleybarnes.astro@gmail.com 
%juergen.a.ott@gmail.com 
%john.bally@colorado.edu 
%wqd@umass.edu 
%hsmith@cfa.harvard.edu 
%denise.riquelme.vasquez@gmail.com 
%enokiya@a.phys.nagoya-u.ac.jp 
%mpound@umd.edu 
%fengyzu@163.com 
%j.karoly@ucl.ac.uk 
%ma.requena.torres@gmail.com 
%rojitabuddhacharya@gmail.com 
%jarmijos090@gmail.com 
%yuehu@caltech.edu
%ttakamiya@gmail.com

%%%%%%%%%%%%%%%%%%%%%%   
%% List of Key Words: https://academic.oup.com/pasj/pages/Pasj_Keywords 
\def\Iff{I_{\rm 93.7~GHz}} \def\Imol{I_{\rm CS}}

\maketitle

\begin{abstract} 
\red{We perform intensity-to-intensity correlation analysis of the 99.0 GHz \h40\ recombination line, 93.7 GHz radio continuum, 98.0 GHz \cs\ line, and the emission measure ($EM$), using data from the ALMA central molecular zone (CMZ) Exploration Survey (ACES).
Showing linearity with $EM$, we use the 93.7 GHz continuum intensity as the measure of free-free emission from HII regions representing star formation rate (SFR).
We construct scatter plots of the Free-free emission-to-\cs\ Molecular line intensity ($\Iff$-to-$\Imol$) Relation (FMR) for the entire CMZ as well as for individual SF regions and representative molecular clouds.
}
The FMR plot is characterized by three branches with different properties: 
(A) The forward FMR branch has a positive power-law index of 2, or $\Iff \propto \Imol^{2.0}$, indicating that the higher the gas column density, the brighter the HII region. 
This index is consistent with the cloud-collision SF triggering.
(B) The inverse FMR branch has a negative index caused by the artifacts of self- and backlight continuum absorption, as well as by the erosion of molecular clouds due to expanding HII regions; and
(C) The basic, non-SF molecular region dominates the CMZ, including 98\% of the molecular mass without HII regions.
\red{We discuss the implications of the forward SFR branch in the context of molecular star-formation relations in the CMZ and the Schmidt-Kennicutt law in galaxies.}
\end{abstract}
 
%\pagewiselinenumbers  
 
%%%%%%%%%%%%%%%%%%%%%%%%%%%%%%%%%%
\section{Introduction}\label{intro}  
%%%%%%%%%%%%%%%%%%%%%%%%%%%%%%%%%% 

The Schmidt-Kennicutt law is the unique fundamental relation that quantifies star formation activity in interstellar space and galaxies as a simple function of the molecular gas density
\citep{
1959ApJ...129..243S,1989ApJ...344..685K,
2012ARA&A..50..531K}, 
and is defined as  
\begin{equation}   
SFR =A  ~\Sigma^{\alpha}.
\label{eq:sch}
 \end{equation}    
Here, $SFR$ (\usfr) and $\Sigma$ (\usigma) are the star formation rate and the surface density of the molecular gas, respectively, and $A$ and $\alpha$ are constants.

Extensive efforts to derive this relation have been made over the decades, leading to a relatively mild index (or slope in log-log plots) of $\alpha\sim 1-1.5$
\citep{1998ApJ...498..541K,
2004ApJ...602..723H,
2005PASJ...57..733K,2006PASJ...58..793K,
2009AJ....137..266F,
2010ApJ...722L.127O,
2012ARA&A..50..531K,
2014ApJ...782..114E,
2015ApJ...809...87W,
2017PASJ...69...19S, 
2017MNRAS.469.1647S,
2019A&A...622A..64B,
2021ApJ...908...61K,
2021A&A...653A..63S,
2022ApJ...941..162E,
2024PASJ...76L..15S},
while some galaxies show a steeper index of $\alpha \sim 2$ \citep{2003MNRAS.346.1215B}.
Also, distinct SFR indices of $\alpha\sim 1, ~\sim -1,~\sim 1$ for H$_2$, HI, and H$_2$+HI, respectively, have been obtained in the Milky Way disk \citep{2017PASJ...69...19S}.
On the other hand, a recent high-resolution study of resolved spiral arms of galaxies has obtained a steeper index of $\alpha\sim 1.85$
\citep{2026ApJ..1008..198C}. 

The trigger for star formation (SF) in molecular clouds has been one of the fundamental interests in Galactic astrophysics 
\citep{
1987ARA&A..25...23S,
1993ApJ...408..496M,
2003ARA&A..41...57L}.
Two major scenarios have been proposed that postulate either a stochastic (self-regulated) mechanism in individual clouds due to gravitational instability or sequential compression by expanding shells of \HII regions 
\citep{
1977ApJ...214..725E,
2009ApJ...700.1609M,
2019MNRAS.486..283B,
2023ASPC..534..153H,
2023ASPC..534..233P}, 
which postulate $\alpha\sim 1-1.5$,
or external triggering by collisions of molecular clouds
\citep{
1992PASJ...44..203H,
1993ApJ...408..496M,
1994ApJ...429L..77H,
1996A&A...308..979K,
2013MNRAS.435.1809S,
2021PASJ...73S...1F},
which predicts $\alpha\sim 2$.
However, a large scatter of the plots by an order of magnitude has made it difficult to constrain the formation mechanism more precisely, which is partly attributed to interstellar turbulence
\citep{
KrumholzDekelMcKee2012, 
Federrath2013}.

{\citet{1959ApJ...129..243S} and \citet{1989ApJ...344..685K} have simply defined the SF law by the local SFR as a function of the  local gas density. The relatively low resolution so far adopted in the study of galaxies, $\sim$ kpc, has been due to the current low resolution of HI/CO-line observations, but not due to some meaningful physical smoothing. Namely, the current "pixel sizes" restricted to $\sim 100$ pc to a few kpc were due to the observational resolution and the large distances to the galaxies. 
}

\red{In this context, the breakdown scale of the SF law and the scale dependence of the molecular gas depletion around HII regions are another important issue
\citep{2010ApJ...722.1699S,2014MNRAS.440.3370K,2014MNRAS.439.3239K,2022MNRAS.516.3006K,2023ASPC..534....1C}.
For nearly face-on galaxies, 
\citet{2010ApJ...722L.127O} has shown that the breakdown scale is on the same order as the GMC size of $\sim 80$ pc, while \citet{2026ApJ..1008..198C} has obtained a clear SK law at $\sim 100$ pc scale; hence, the existence of a clear breakdown size is still controversial.
Also, in these studies, the objects have been assumed to be distributed in a thin disk without overlapping of HII regions and molecular clouds on the lines of sight.
However, this assumption does not hold in inclined and edge-on galaxies like the Milky Way, in the GC, and individual SF sites neighbored by molecular clouds on the lines of sight.}

\red{To clarify these questions, we aim for a resolved analysis of correlations between HII regions and molecular gas inside the CMZ, which has size and molecular mass comparable to those of a single giant molecular cloud, as well as under particular conditions with high speed differential rotation and high inclination angle.}
  
The overall SF activity in the CMZ (central molecular zone) is reported to be relatively low \citep{2022MNRAS.516..907S,H2023}. 
This may be attributed to the suppression of the gravitational contraction of clouds due to the strong tidal effect 
\citep{2026PASJ...78..536S}, 
turbulence, magnetic pressure, and/or disturbances from the activity of the nucleus.
A turbulence-regulated SF mechanism has been applied to the Brick cloud, explaining its low SF activity \citep{
2016ApJ...832..143F,
2017MNRAS.469.2263B}.  

The SF law will also play an essential role in studying the star formation mechanisms in the Galactic Center.
However, a thorough determination of the star formation law in the GC has not been obtained, as the current studies are primarily based on optical recombination lines such as the H$\alpha$ line
\citep{2012ARA&A..50..531K},
but optical observations are affected by the high opacity in the direction of the GC.
To solve this problem, radio recombination lines (RRLs), continuum free-free emission (Bremsstrahlung), and molecular lines provide a means to efficiently and directly determine the necessary quantities, such as SFR and molecular gas mass.

\red{In this paper, we investigate the 3-mm free-free emission-to-molecular line intensity ($\Iff$-to-$\Imol$) relation (hereafter, "FMR") in the CMZ and discuss its implication to the Schmidt-Kennicutt law}.

We make use of the data from ACES (ALMA CMZ Exploration Survey), which has greatly expanded the possibilities for investigating the detailed properties of the CMZ and star formation mechanisms therein, not only in molecular lines but also in recombination lines and continuum emission 
\citep{
ACESI,
ACESII,
ACESIII,
ACESIV,
ACESV,
ACESVI,
S2025a,
S2025b,
ACES2026P}.   
We use the \h40 line at 99.02295 GHz, the continuum data at 93.7 GHz with a bandwidth of 4.7 GHz, which traces the free-free emission from the HII regions, and CS ($J=2-1$), hereafter \cs, line (97.98095 GHz) maps for the molecular gas.
{CS was chosen because it is the simplest molecule after CO and is most often used in the literature after CO. 
%Other lines will be also important and interesting, so that we provide related plots in the Appendix.
}
We adopt a distance of $R_0=8.178$ kpc to the Galactic Center 
\citep{gravity+2019}.

\section{Data} 

We use the publicly available
data products of the ALMA Central Molecular Zone Exploration Survey (ACES; project code 2021.1.00172.L, PI: S.~Longmore), a Cycle~8 ALMA Band~3 (85--102 GHz) Large Program that mapped the inner $\sim100$ pc of the Galaxy over $l=359^\circ.4$ to $0^\circ.8$ and $|b|\le0^\circ.25$ region \citep{ACESI}. The survey was observed as 45 contiguous sub-mosaics, combining the ALMA 12-m, 7-m, and Total Power arrays — at present, the largest mosaic produced by ALMA — reaching an angular resolution of $\sim2''$, corresponding to $\sim0.1$ pc at the adopted distance. 
The \h40 radio recombination line and \cs\ line lie in one of the two broad upper-sideband spectral windows and are released as part of the broad-window line products 
\citep{ACESV},
while the continuum data reduction is described in 
\citet{ACESII}. 
We also use the {HNCO ($J$=4--3) line at 87.925238 GHz representative of high-density clumps of $10^{5-6}$ H$_2$ cm$^{-3}$ \citep{1984ApJ...280..608J}, which is more transparent than the CS line against continuum.
This line is contained in one of the lower relatively narrow sideband windows (58.59\,MHz, roughly equivalent to 200\,km\,s$^{-1}$) and has already been used in previous studies using ACES data
\citep{2024A&A...691A..70N,ACESVI,ACES2026P,ACESIII}.
}

For the recombination line analysis, we use the \h40 peak-intensity and velocity-integrated (moment~0) maps, in units of Jy~beam$^{-1}$ and Jy~beam$^{-1}$~km~s$^{-1}$, respectively. For the molecular line, we use the \cs\ and HNCO~(4--3) line intensities. 
The FWHM synthesized beams for \cs, HNCO~(4--3) and \h40 lines were $\theta_{\rm Line}=2''.45$, corresponding to a linear resolution of $0.097$ pc.  
For the continuum, we use the ACES aggregate 3-mm image at a representative frequency of $93.7$ GHz (effective bandwidth $4.7$ GHz), restored to a circular beam of $\theta_{\rm Conti.}=2''.45$ 
\citep{ACESII}. 

The RMS noise, as measured in the quietest regions on the maps, is $\sim 0.1$ m\Jbeam\ for the 93.7 GHz continuum, $\sim 1$ m\Jbeam\ \kms\ for \cs\ integrated intensity map, $\sim 10$ m\Jbeam\ for HNCO integrated intensity map, and $\sim 7$ m\Jbeam\ for the \h40 peak intensity map. 
All maps share a common grid of $0''.5$ pixels in Galactic coordinates (GLON--TAN, GLAT--TAN), centered near $(l,b)=(0^\circ.143,~0^\circ)$ and spanning the full ACES footprint. 

\section{$TT$ plot (scatter-plot) method}

We apply the TT plot (scatter plot), which is representation of pixel intensities of the same mapped area at different frequencies or emission species in the log-log diagram, originally introduced for the spectral analysis of radio continuum maps \citep{2004A&A...426..909U}.
In the TT plot, the horizontal and vertical values of each dot represents intensities at each pixel for a total of 
$NAXIS1  \times NAXIS2= 11120 \times 4080 \sim 4.5\times 10^7$ 
pixel points for the entire observed region of the CMZ.
The pixel size is $0''.5\times 0''.5$ on the sky. 
Therefore, the total number of data points is $N\sim 2\times 10^7$ for the entire CMZ, or less, proportional to the area of the region analyzed.
We also take running means of $y$ (vertical)-axis values in linear scaling averaged in the log $x$ bins at an interval of 0.1 dex.
The error bars are given by the standard errors (SE) defined by the standard deviation (SD) divided by the square root of the independent number of observations, $SE=SD/\sqrt{N/n}$, where $N$ is the total pixel number in each bin and $n=({\rm FWHM}/{\rm pixel ~ size})^2=(2''.45/0''.5)^2)$ is the number of redundant pixels in the telescope beam.

\ss{Correlations between continuum intensity, emission measure, recombination and molecular line integrated intensities}

\begin{figure}   
\begin{center}    
(A) R/G/B : H40$\alpha$ integ. int. / CS21 integ. int. / MeerKAT 1.4GHz continuum\\
\includegraphics[width=\lw]{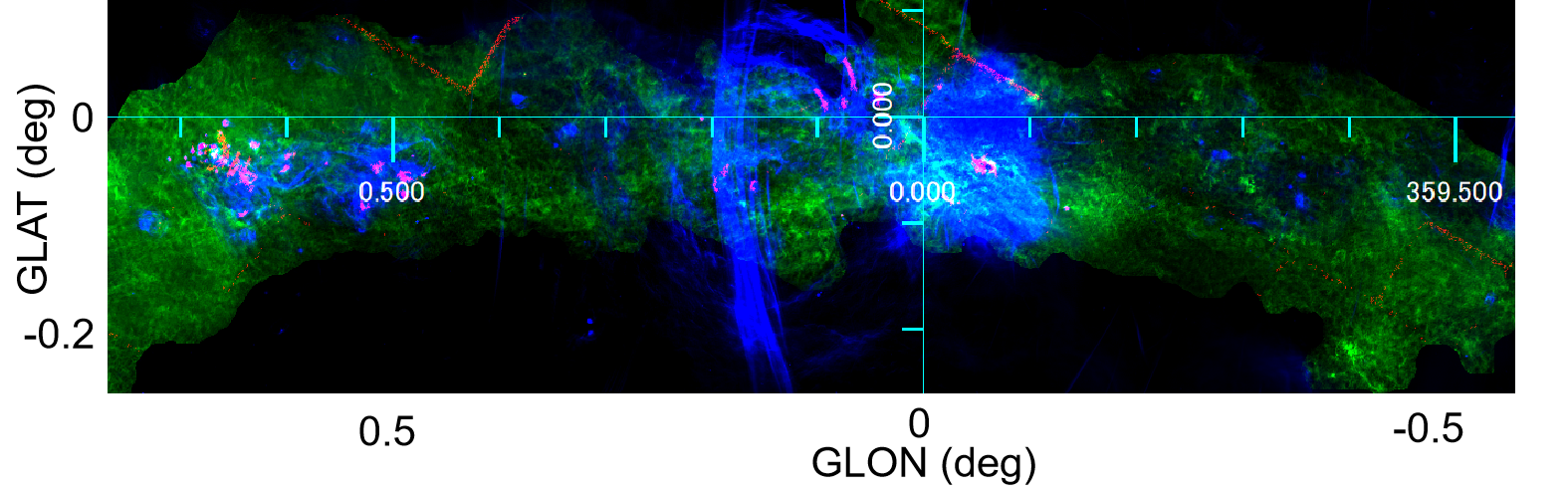}  \\
\includegraphics[width=\lw]{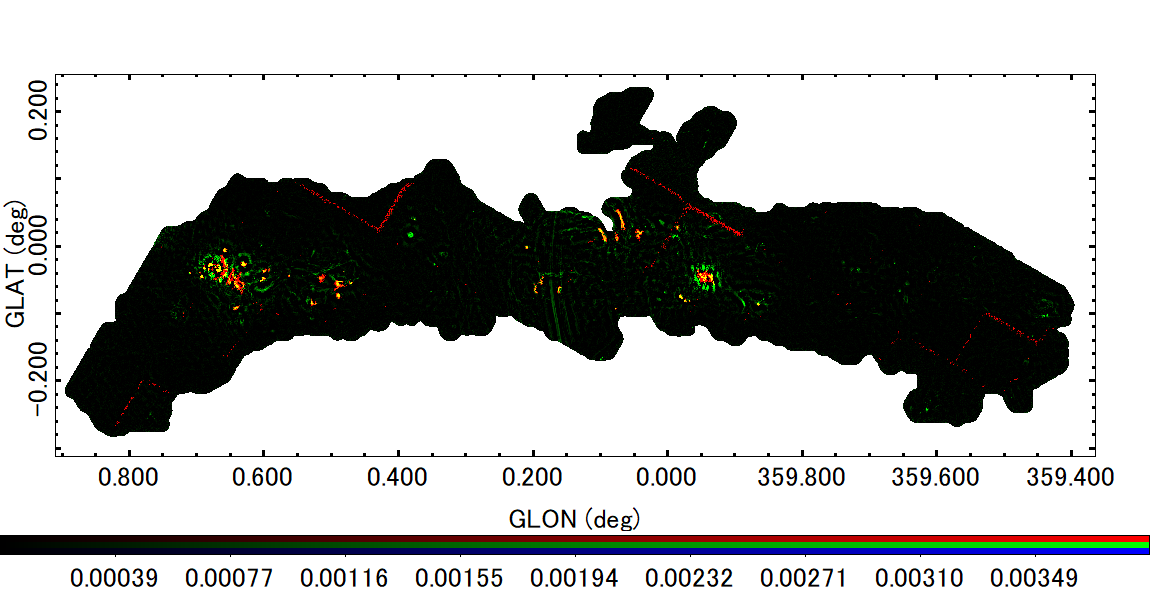}  \\
\vskip -4.5cm  
(B) R/G : H40a integ. int. / 93.7 GHz conti \\
\vskip 4.2cm
(C) R/G : Cont 93.7 GHz / CS21 integ.\\
\includegraphics[width=\lw]{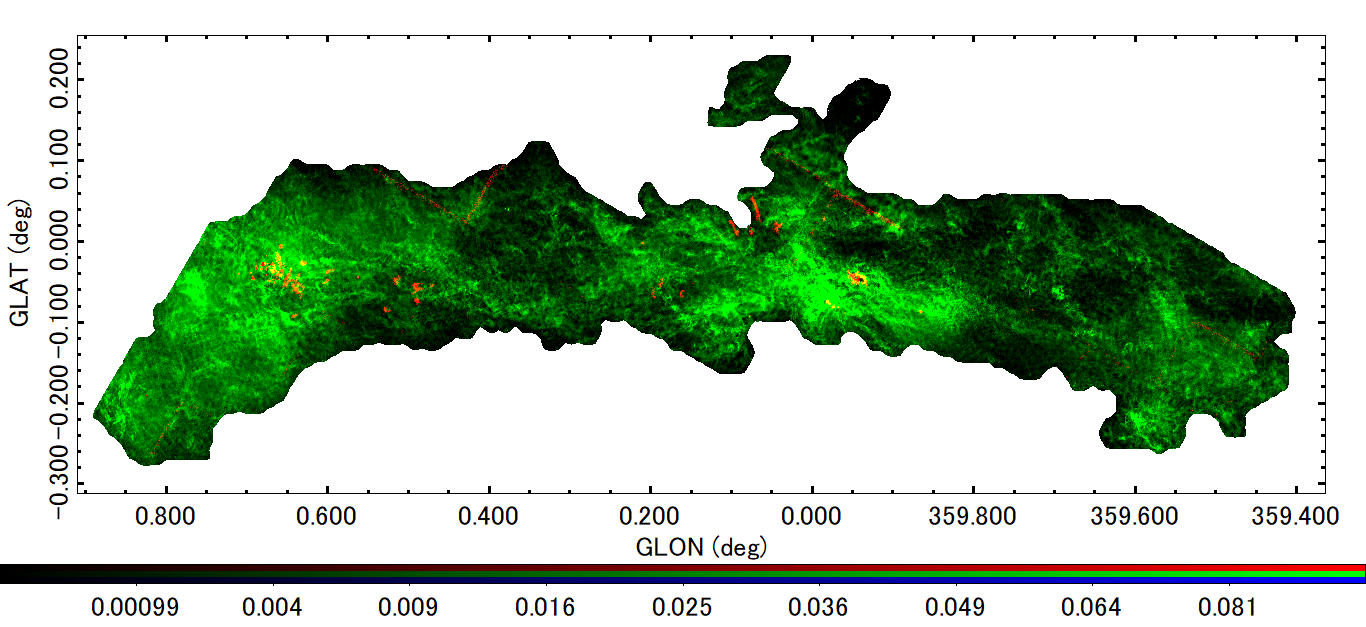}  \\  
(C) R/G : H40$\alpha$ integ. / CS21 integ.\\
A\includegraphics[width=\lw]{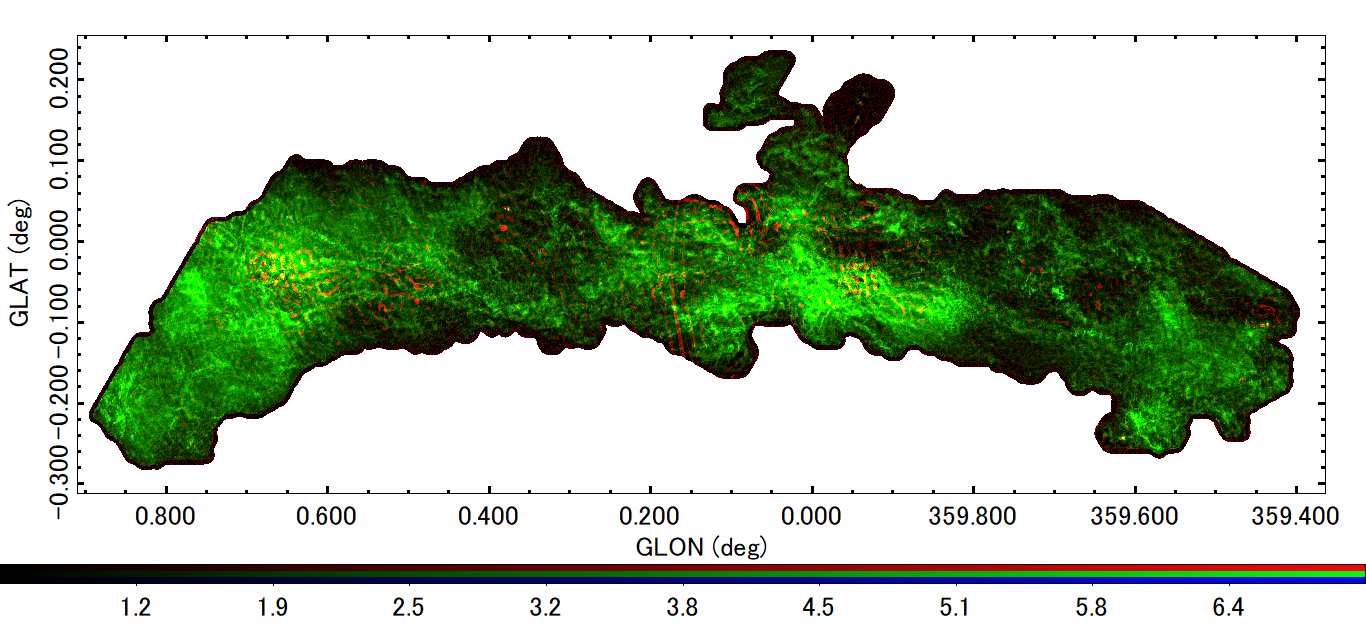}   \\
(E) R/G : EM / CS21 peak\\
\includegraphics[width=\lw]{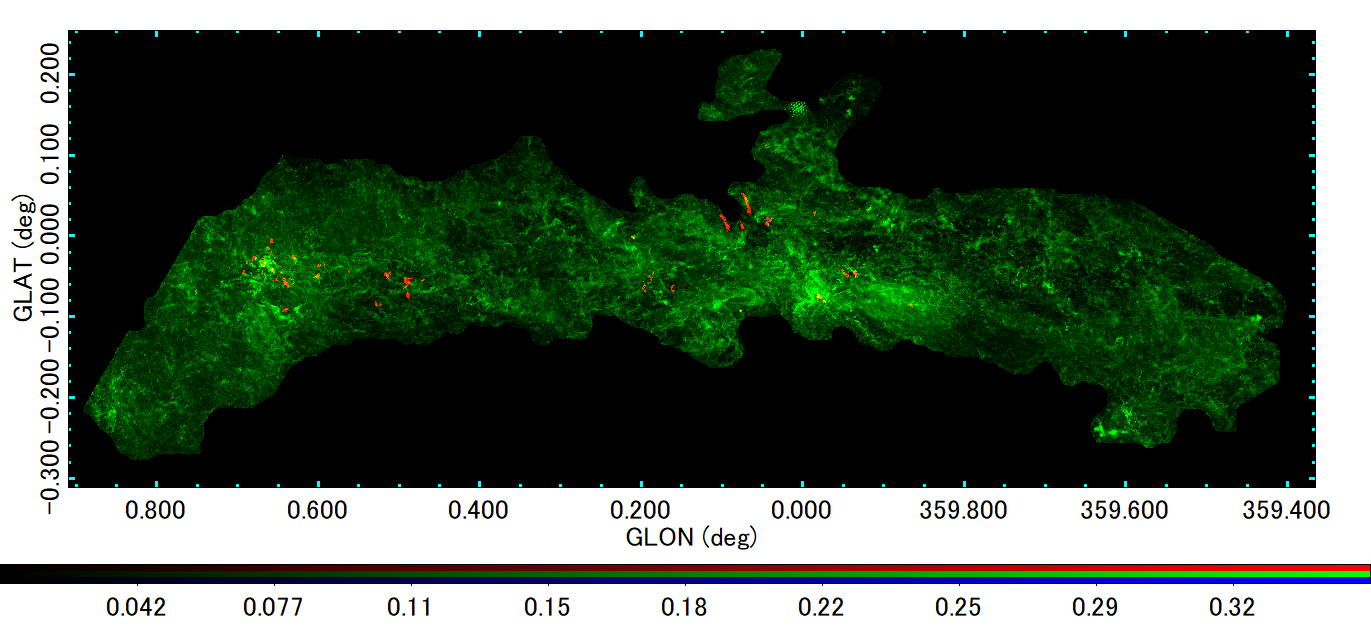}   
\end{center} 
\caption{[A] RGB overlay of \h40 integrated intensity (red), \cs\ integrated intensity (green) and 1.4 GHz MeerKat continuum intensity (blue) 
\citep{Mkat2022} 
maps of the CMZ . 
[B] 93.7 GHz continuum overlaid on \h40 integrated intensity, showing good correlation, implying that the 93.7 GHz continuum is mostly thermal.
[C] \h40 integ.int. (red) overlaid on \cs\ integ. (green) showing distinct distributions.
[D] $EM$ map (red) 
\citep{2026arXiv260810227S} 
on \cs\ integ. (green). 
{Alt text: Overlays of continuum, \h40, EM maps on \cs\ integ. intensity map.}
}
\label{fig:rgb}   
\end{figure}

\begin{figure*}
    \begin{center}  
    \includegraphics[width=.3\linewidth]{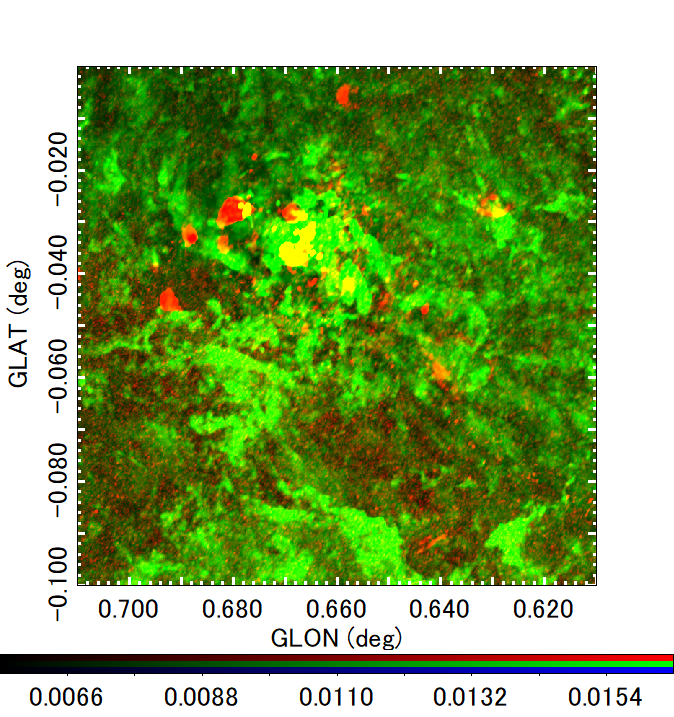}
    \includegraphics[width=0.3\linewidth]{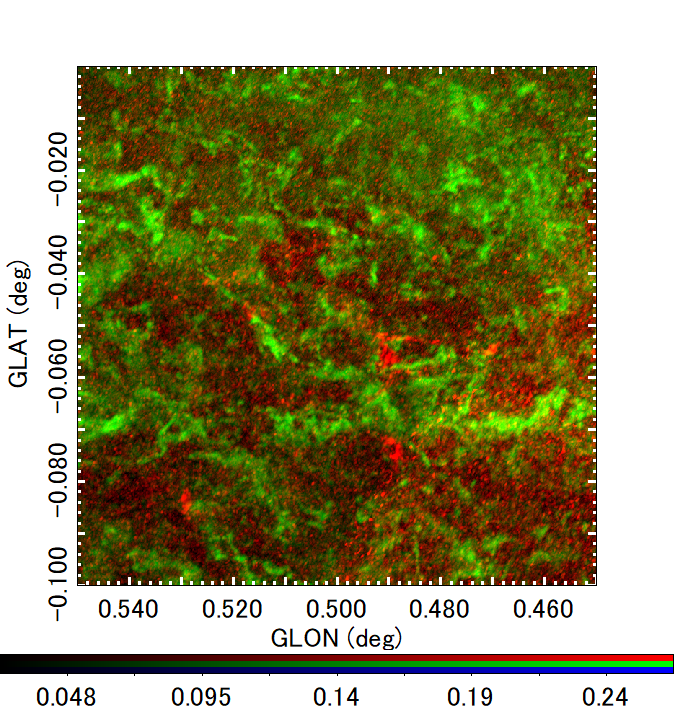} 
    \includegraphics[width=0.3\linewidth]{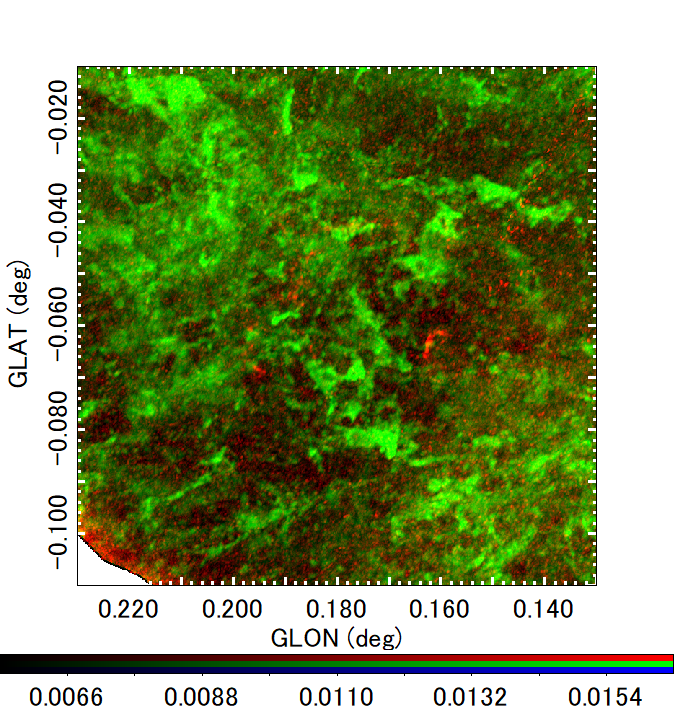}  \\
\vskip -5.8cm    Sgr B2 \hskip 4cm Sgr B1 \hskip 4cm Sickle/Pistol\\
\vskip 5cm    \includegraphics[width=0.3\linewidth]{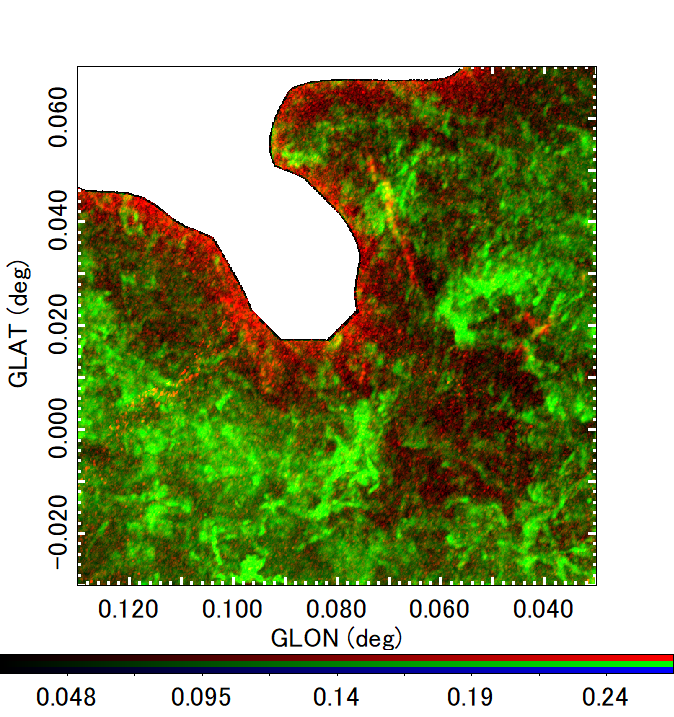} 
    \includegraphics[width=0.3\linewidth]{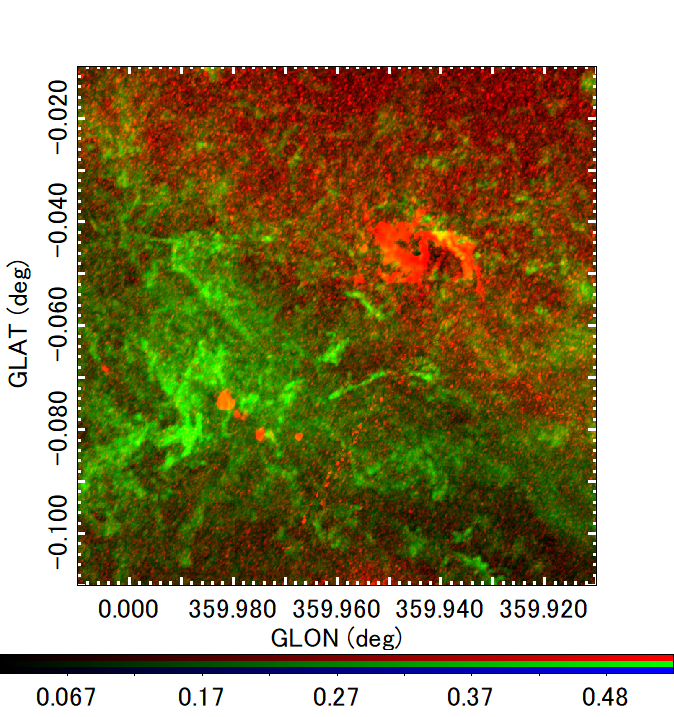}  
    \includegraphics[width=0.3\linewidth]{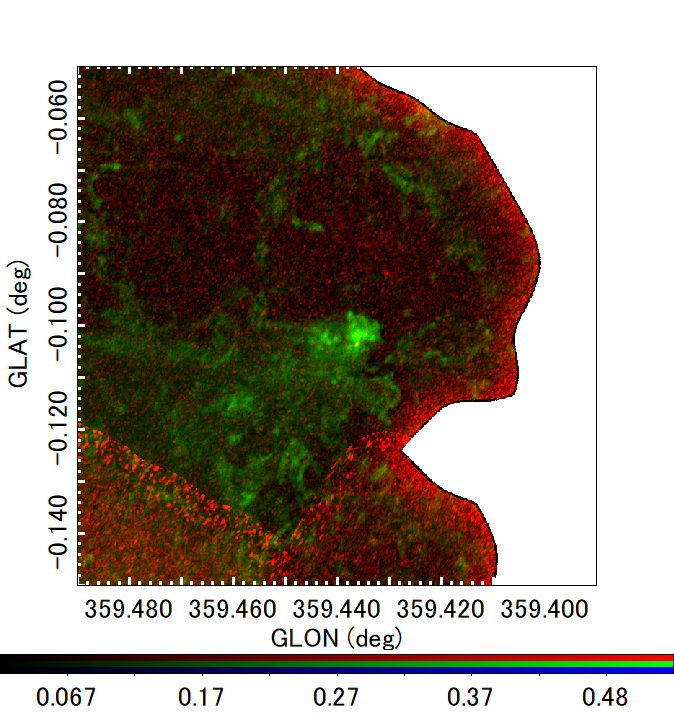} \\ 
\vskip -5.8cm    Bridge \hskip 3.4cm Sgr A HII, Minispiral \hskip 3cm Sgr C\\
\vskip 5.5cm
    \end{center}
    \caption{RG overlay maps of \h40-line peak intensity (red) and \cs\ integrated intensity (green) {Alt text: Overlay maps.}}
    \label{fig:rg}
\end{figure*}

Figure \ref{fig:rgb} shows the maps used for the analysis in this paper, which include the 93.7 GHz continuum, \h40 integrated intensity, 
and \cs\ line intensities taken from the ACES database, along with the emission measure from our previous paper
\citep{2026PASJ...78.1954S} 
and the 1.4 GHz MeerKAT image from 
\citet{Mkat2022}, overlaid on the \cs\ line map.
Figure \ref{fig:rg} shows overlays of the \h40 peak intensity and \cs\ integrated intensity maps of representative regions such as Sgr B2, Sgr B1, Sickle and Pistol, Bridge (thermal filaments), Sgr A, and Sgr C regions.

The HII regions are visible in the \h40 integrated and peak intensities (RRL), emission measure $EM$, and 93.7 GHz continuum maps in red, while the \cs\ line map is plotted in green, showing emission distributed over the CMZ in clumps, clouds, and filaments.
It is impressive that there is not a clear spatial correlation between the star-forming regions represented by the RRL and continuum emission and the gaseous distribution shown by the \cs line map in green,
which is due to the very small fraction of star-forming molecular clouds, as shown in subsection \ref{regionC}.

An exception is the Sgr B2 region, where the \h40 emission and $EM$-bright regions are embedded in complicated molecular clouds and filaments.
Other regions, such as Sgr B1, Sickle, Pistol, and Bridge, are located in relatively less bright regions in the \cs\ line.
The Minispiral is bright in RRL and continuum emission but is not clearly visible in the \cs\ line.
On the contrary, 20- and 50-\kms molecular clouds are evident and bright, but no outstanding HII regions appear to be associated, insofar as the present maps are concerned. 

\ss{93.7 GHz continuum as a tracer of SF regions}

\begin{figure*}
\begin{center}    
\includegraphics[width=.3\lw]{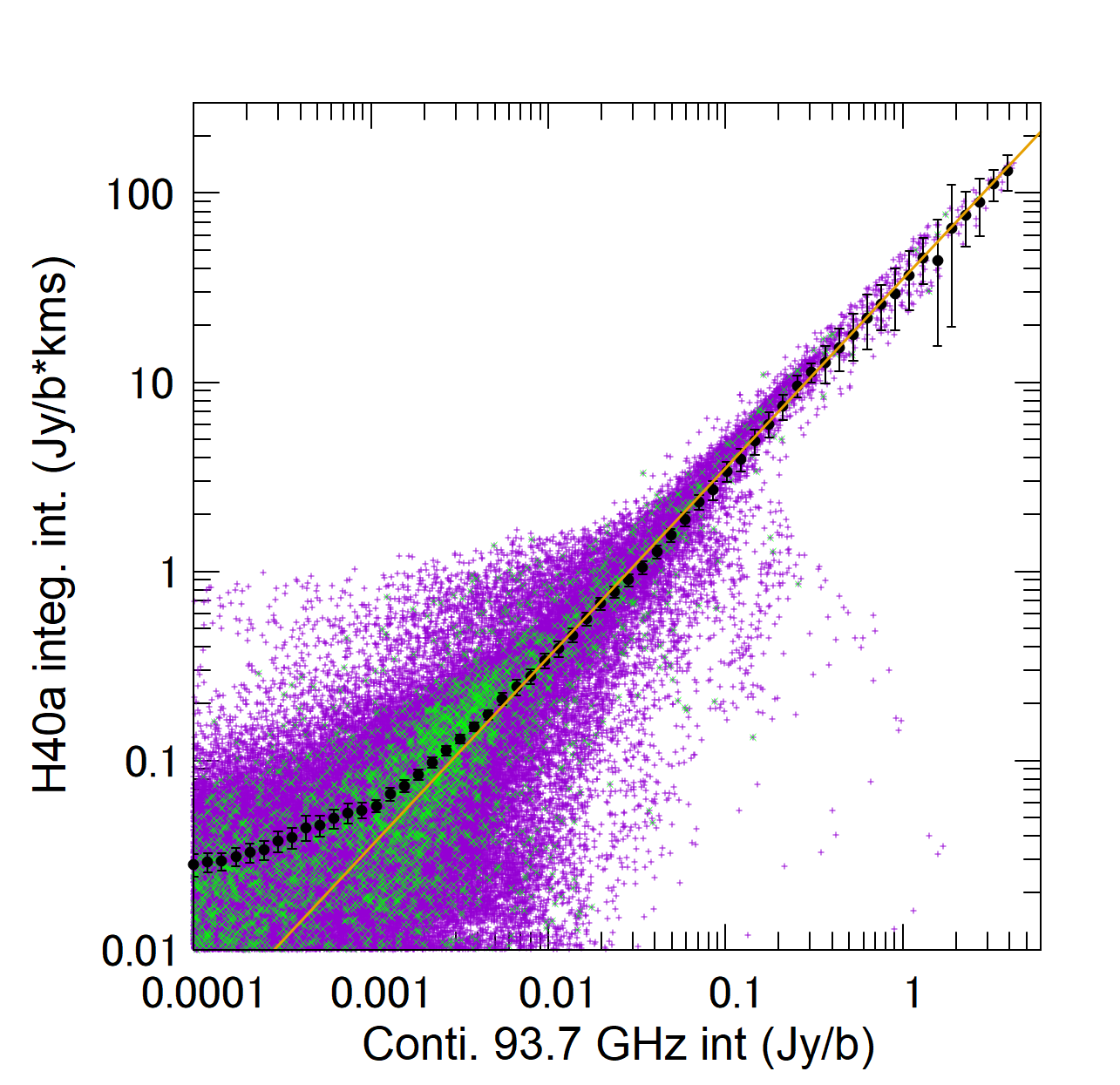}   
\includegraphics[width=.3\lw]{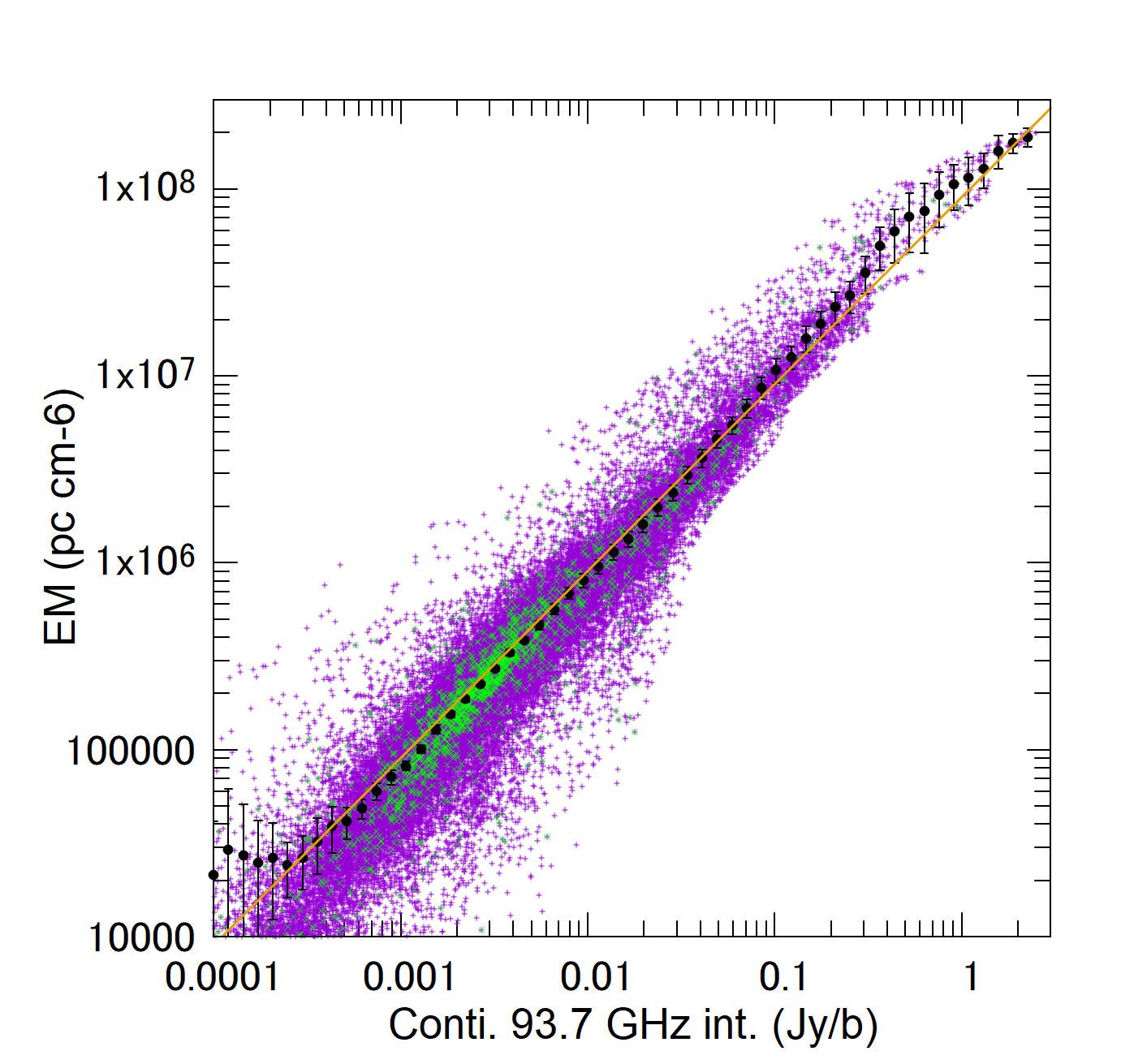}  
\includegraphics[width=.3\lw]{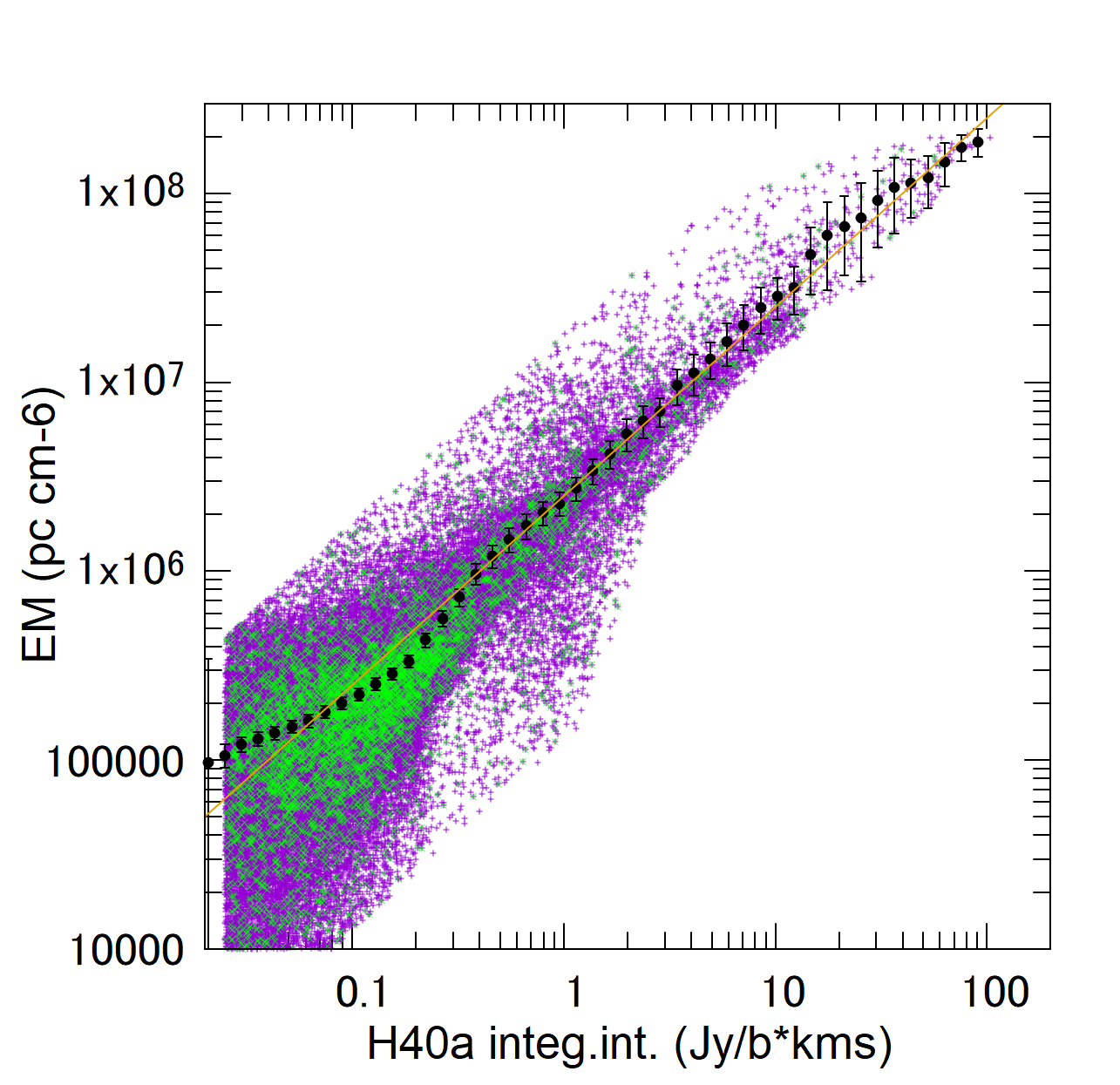} \\
\vskip -5.8cm{\bf CMZ} :
\h40 integ.int. to 93.7 GHz \hskip 2cm $EM$ to 93.7 GHz \hskip 3cm $EM$ to \h40 integ.int\\
\vskip 5.5cm
\end{center} 
\caption{
TT plots (scatter plot) between \h40\ and EM against 93.7 GHz continuum emission in the CMZ, showing a linear correlation as traced by the straight line with $\alpha=1.0$ at $I_{\rm 93.7~GHz}\gtrsim 0.001$ \Jbeam. Pearson's $r$ coefficient for EM-continuum plot is as high as $r=0.95$ both, indicating that the continuum intensity is a good tracer of EM, hence the SFR. The dispersion and deviation of the linear relation is due to the contamination of dust emission and sidelobes around bright HII regions, while larger scatter at $\lesssim 0.001$ \Jbeam is due to the synchrotron emission and noise. The \h40\ comparison is an independent check to confirm that the line is free of dust and synchrotron contributions within the scatter of the plot. Saturated regions are highlighted by green dots, every 100 of the violet (original) points. 
{Alt text: TT plots of $EM$ and 93.7 GHz emission.}
}
\label{fig:tt}   
\end{figure*}

The direct tracers of the SF regions are the emission measure $(EM)$ and recombination line emission.
However, the line maps are $\sim 100$ times less sensitive than the continuum because the line's bandwidth $\sim 0.0003$ GHz is much narrower than the continuum bandwidth (4.7 GHz), despite the peak intensity of \h40 and the continuum being comparable.
We therefore examined whether the continuum map can be used to trace the HII regions by checking the linearity of 93.7 GHz continuum intensity with respect to \h40 intensity and $EM$ below using figure \ref{fig:tt}.
For this we examined TT plots among 93.7 GHz continuum, EM and \h40 intensity and confirmed that they are well correlated linearly with each other.
Contamination of the synchrotron emission was found to disturb the linearity at $\lesssim 0.001$ \Jbeam, which, however, does not affect the SF relation obtained at $\gtrsim 0.01$ \Jbeam, as will be shown in the following subsections.
Dust emission also contaminates bright HII regions, but we already showed that it is much lower than the thermal emission in our previous paper \citep{2026PASJ...78.1954S}.
\red{The linearity between \h40\ and continuum intensities is a powerful independent check to confirm that the 93.7 GHz continuum is free of dust and synchrotron contributions.}
As for the linearity, the Pearson's $r$ coefficients for $EM$ to $I_{\rm 93.7 GHz}$ and log $EM$ to log $I_{\rm 93.7 ~GHz}$ plots were calculated to be $r_{\rm Pearson}=0.9526$ and $0.9496$, respectively.

We thus conclude that the 93.7 GHz intensity can be used to trace SF regions, and obtained
the following conversion relation:
\begin{equation}
{EM\over({\rm pc~cm^{-6}})}\simeq 1.0\times 10^8{I_{\rm 93.7GHz}\over({\rm Jy~beam^{-1}})}.
\label{eq:EM}
\end{equation}

\begin{figure*}
\begin{center}     
\includegraphics[width= .33\lw]{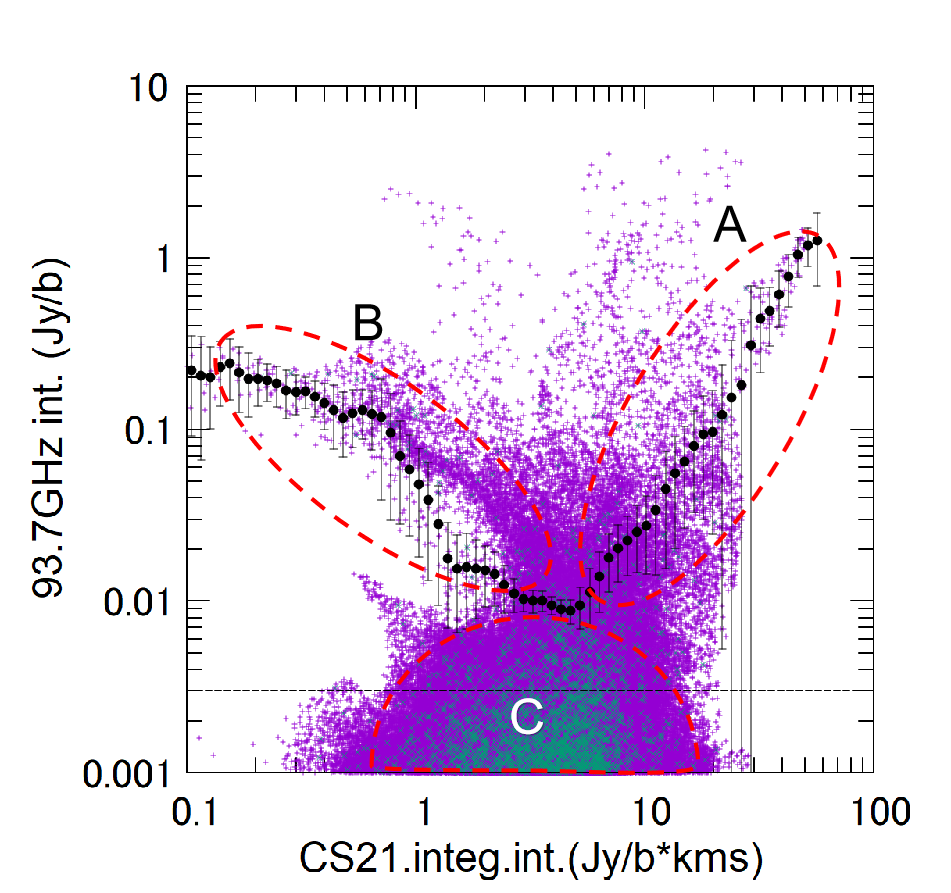}   
\includegraphics[width= .33\lw]{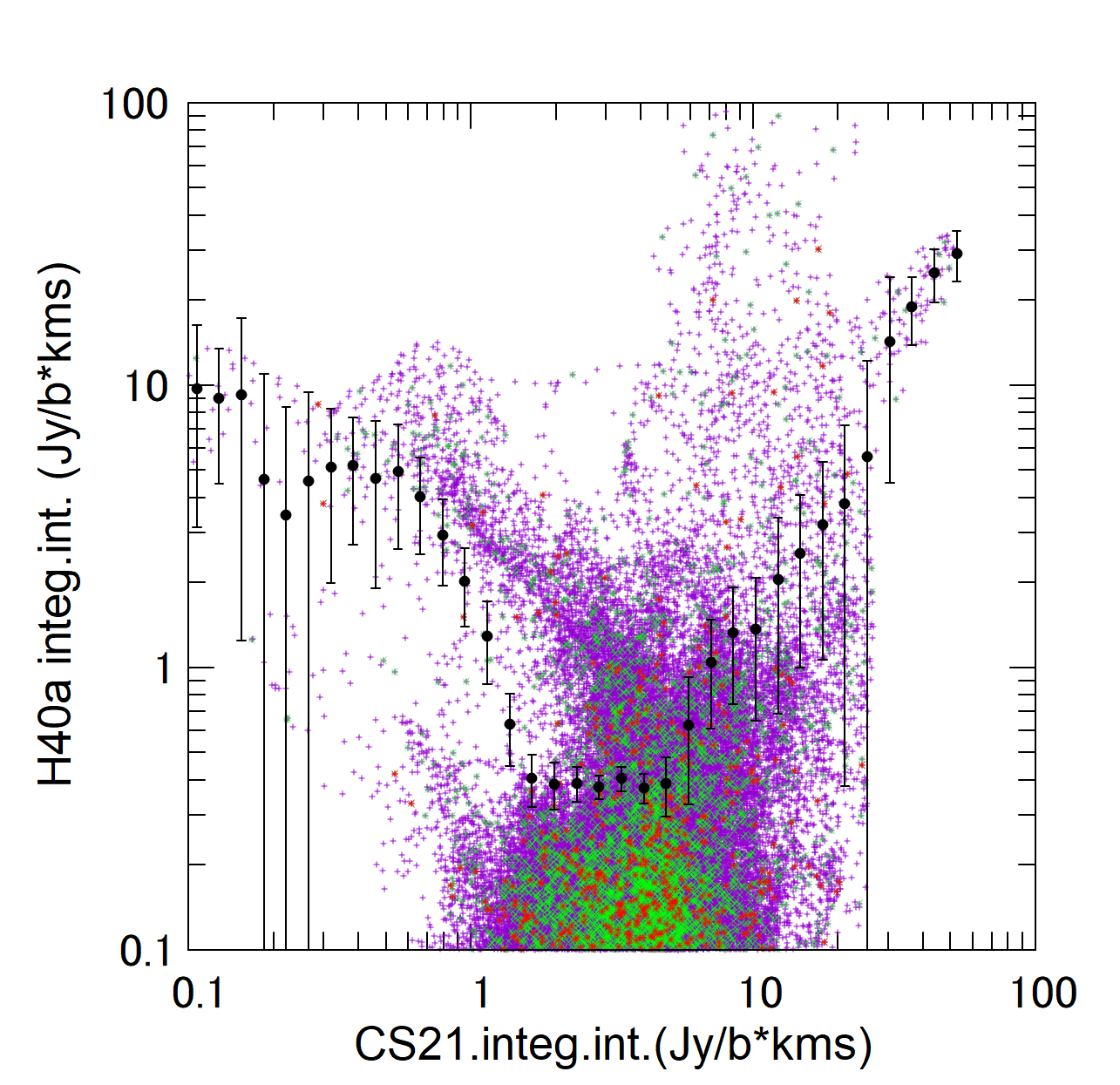} 
\includegraphics[width= .33\lw]{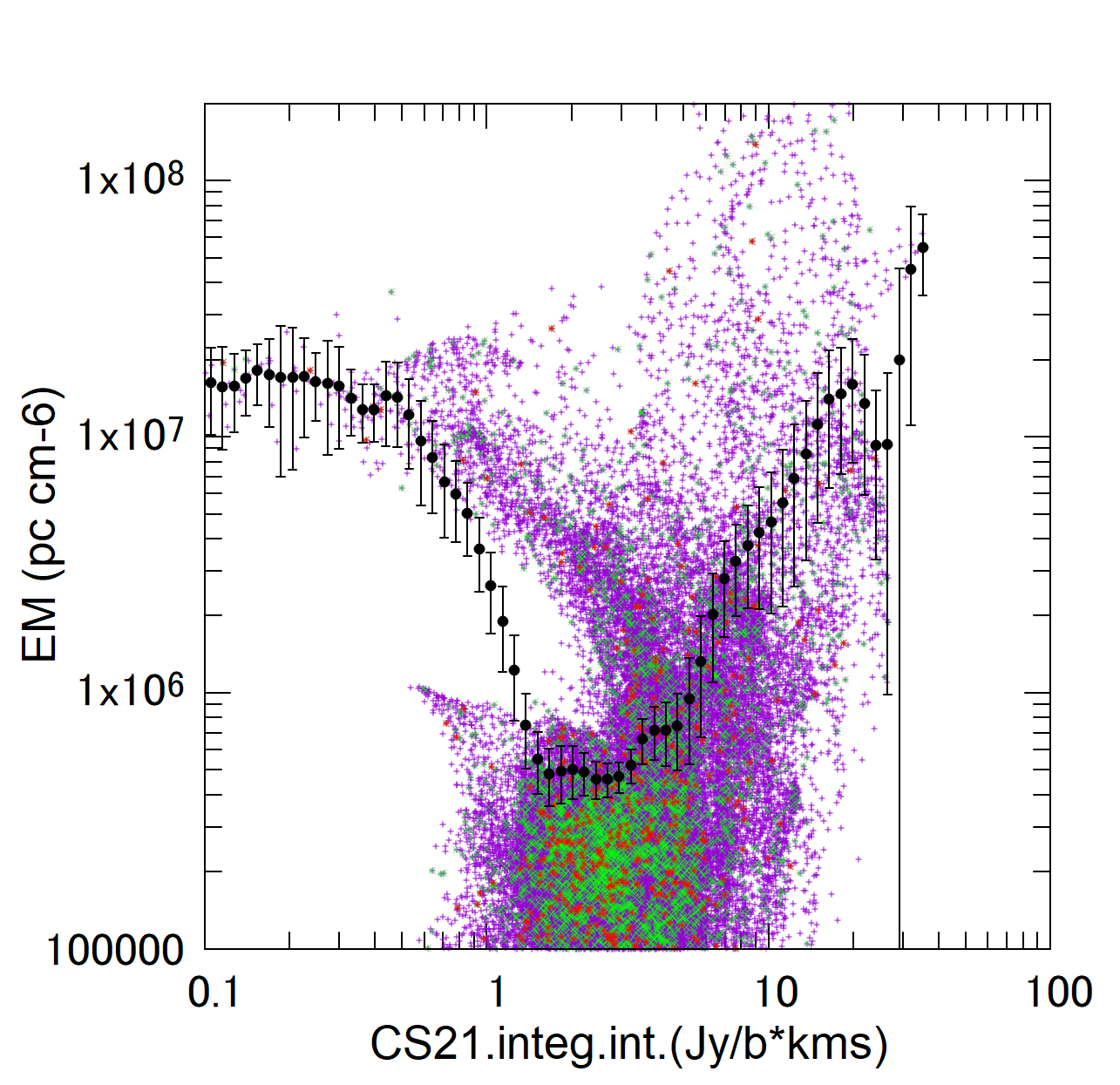} \\
\vskip -5.8cm{\bf CMZ}: 
Continuum to gas \hskip 3cm \h40 integ. int. to gas \hskip 3cm $EM$ to gas\\
\vskip 5.5cm
\end{center} 
\caption{"$TT$-{{FMR}}", or "ACES SF diagram": 
The 93.7 GHz continuum intensity, \h40 line integrated intensity, and $EM$ plotted against \cs-line integrated intensity in the CMZ, showing the forward and inverse (reverse) {FMR}.
For later convenience we divide the plot into three regions named (A) the forward (star forming) branch as for on-going SF regions, {(B) reverse (inverse) branch as due to absorption of backlight HII emission,
%for post-SF regions
} and (C) basic (background) cloud region as for pre-SF molecular gas with weak or no associated HII emission. Large dots with error bars show running means of the plots. 
The horizontal dashed line in the left panel indicates the lower limit of running averaged means in order to avoid regions (C).
Saturated regions are highlighted by green dots, every 100 of the violet points.
{Alt text: {FMR} and inverse {FMR}. }
}
\label{fig:sch.cmz}   
\end{figure*}

\ss{{FMR} (free-free emission-to-molecular line relation) diagram for star formation relation}

We define a {FMR} diagram by a $TT$ (scatter) plot of 93.7 GHz continuum on the vertical axis as a representative of SFR against \cs-line integrated intensity on the horizontal axis as a representative of the surface density of dense molecular gas.
According to the empirical relation given by equation (\ref{eq:EM}), we hereafter employ the 93.7 GHz intensity as the representative of SFR in place of $EM$ and \h40 intensity because the continuum emission is most sensitive to HII gas among the three. 

Figure \ref{fig:sch.cmz} shows the {FMR} for the entire CMZ in the region enclosed by the largest square in Figure \ref{fig:sch.indiv}.
The \h40, 93.7 GHz continuum intensity, and $EM$ plots show almost the same dependence against \cs integrated intensity, as a trivial result of the linear relations found in Figure \ref{fig:tt}.
The black dots with error bars are the running means of the vertical values in linear scale, averaged in bins along the horizontal axis, taken every 0.1 dex increment with the same width.
The errors are the standard errors of the mean values in each bin.

A notable characteristic observed in the plot is the bimodal bifurcation of the data point distribution, extending from the densest region (centered around the lowest intensity in the 93.7 GHz band, $I_{\rm 94GHz}\sim 1$ mJy beam$^{-1}$, and the average CS intensity across the entire map, $I_{\rm CS}\sim 5$ Jy beam$^{-1}$ \kms) toward the upper right and upper left of the panel.
This is more clearly seen by plotting the running means of the data points (black dots with error bars), which show that the continuum intensity (SFR) increases toward the upper right and upper left from the densest center of the plot.

Most interestingly, the right side branch extends straight in the log-log plot, as observed more clearly in the enlarged plot in the bottom-right panel of the figure.
The plot is well fitted by a line expressed by
\be
EM\simeq 1.0\times 10^5 I_{\rm CS.integ.int.}^2,
\ee
indicating a steep {FMR} index of $\alpha=2$.
So, we summarize that the right half of the plot indicates a 'forward-Schmidt' law with an index of $+2$, or $SFR\propto \Sigma_{\rm gas}^2$.

On the contrary, the left side branch shows an inverse proportionality to the gas density.
This branch is due to the absorption of the CS line against strong backlight HII emission and/or due to erosion of the cloud by HII expansion.
The former is a kind of artifact and does not appear in a plot using a more transparent line, HNCO ($J$=2--1), as will be discussed in the later section. 
%eroded molecular cloud by an HII region. 

For convenience, we name the three regions in the TT plot as (A) the forward branch representing on-going star formation, (B) the reverse (inverse) {FMR} branch as 
{a mixture of artifact absorption of backlight HII emission and erosion of molecular clouds by HII expansion},
%post-SF regions, 
and (C) the basic clouds as pre-SF regions, as indicated by the dashed areas in figure \ref{fig:sch.cmz}.

%%%%%%%%%%%%%%%%%%%%%%%%%%%%%%%%%%%%%%%
\ss{Individual regions}

Figure \ref{fig:sch.indiv} shows {FMR}s for the individual regions enclosed by the squares marked in the intensity map in the top-left panel, along with the region names.
Below, we describe the individual regions.

\def\hs{\hskip 3cm}
\begin{figure*} 
\begin{center}     
\includegraphics[width=.66\lw]{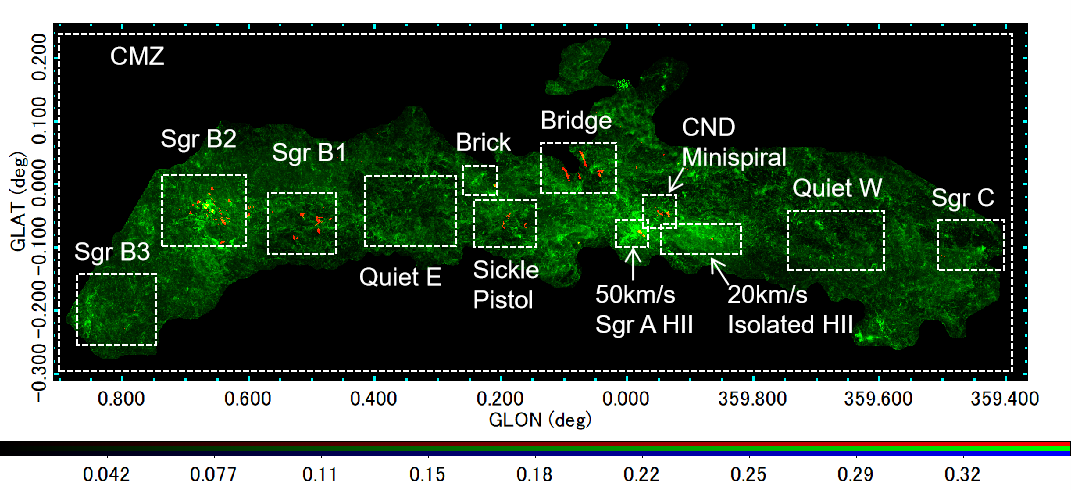} \includegraphics[width=.33\lw]{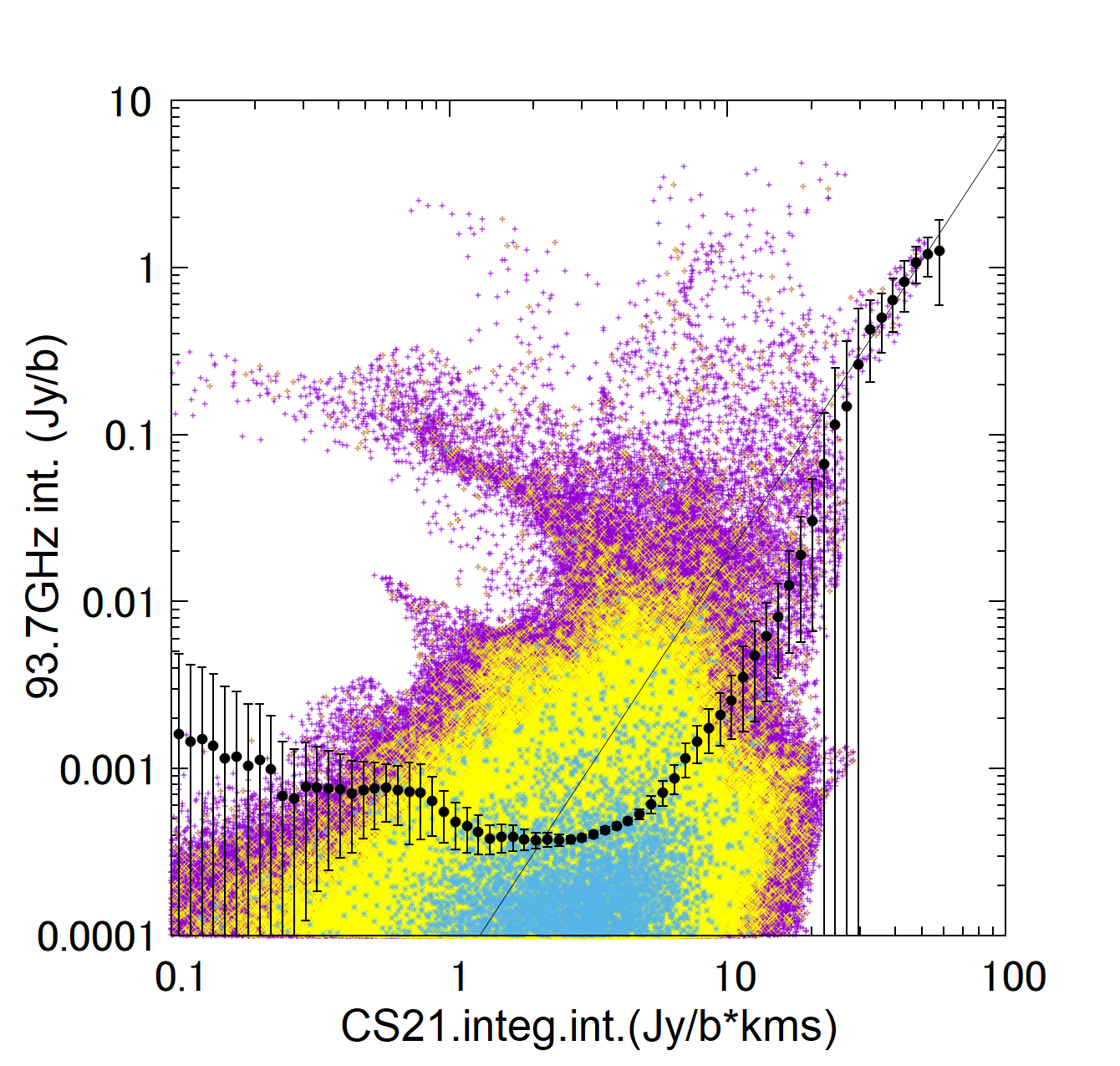}\\
\vskip -5cm \textcolor{white}{Selected regions for {FMR}} \hs \hs CMZ \vskip 4.5cm 
\includegraphics[width=.24\lw]{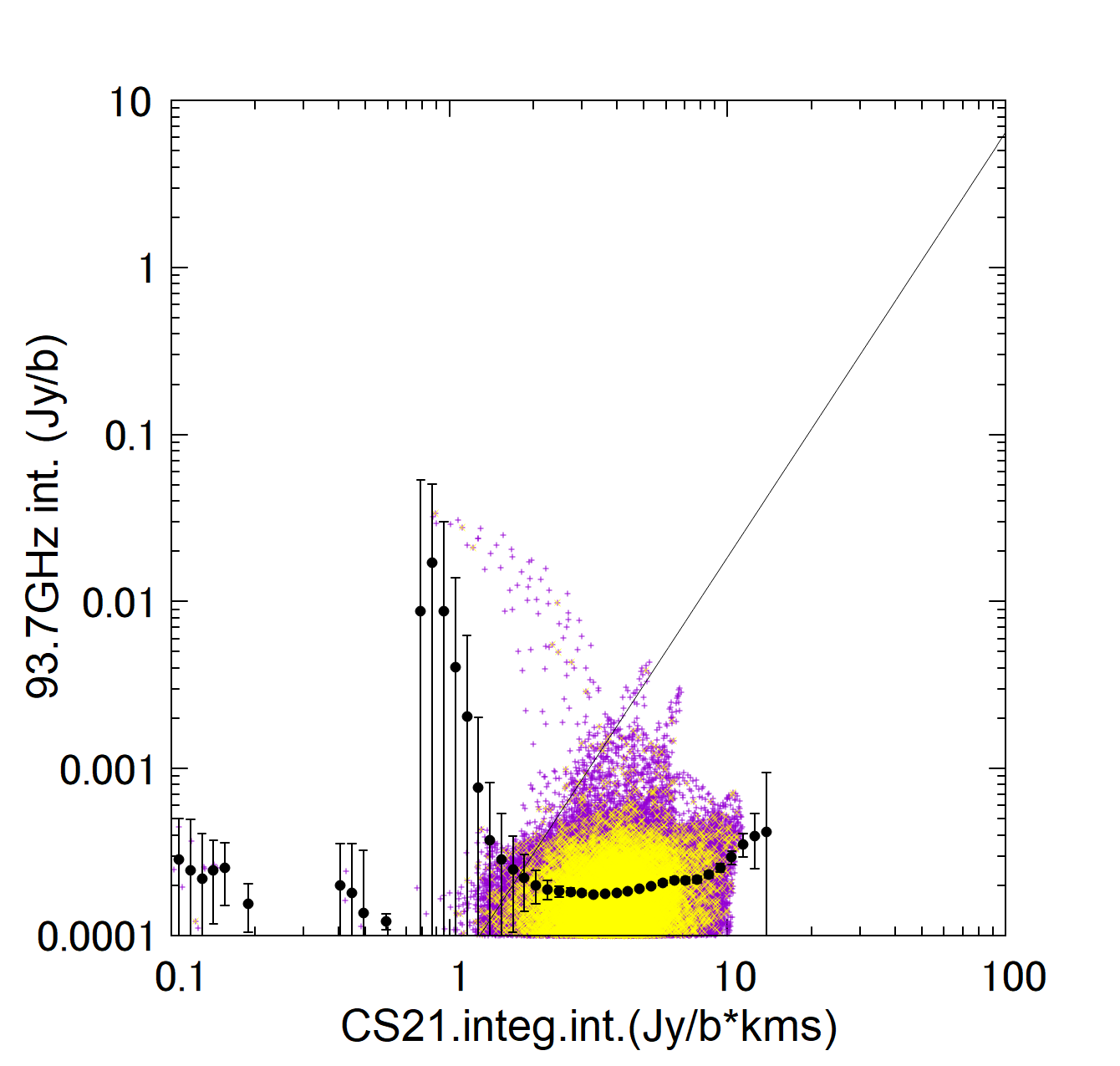}  
\includegraphics[width=.24\lw]{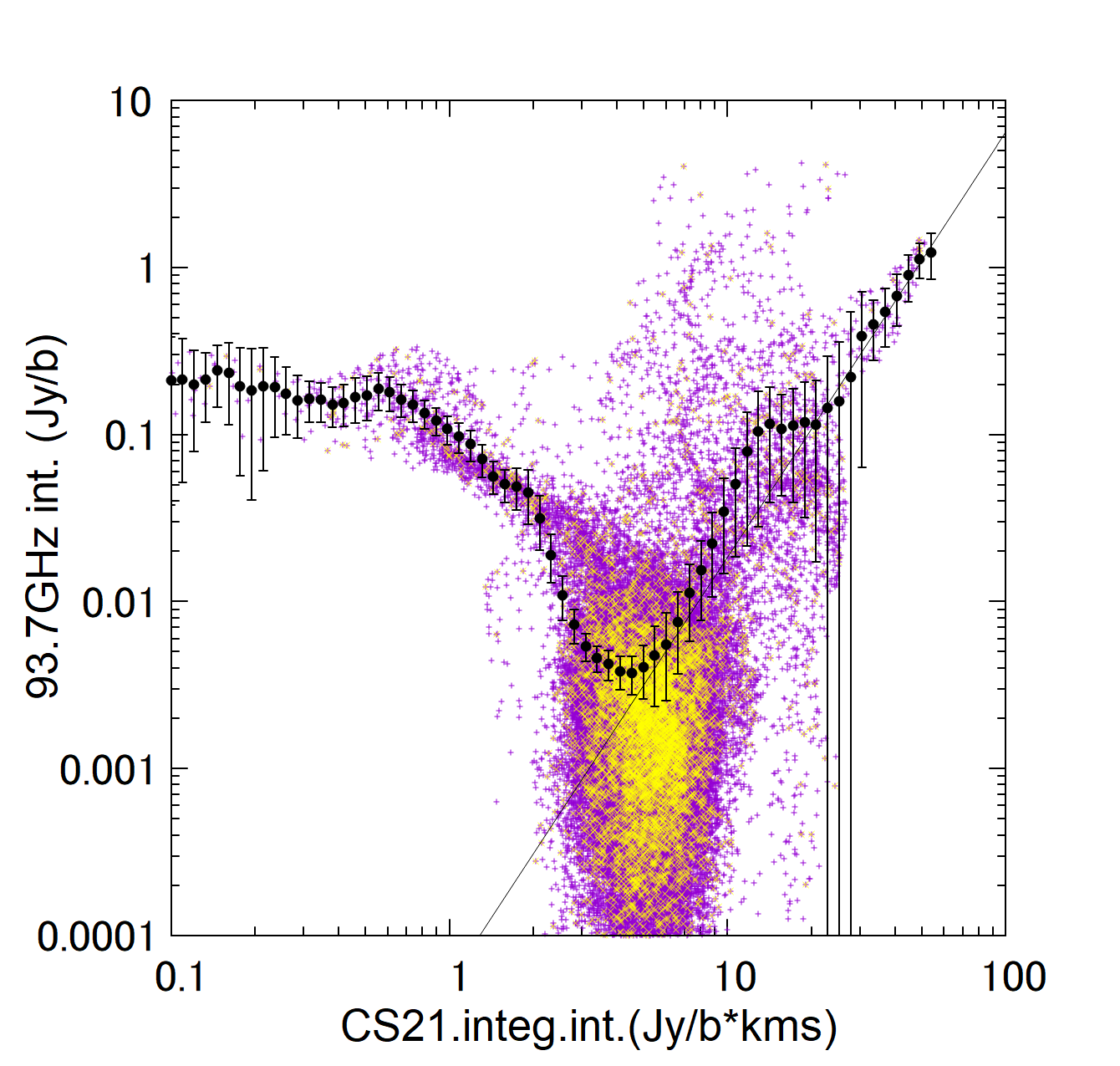}  
\includegraphics[width=.24\lw]{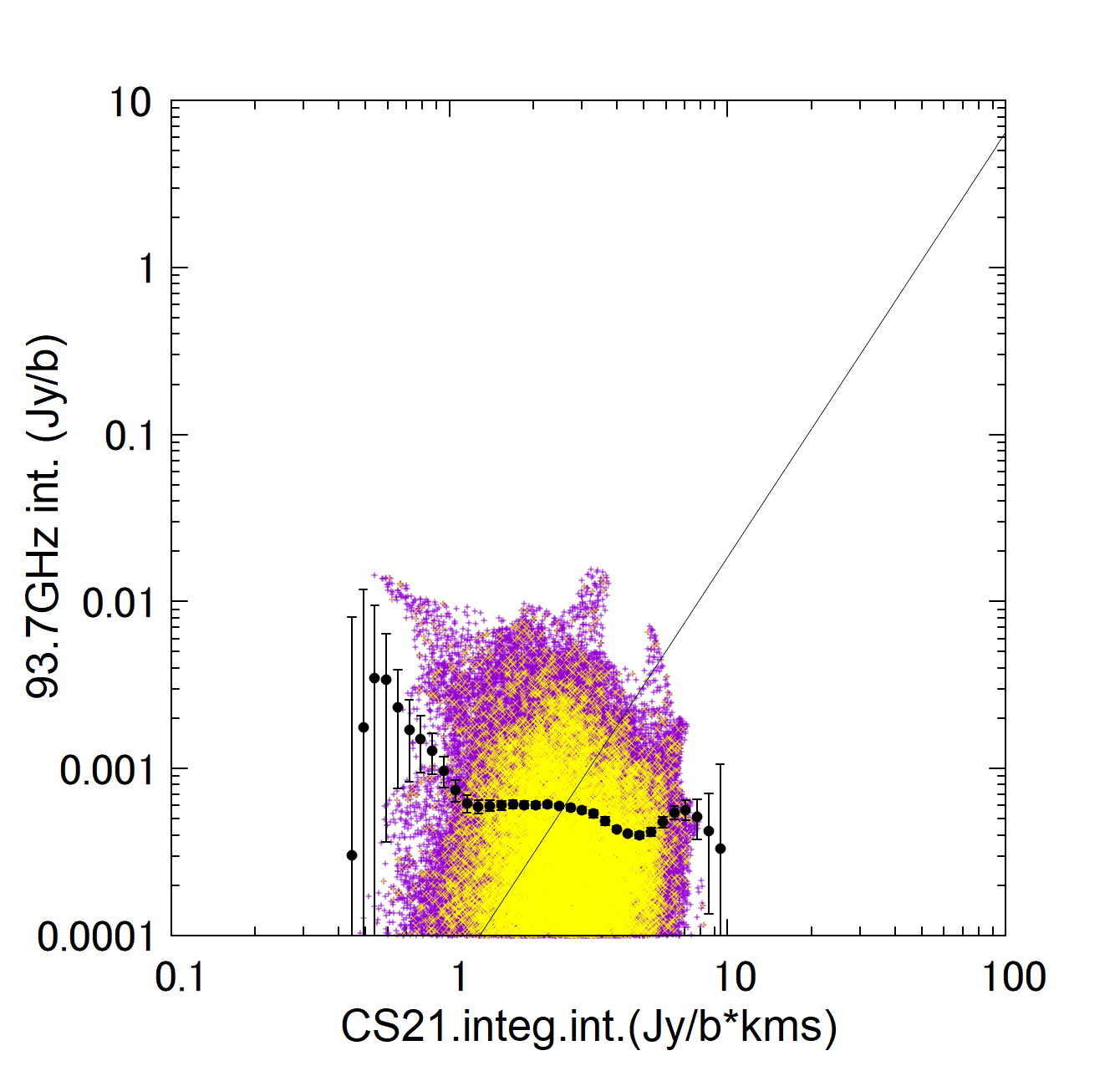}   
\includegraphics[width=.24\lw]{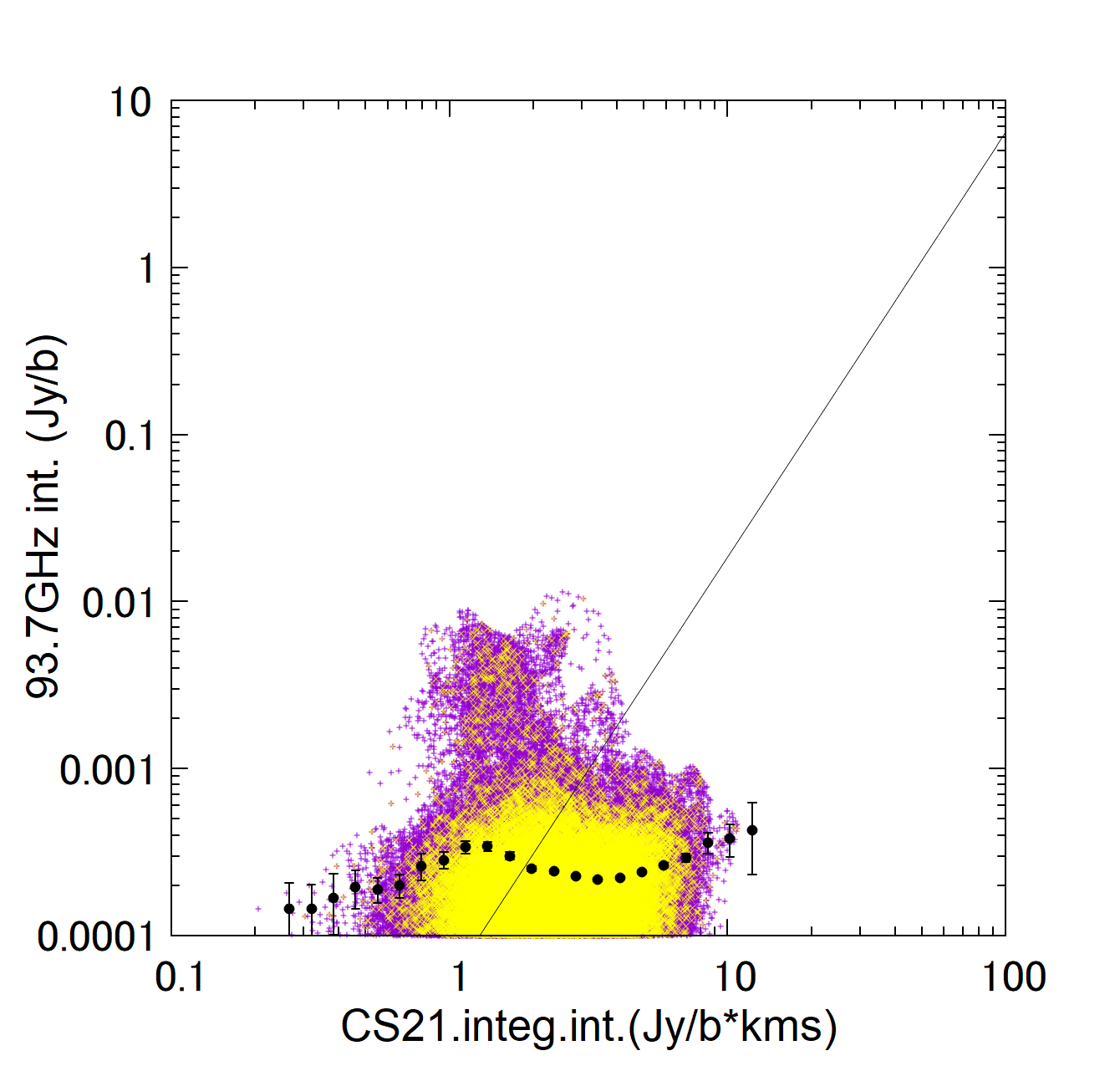}  \\
\vskip -3.5cm Sgr B3 \hs Sgr B2  \hs ~~~~Sgr B1 \hs Quiet E ~~~~~
\vskip 3cm     
\includegraphics[width=.24\lw]{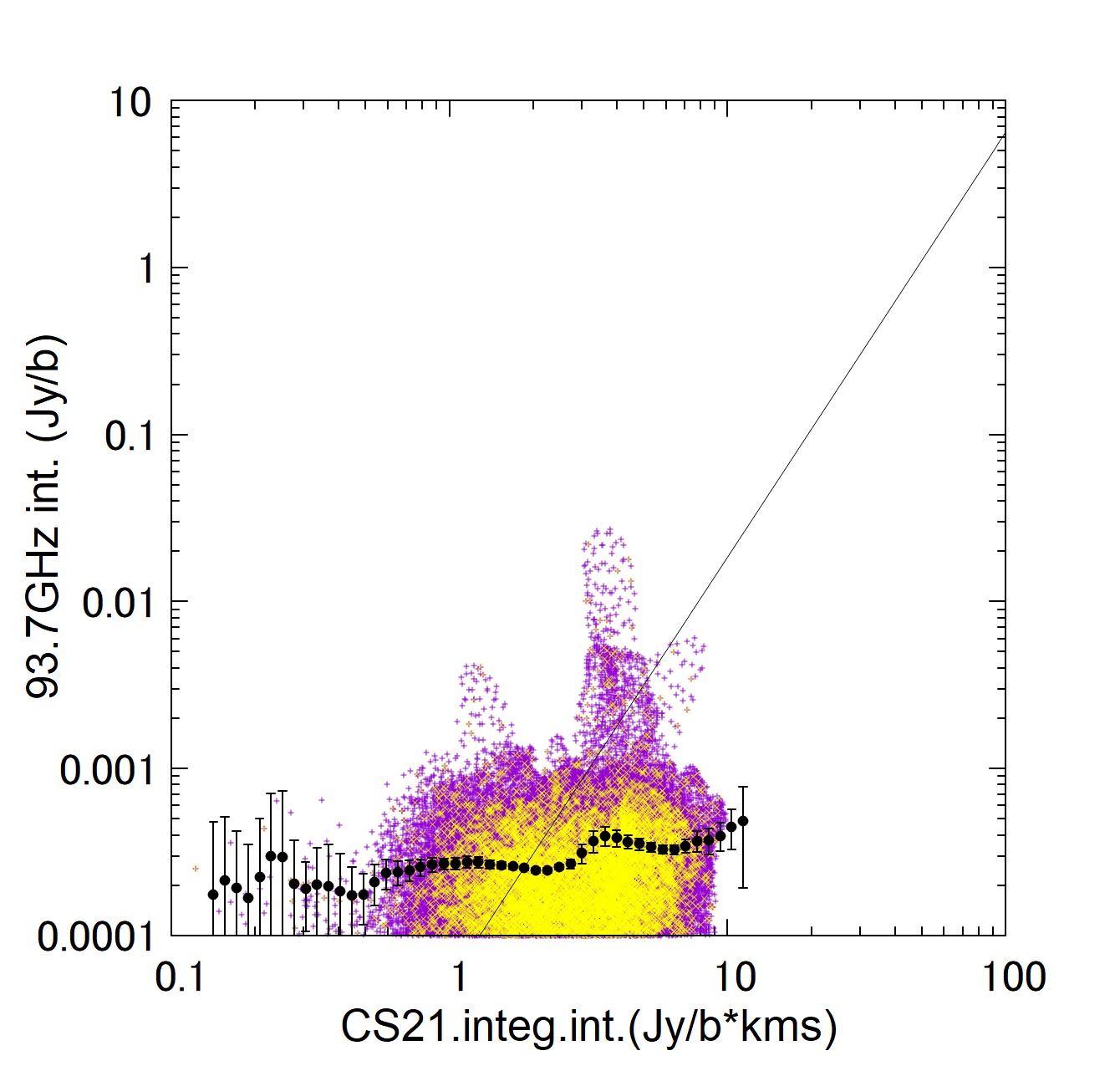} 
\includegraphics[width=.24\lw]{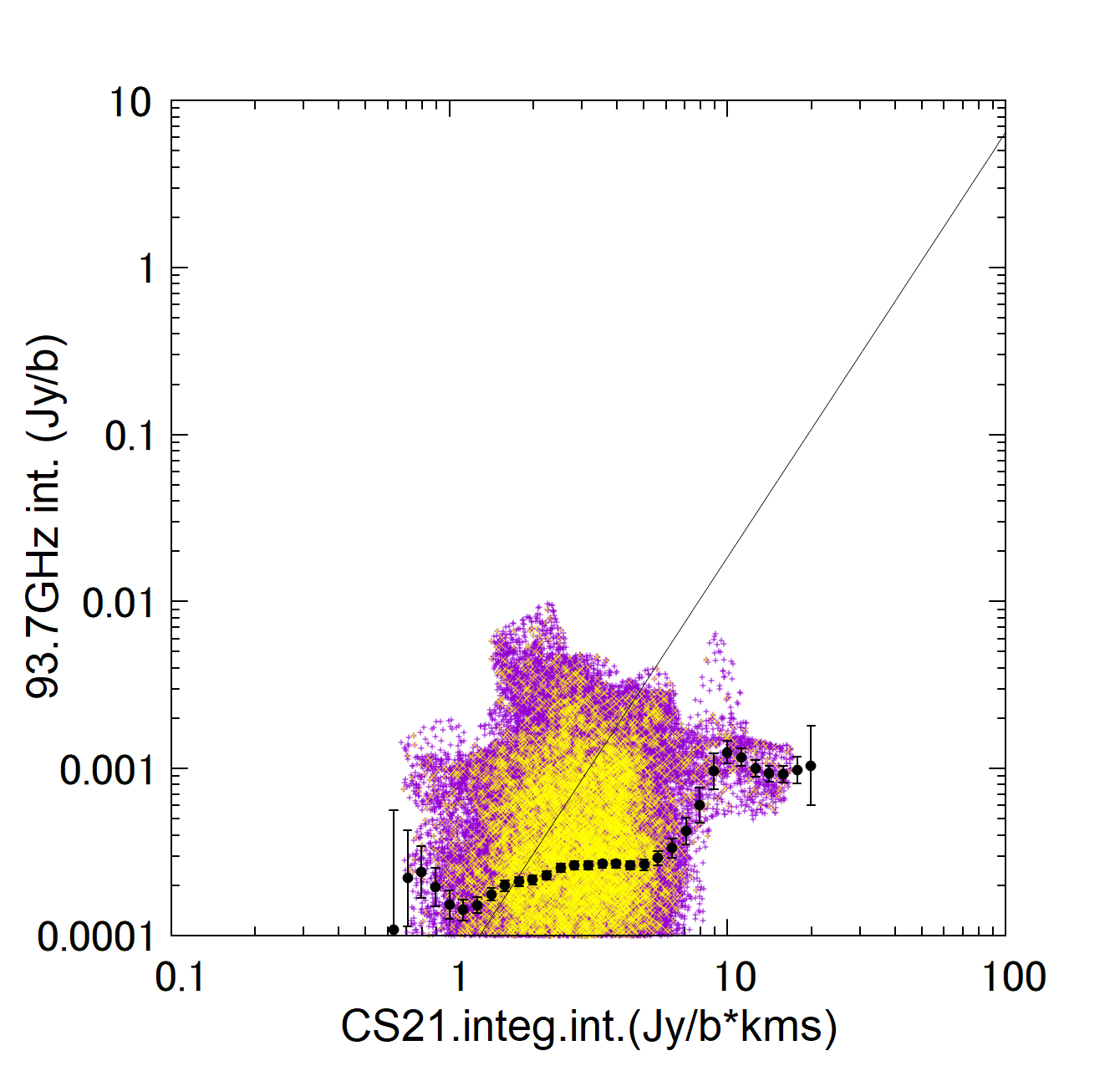}   
\includegraphics[width=.24\lw]{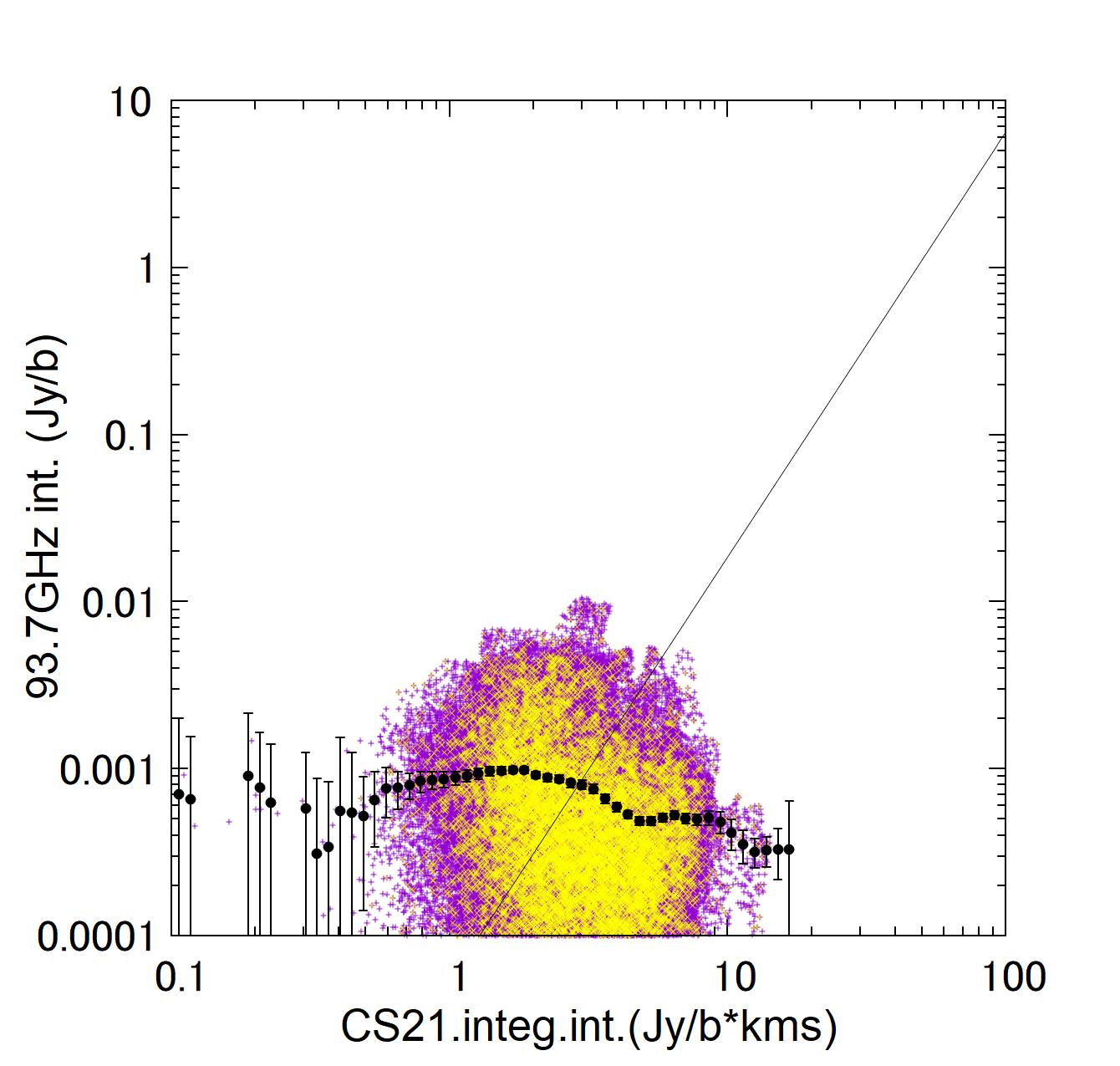} 
\includegraphics[width=.24\lw]{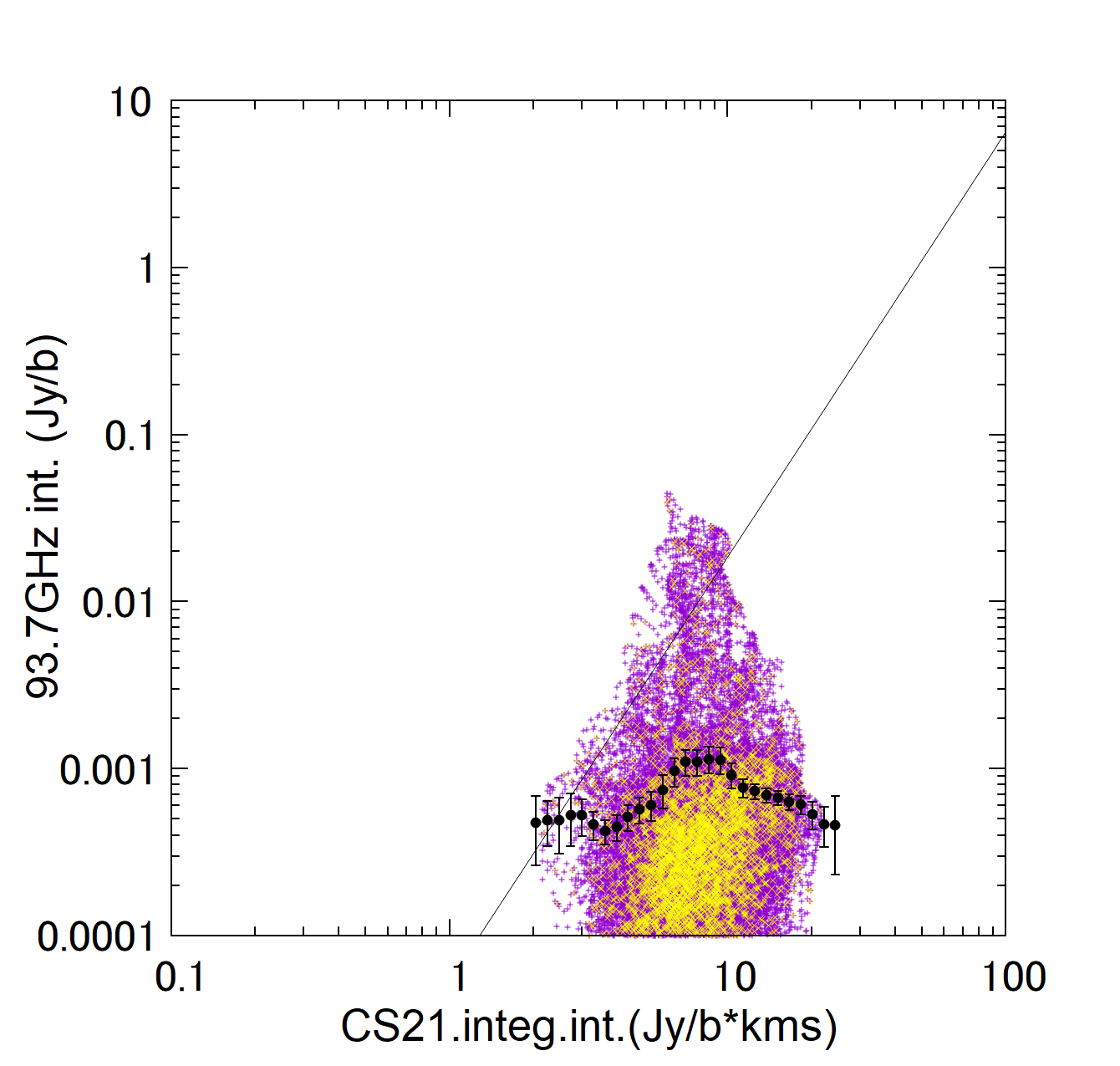} \\  
\vskip -3.5cm Brick \hs ~~~ Sickle/Pistol  \hs Bridge \hs 50kms, Sgr A HII \vskip 3cm \includegraphics[width=.24\lw]{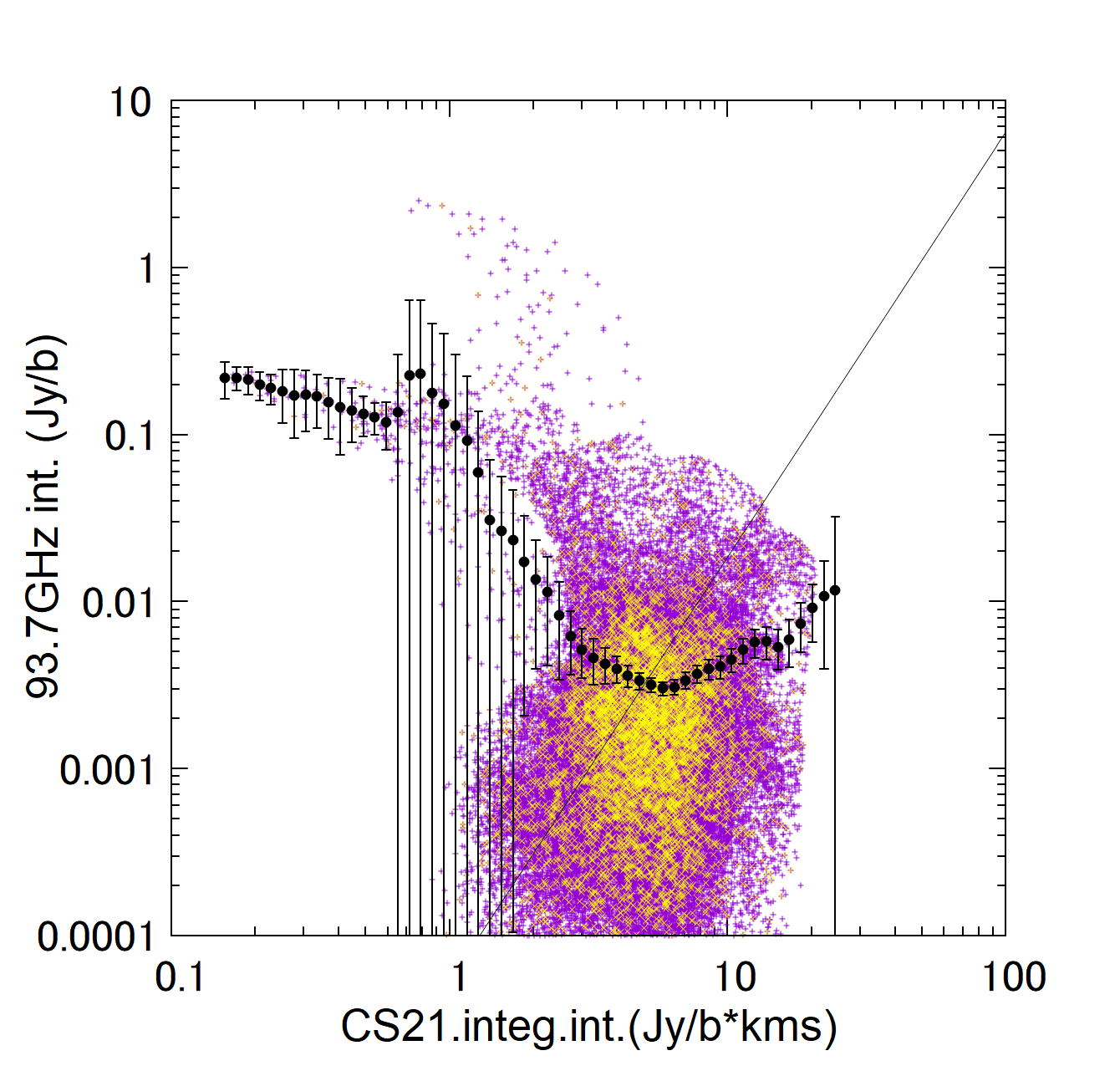} 
\includegraphics[width=.24\lw]{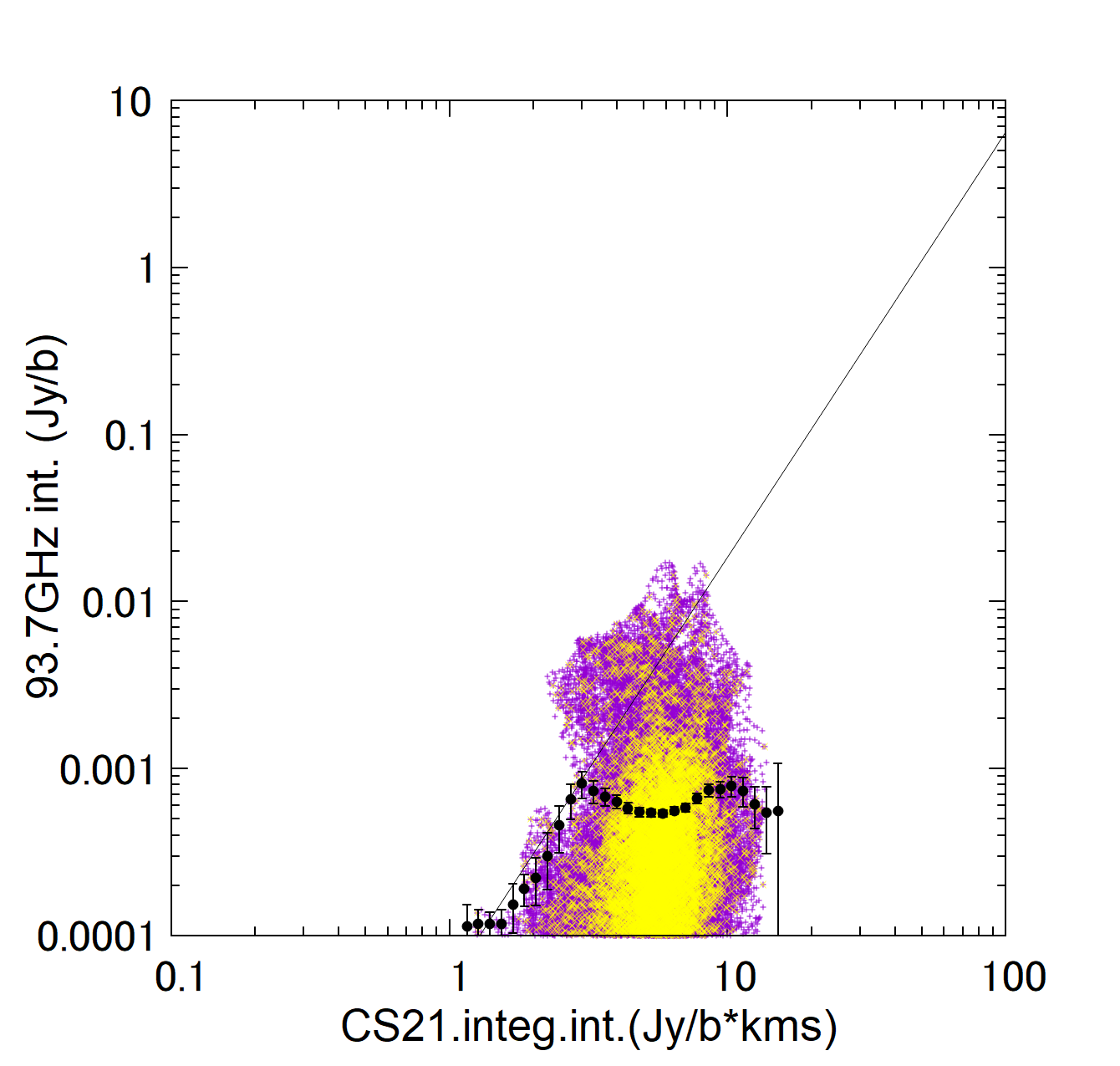}   
\includegraphics[width=.24\lw]{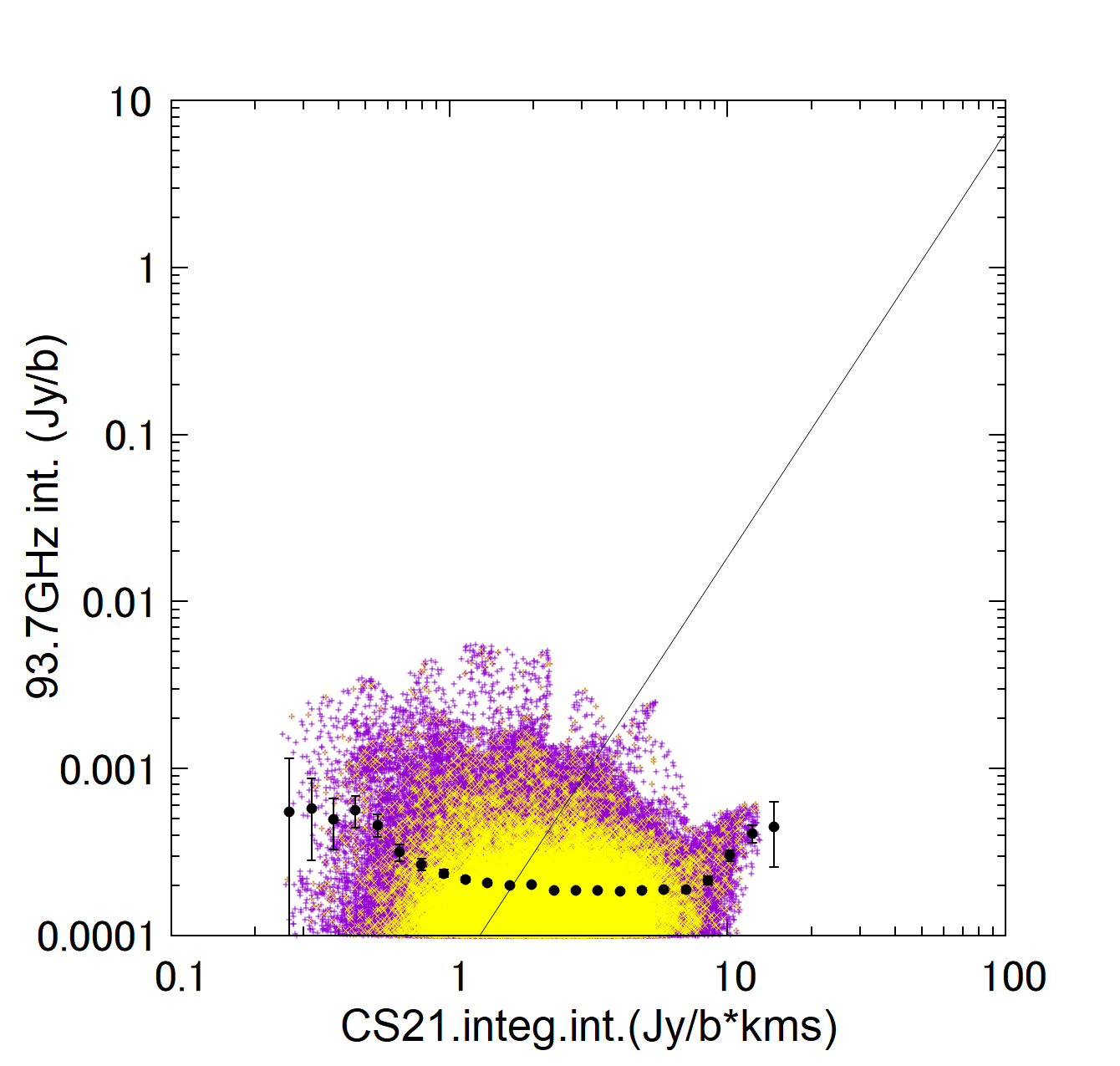}   
\includegraphics[width=.24\lw]{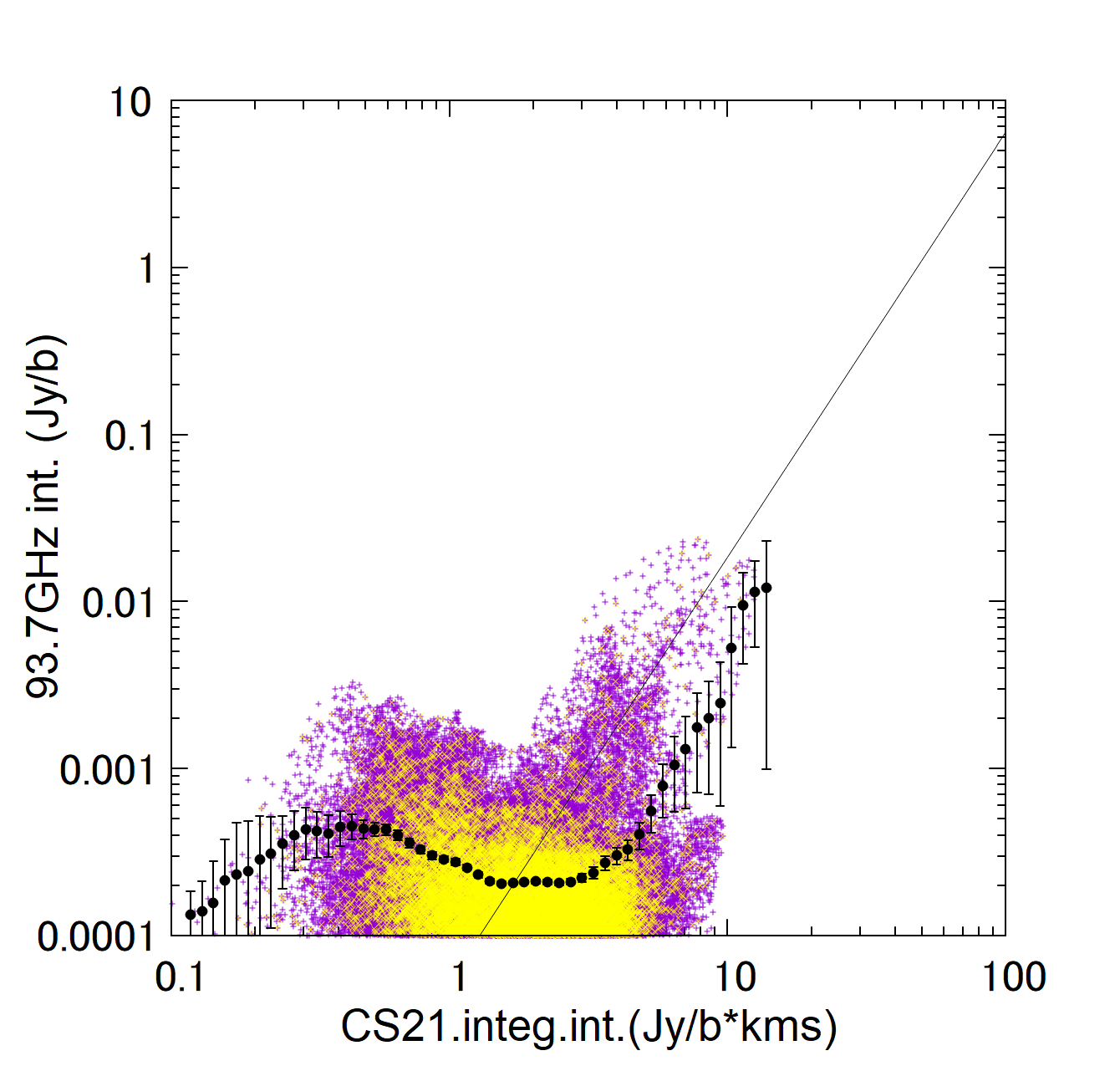} \\
\vskip -3.5cm Minispiral \hs 20kms, Isol. HII  \hs Quiet W \hs Sgr C ~~~~~~\vskip 3cm   
\end{center} 
\caption{{FMR} between 93.7 GHz continuum intensity and \cs integrated intensity for wide areas around individual representative regions shown in the top-left panel.
The black dots are running means using all points in each horizontal bin and standard error in linear vertical scaling (Note that the mean  was taken above the threshold to avoid region (C) .)
Saturated density areas are re-plotted by yellow dots every 10 data points and blue every 1000 of the violet points.
{Alt text: {FMR} around representative regions}
}
\label{fig:sch.indiv}   
\end{figure*}  

{\bf Sgr B3} : This is an off-plane extension of the molecular outskirts of the Sgr B2 complex and is quite calm in star formation without a forward branch.
However, a post SF branch extends at a steep negative slope.
The hyper-supernova explosion that drives the large molecular ring M+0.8-0.2 in this region \citep{2024A&A...691A..70N} 
may be a phenomenon related to the past SF activity that produced this inverse branch.

\begin{figure*}
\begin{center}      
{\bf Continuum to CS (partially opaque)}\\
\includegraphics[width=.4\lw]{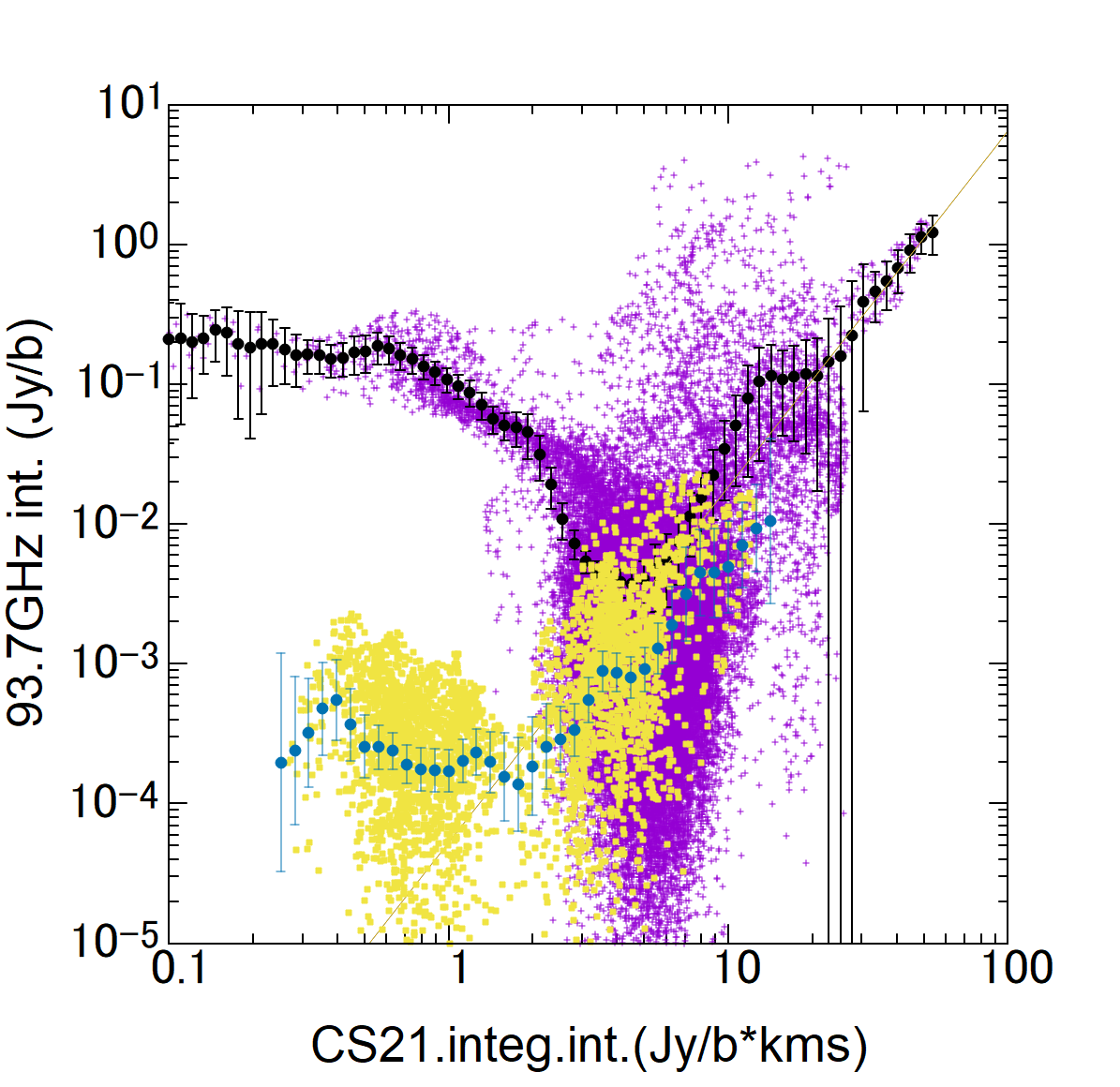}  
\includegraphics[width=.4\lw]{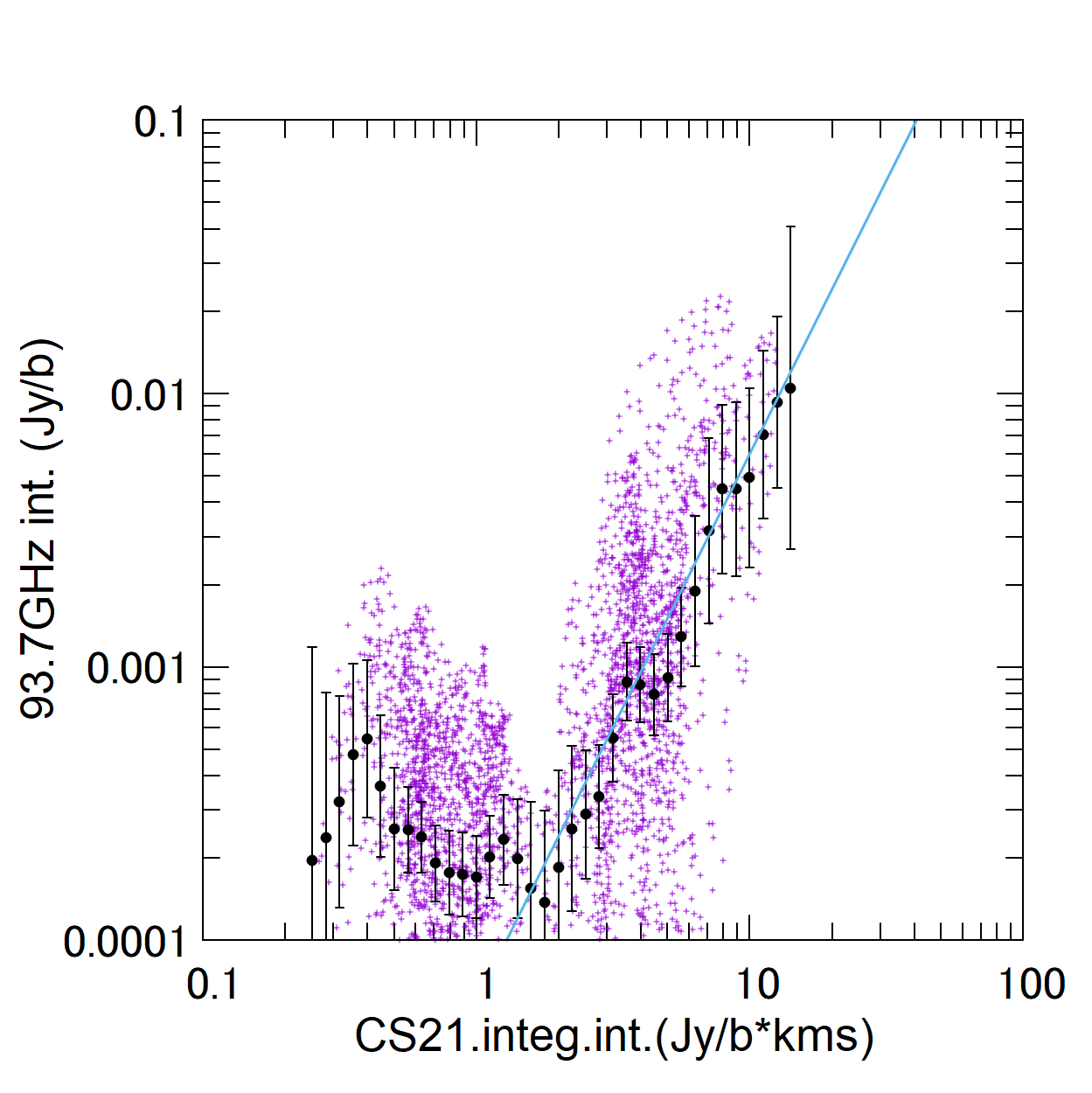}\\
\vskip -6cm Sgr B2, CS\hskip 6cm Sgr C center, CS \\
\vskip 6cm
{{\bf Continuum to HNCO (transparent line)}}\\
\includegraphics[width=.4\lw]{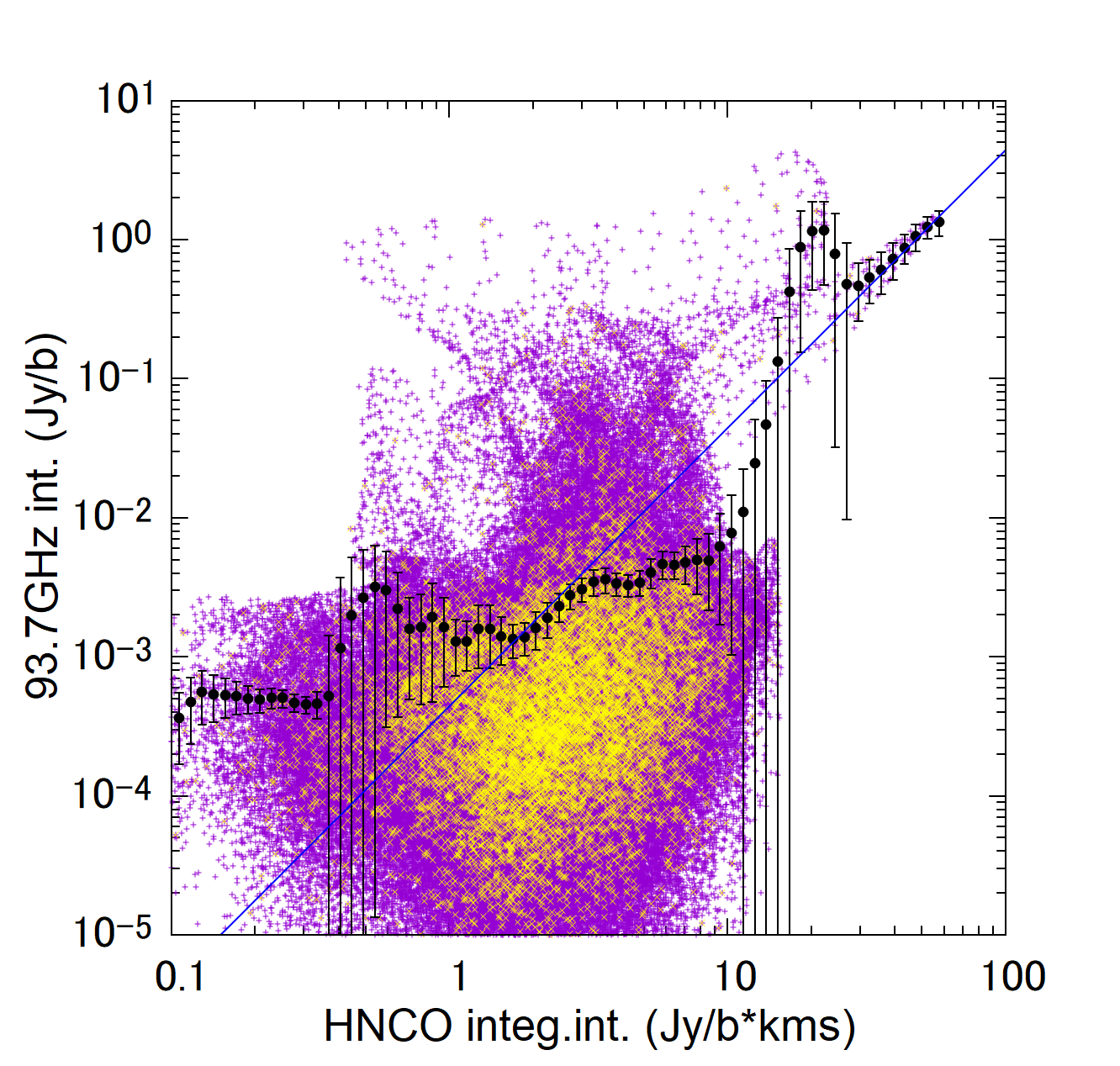}  
\includegraphics[width=.42\lw]{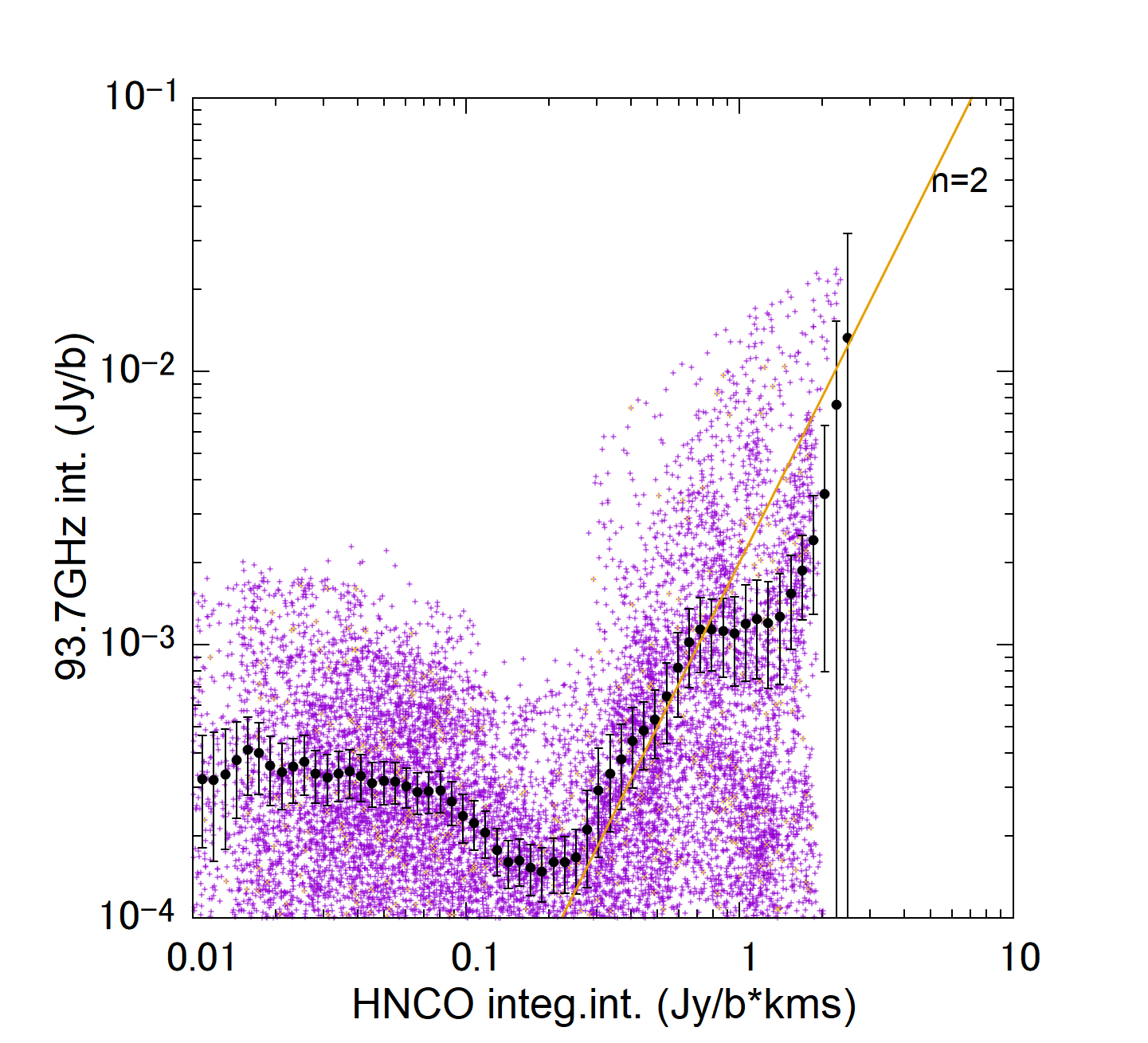}\\
\vskip -6cm Sgr B2, HNCO\hskip 5cm Sgr C center, HNCO \\
\vskip 6cm
\end{center} 
\caption{{[Top panels] {FMR}s (ACES SF diagram) in the \cs line for Sgr B2 (left) and Sgr C (right), which is partially opaque and appear as absorption against strong continuum backlight of HII regions.
The left plot for Sgr B2 is overlaid by Sgr C. 
[Bottom panels] Same, but in the HNCO line, which is transparent for the continuum emission. 
In all the panels, the forward branch shows up and aligns on about the same relation with $\alpha\sim 2$ as indicated by the straight lines.
However, the reverse branch appears only in the CS-continuum plot for Sgr B2, which is an artifact due to absorption of strong backlight-HII continuum emission, while it does not appear in the other panels.
{Alt text: Forward and reverse {FMR}s. }
}}
\label{fig:B2vsC}   
\end{figure*}

{\bf Sgr B2} : 
The {FMR} for Sgr B2 is enlarged on the left
panel of figure \ref{fig:B2vsC}.
The Sgr B2 plot is remarkably similar to that of the entire CMZ (figure \ref{fig:sch.cmz}).
This means that almost all the data points in region (A) are attributable to Sgr B2. 
Sgr B2 is exceptionally strong, while the other regions have much weaker intensity distributions; even adding them all together does not significantly alter the {FMR} for the CMZ. 
This indicates that most of the star formation activity at the Galactic Center is concentrated in the Sgr B2 region.
For example, the result for Sgr C is overlaid and enlarged in the right panel for comparison, showing that the continuum emission is two orders of magnitude weaker than that in Sgr B2.

It is also pointed out that the inverse and forward {FMR}s are more clearly observed in this plot, indicating that the plot for Sgr B2 is a mixture of two types of {FMR}s: 
The forward branch with a positive slope represents an on-going SF region in the densest molecular cloud. 
The inverse {FMR} branch with a negative slope is an artifact due to either the absorption of backlight HII continuum emission by the foreground cloud or erosion of molecular cloud bu HII expansion. 

{\bf Sgr B1}: The forward SF branch is missing, possibly implying that Sgr B1 is a 'post-SF' site.

{\bf Quiet regions E and W}: In these regions, there appear to be no particular \h40 regions. Accordingly, the {FMR}s are very calm, with low molecular column densities.

{\bf Brick}: This cloud lacks the SF branch; hence, the SF is not so strong..

{\bf Sickle/Pistol} : A weak forward-SF nature is observed, suggesting that these are on-SF regions, but overall SF does not seem very strong.

{\bf Bridge (thermal filaments)}: This is composed of extended HII regions, with no signs of active SF.

{\bf 50-\kms cloud and Sgr A HII regions}: HII regions are relatively bright, and the gas density is high, but no {FMR} alignment is recognized.

{\bf CND and Minispiral}: This is the central part of the CMZ and shows a similar {FMR} to that of Sgr B2.
However, the forward branch is much shorter and weaker, indicating that the cloud collision mechanism does not apply here.
On the other hand, the inverse branch is prominent, with HII regions destroying the surrounding clouds.

{\bf 20-\kms cloud}: This is a high density molecular region without clear SF branch.

{\bf Sgr C}: The {FMR} is shown in figure \ref{fig:B2vsC} in  comparison with Sgr B2 and is enlarged in the bottom panel.
The vertical scale is 1/100 of that of the other panels.
In Sgr C, the forward branch is prominent, indicating that on-going star formation dominates.

\ss{{FMR}s of the central parsecs of Sgr B2, B1 and Sgr C}

In the previous sections, we dealt with the average values of individual regions of 20–30 pc in size. 
As a result, the properties of individual HII regions were smoothed out, and the individuality of each region has weakened. 
In this subsection, we create and compare {FMR}s limited to $2 \epc \times 2 \epc$ squared areas for Sgr B2 North, Main, and South, Sgr B1, and Sgr C.

\begin{figure*}
\begin{center}  
\includegraphics[width=.33\lw]{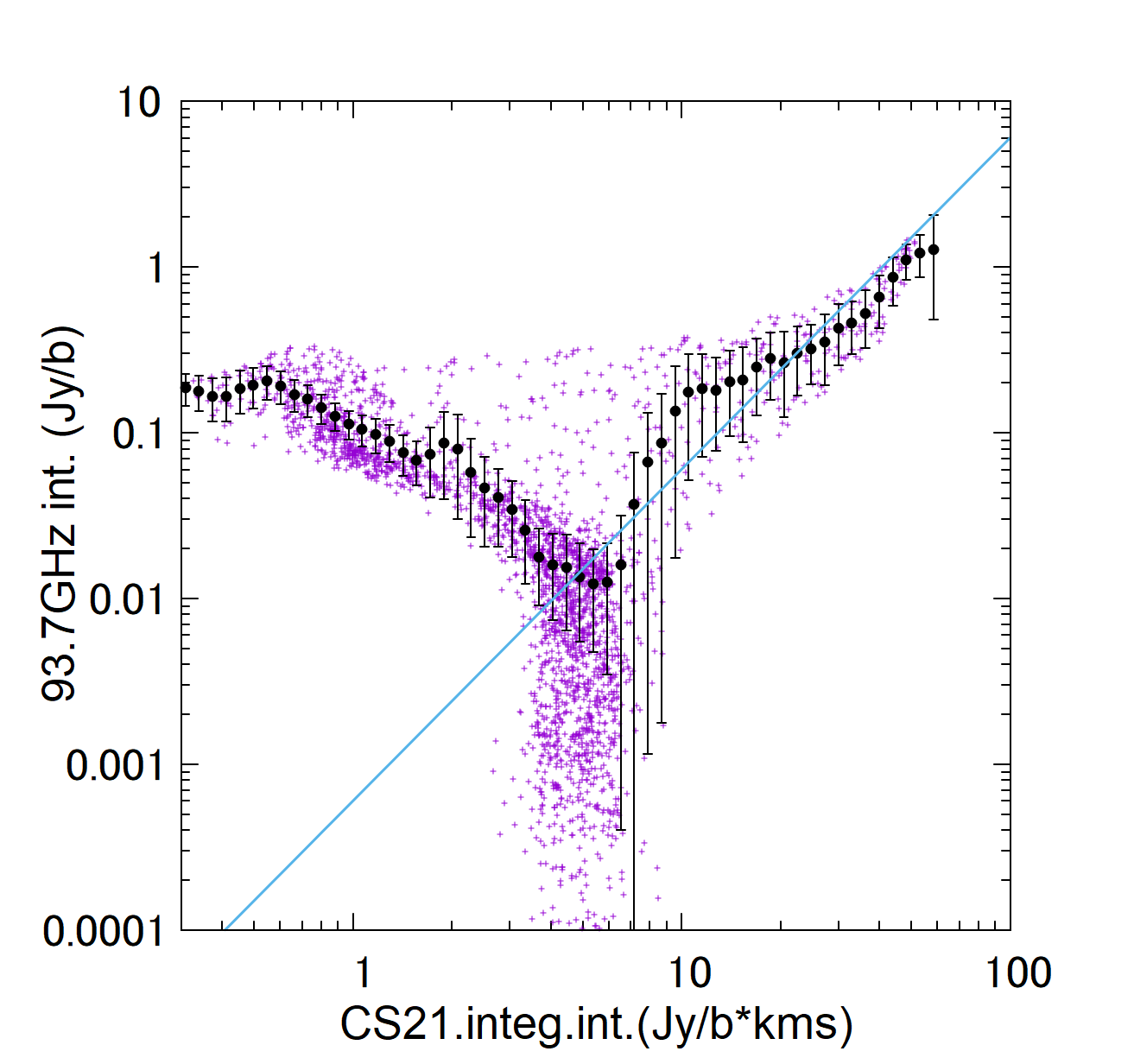}   
\includegraphics[width=.33\lw]{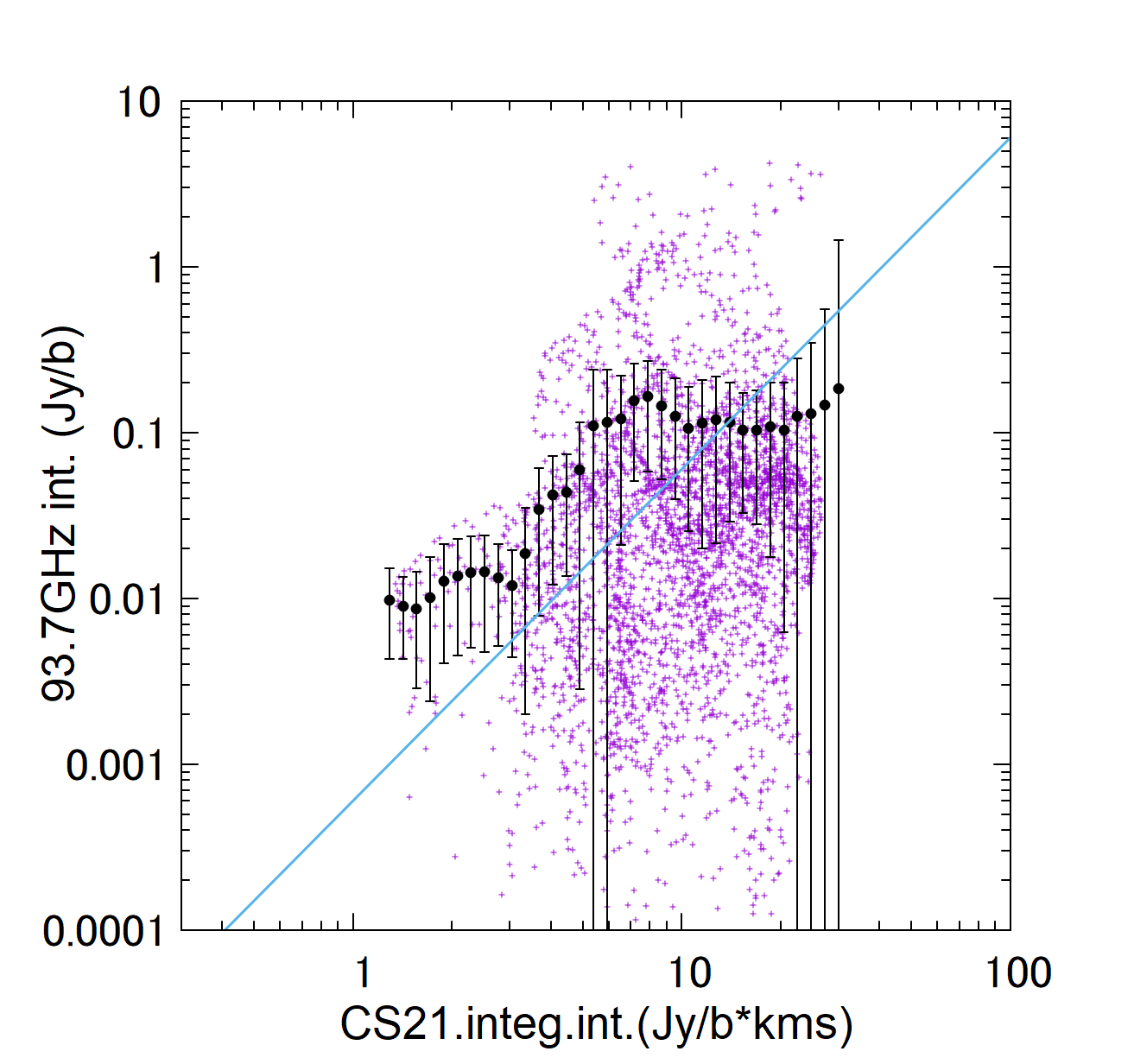}  
\includegraphics[width=.33\lw]{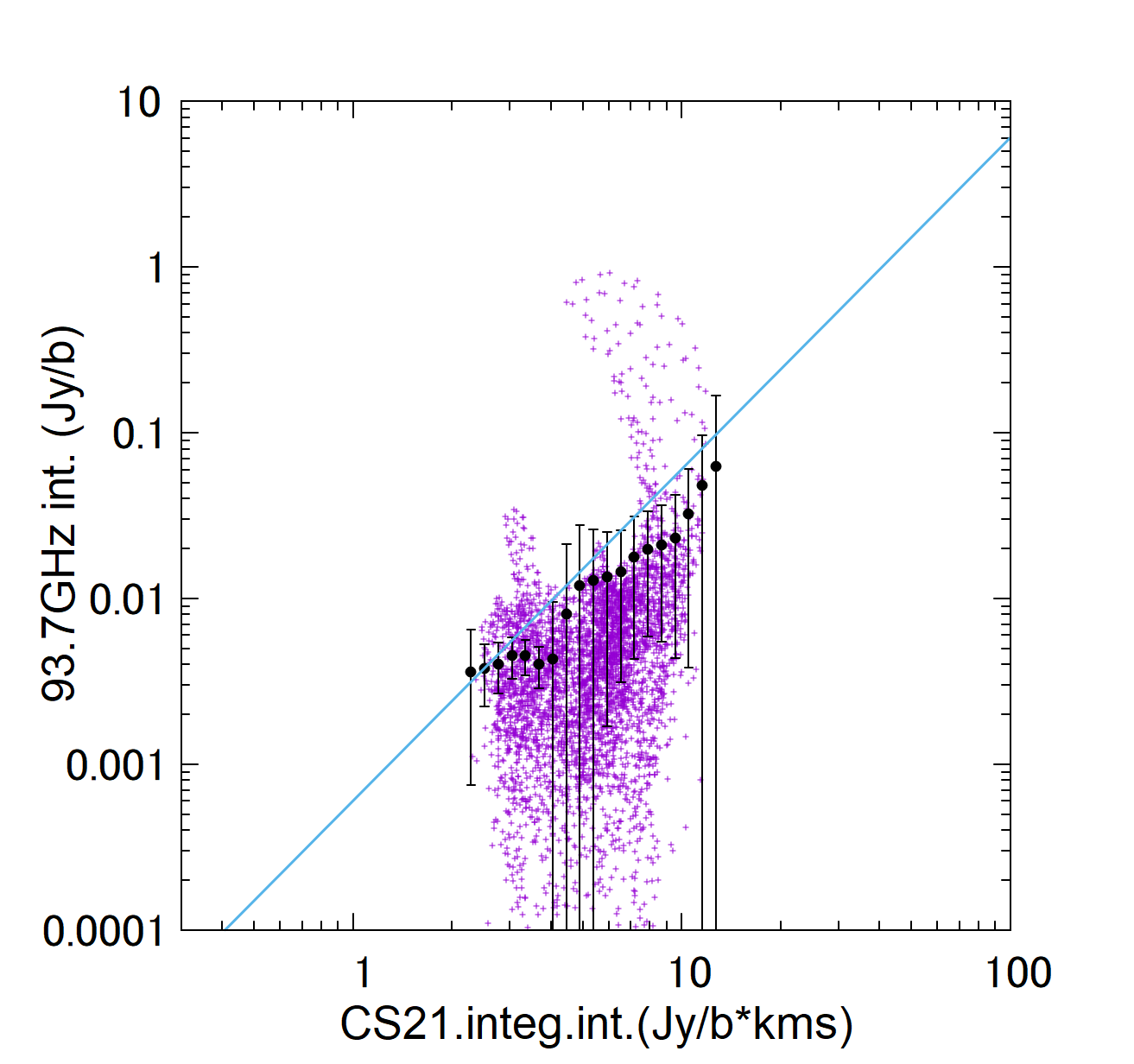}   \\
\vskip -4.5cm \hskip -.5cm Sgr B2 North (2 x 2 pc)\hskip 3cm Sgr B2 Main (2x2 pc)\hskip 3cm Sgr B2 South (2x2 pc)\\
\vskip 4cm
\includegraphics[width=.33\lw]{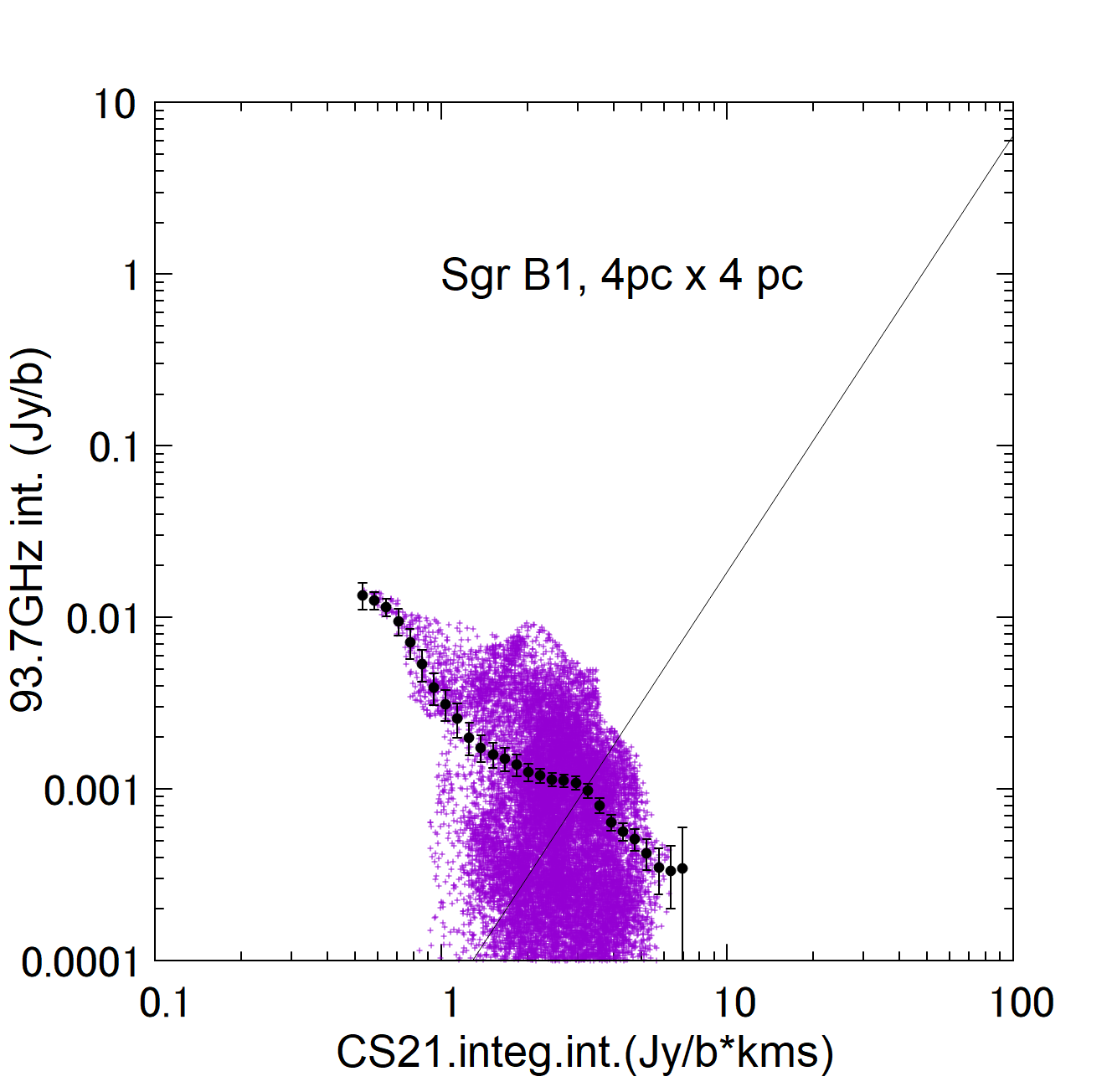}  
\includegraphics[width=.33\lw]{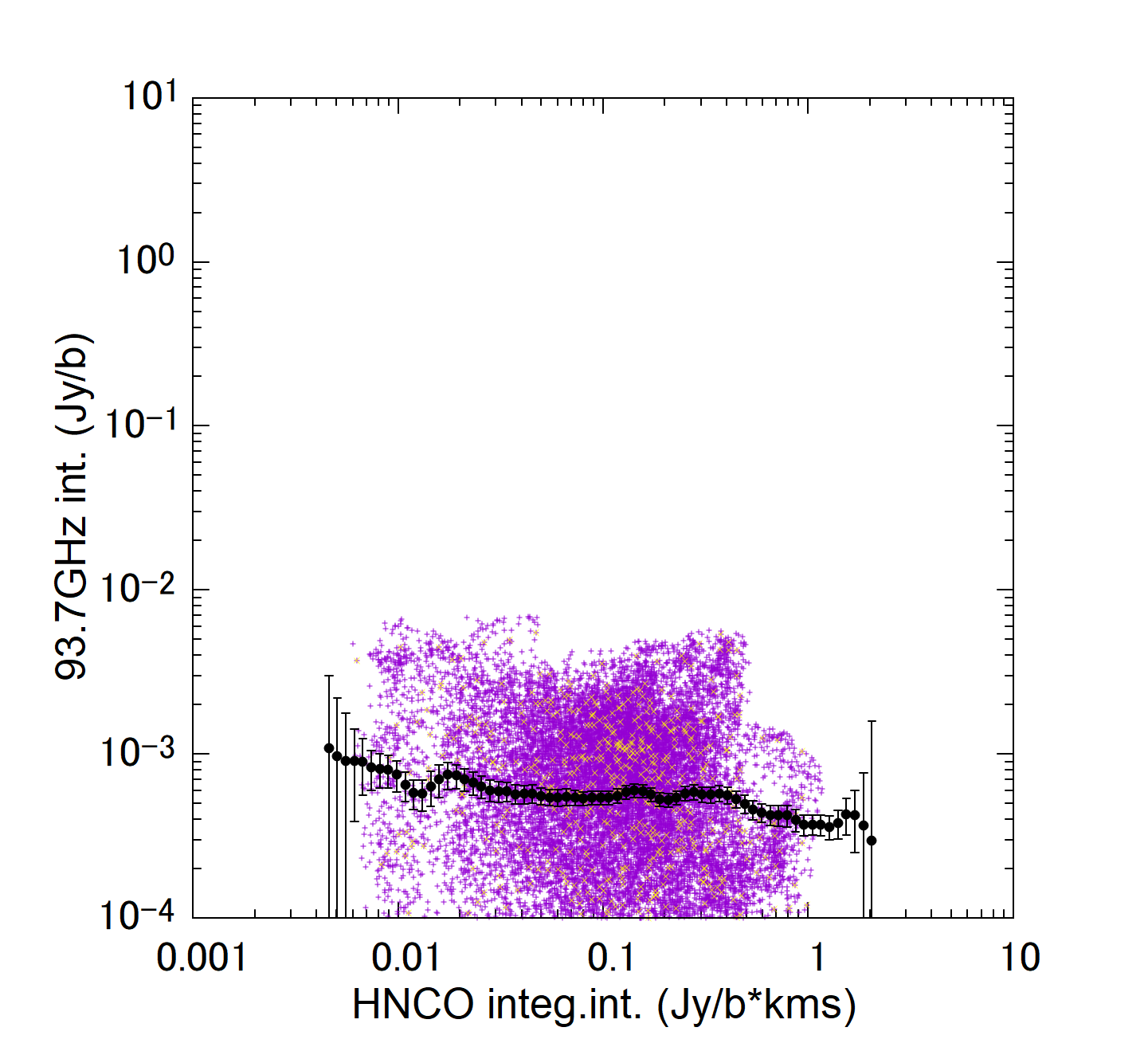}    
\includegraphics[width=.32\lw]{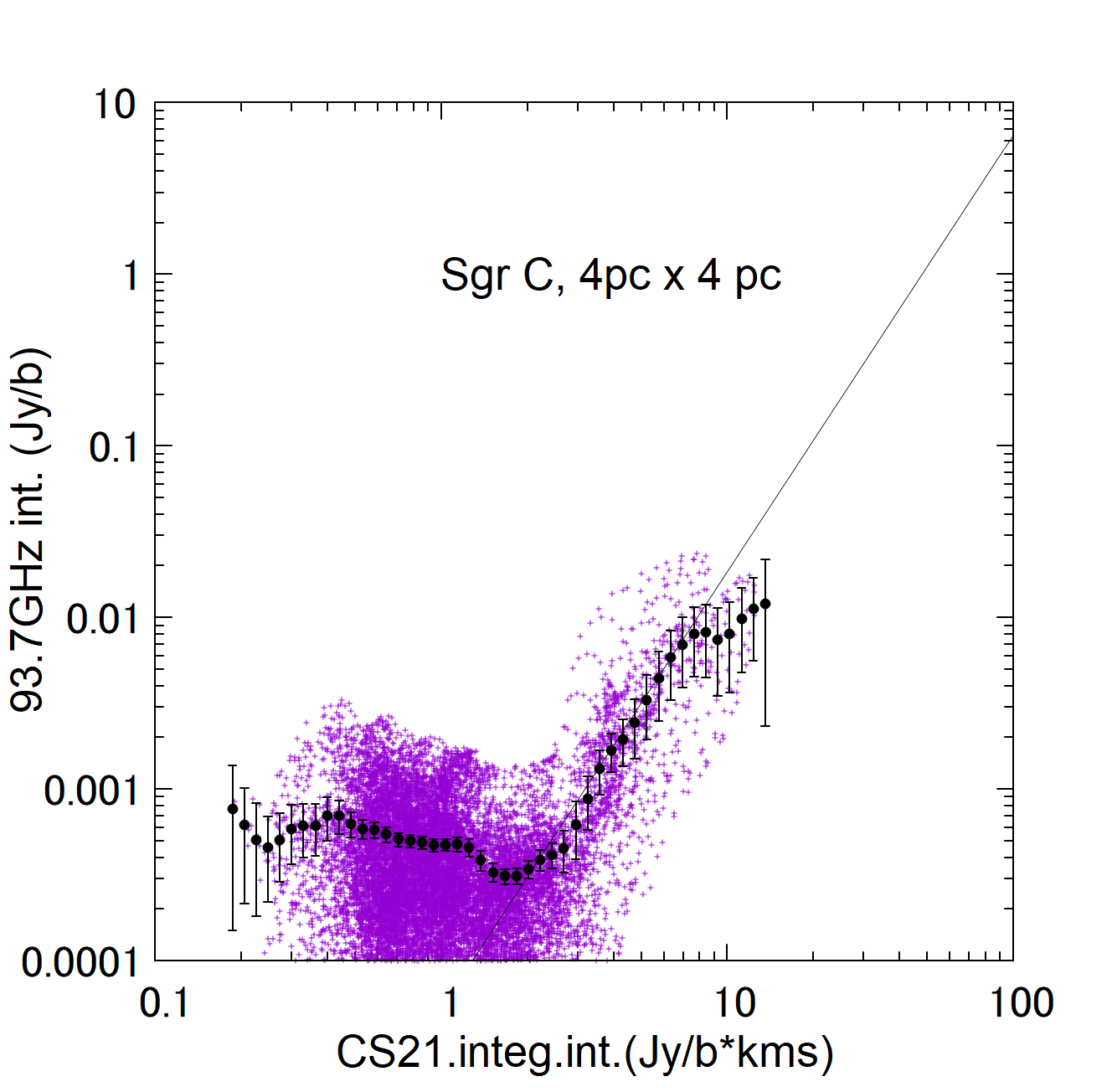}    \\

\vskip -4.5cm  (Sgr B1, HNCO)\\
\vskip 4cm
\end{center} 
\caption{{{FMR}s in $2\epc \times 2\epc$ regions centered on Sgr B2 N, B2 M and B2S, and $4\epc \times 4\epc$ on Sgr B1 and Sgr C in CS lines except for the bottom-middle small panel in the transparent HNCO line for Sgr B1.
Straight lines indicate a power-law relation with $\alpha=2$. 
{Alt text: {FMR}s. }
}}
\label{fig:sch.comp.up}   
\end{figure*}

Figure \ref{fig:sch.comp.up} displays these plots on the same scale.
The bimodal property of the {FMR} is more evident in this figure.
The straight line is a fit to the forward {FMR} with $\alpha=2$ for reference, approximately fitted to Sgr B2 North.
A similar forward relation with about the same slope of $\alpha\sim 2$ is observed in B2 Main, B2 South, and Sgr C, while the vertical intensities vary by an order of magnitude, with B2 Main being the highest.

Sgr B1 lacks the forward branch not only in the central $4\epc \times 4\epc$ area but also in the larger area of $\sim 20\epc \times 20\epc$ square, as shown in figures \ref{fig:sch.indiv} and \ref{fig:sch.comp.up}.
Therefore, Sgr B1 is a unique SF region where there is no on-going star formation; maybe, the whole Sgr B1 is a post-SF region.

\section{{FMR} in the position-velocity diagrams (PVD)}

We have so far dealt with the {FMR}  using the radio continuum emission and integrated molecular line intensity maps projected onto the sky.
However, since the CMZ is a flattened disk viewed edge on, star-forming regions and molecular clouds along the line of sight are spatially overlapping, and the {FMR} is also smoothed.
Therefore, in this section, we investigate the {FMR} using the line emissions alone, considering three-dimensional information that takes into account the extension in the velocity direction on the position-velocity diagrams.

\begin{figure*}
\begin{center}    
PVD in \h40 (red) and \cs (green) line peak intensities \\
\includegraphics[width=\lw,height=.3\lw]{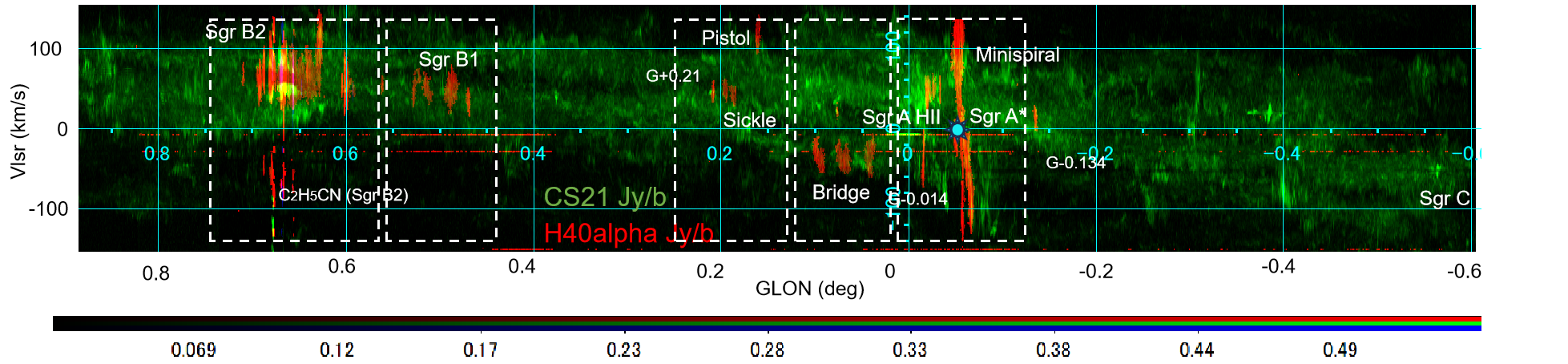}   \\
\includegraphics[width=.95\lw]{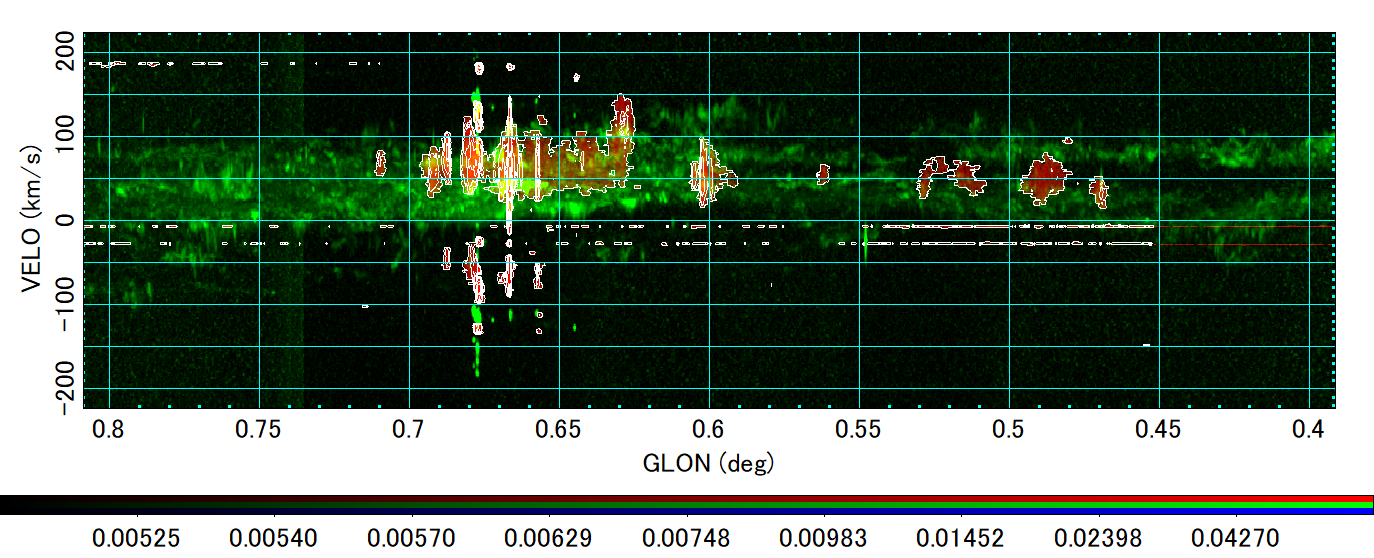}  \\
\includegraphics[width=.95\lw]{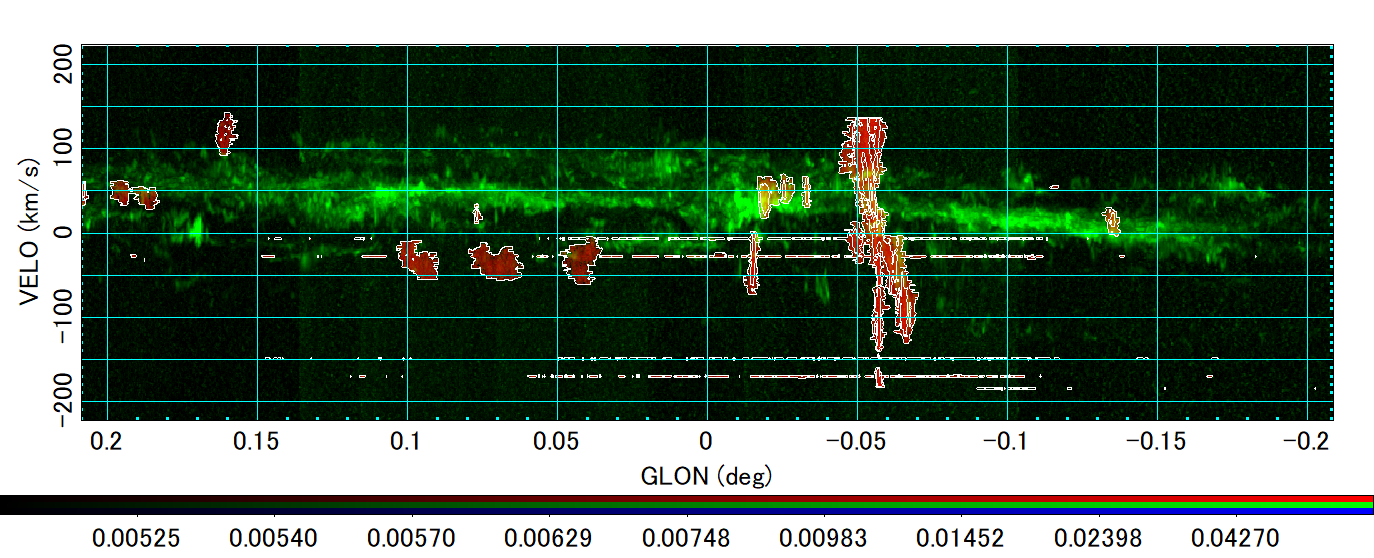}    
\end{center} 
\caption{[Top]   Longitude-velocity diagram in the \h40 in red and \cs lines in green.
[Middle] Same, but enlarged around Sgr B1 and B2. 
[Bottom] Same, but around GC.
{Alt text: Continuum map and LVD in \h40 and \cs line intensities. }
}
\label{fig:pvd}   
\end{figure*}

The top panel of figure \ref{fig:pvd} shows position-velocity (PVD) or longitude-velocity diagrams (LVD) of the CMZ in the \h40 line peak intensities.
The second panel shows an overlay of the \h40 LVD in red on the \cs\ LVD in green.
The representative SF regions are indicated by their names, and squares represent the regions in which the {FMR}s are obtained.
The 2nd and bottom panels are enlargements with contours for \h40 intensity in order to investigate the correlation between the recombination and molecular line structures.

Only in the Sgr B2 region is the correlation between the RRL and molecular line intensity distributions clearly recognized.
However, the \cs\ line is significantly affected by the absorption against the continuum emission of Sgr B2.
For this absorption, the \h40 intensity peaks do not necessarily coincide with \cs line peaks.
On the other hand, the correlation is not evident in the other regions.

\begin{figure*}
\begin{center}     {\bf PVD {FMR}}\\
\includegraphics[width=.33\lw]{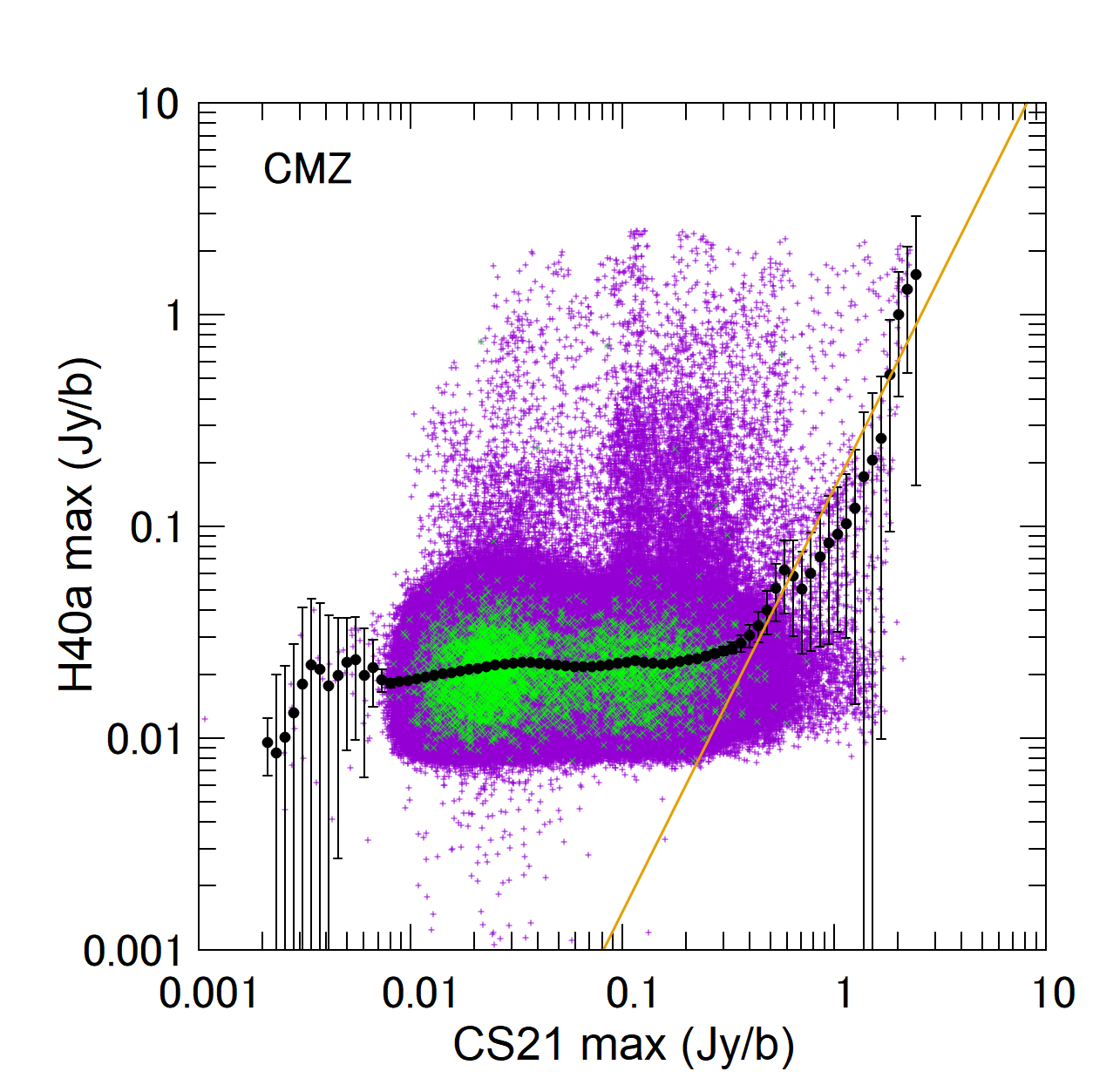}   
\includegraphics[width=.33\lw]{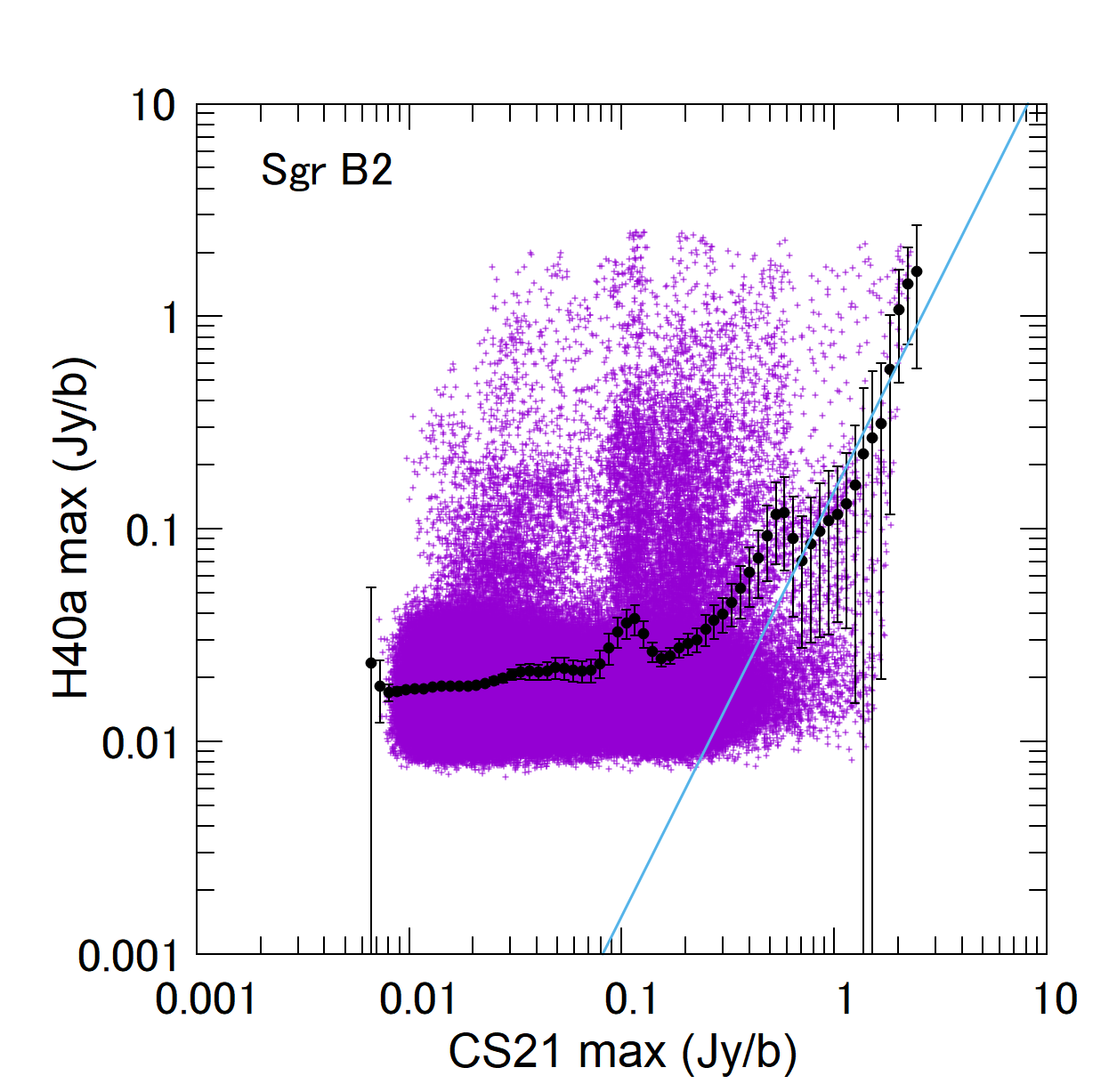}  
\includegraphics[width=.33\lw]{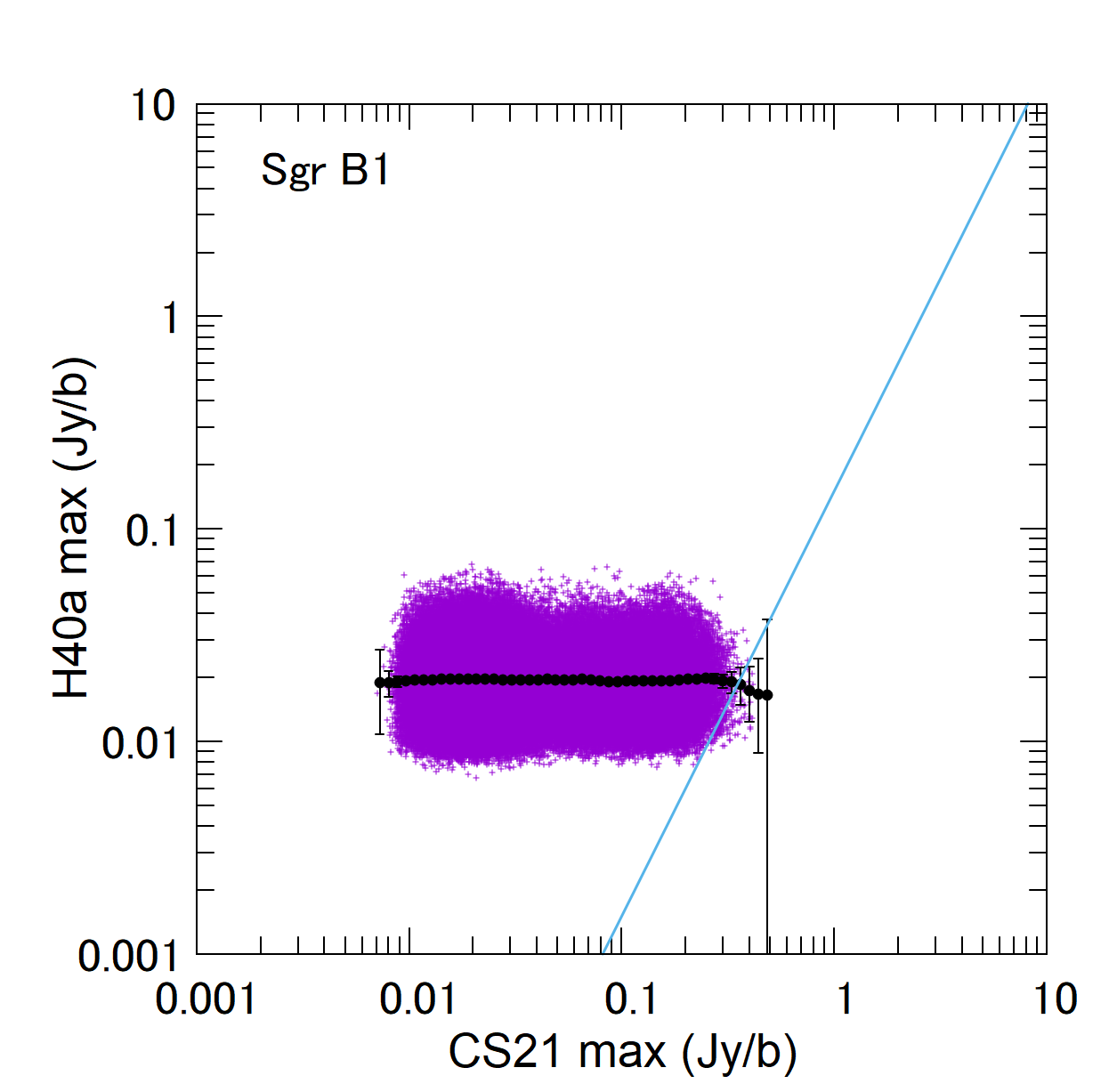}   \\
\includegraphics[width=.33\lw]{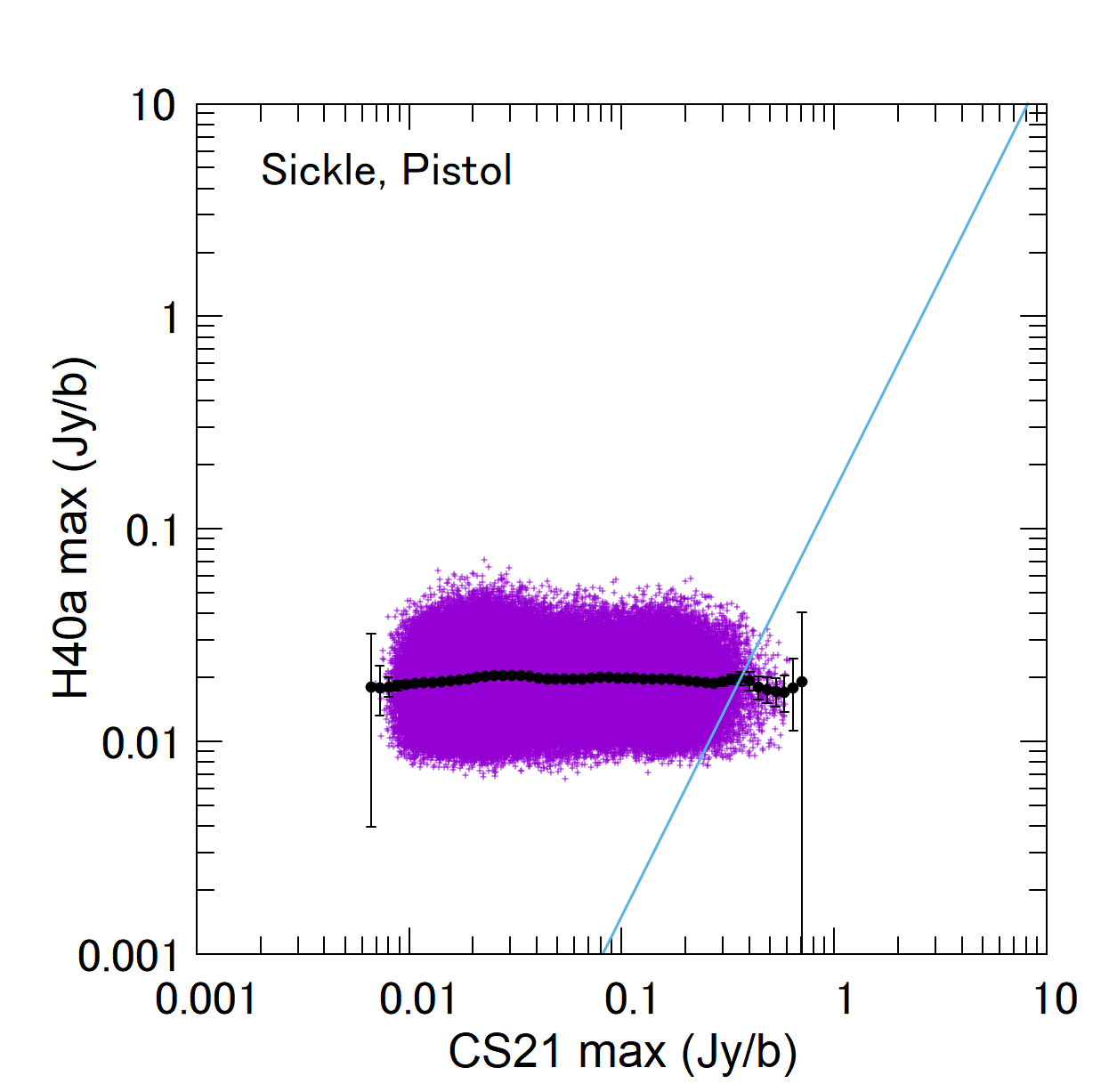}  
\includegraphics[width=.33\lw]{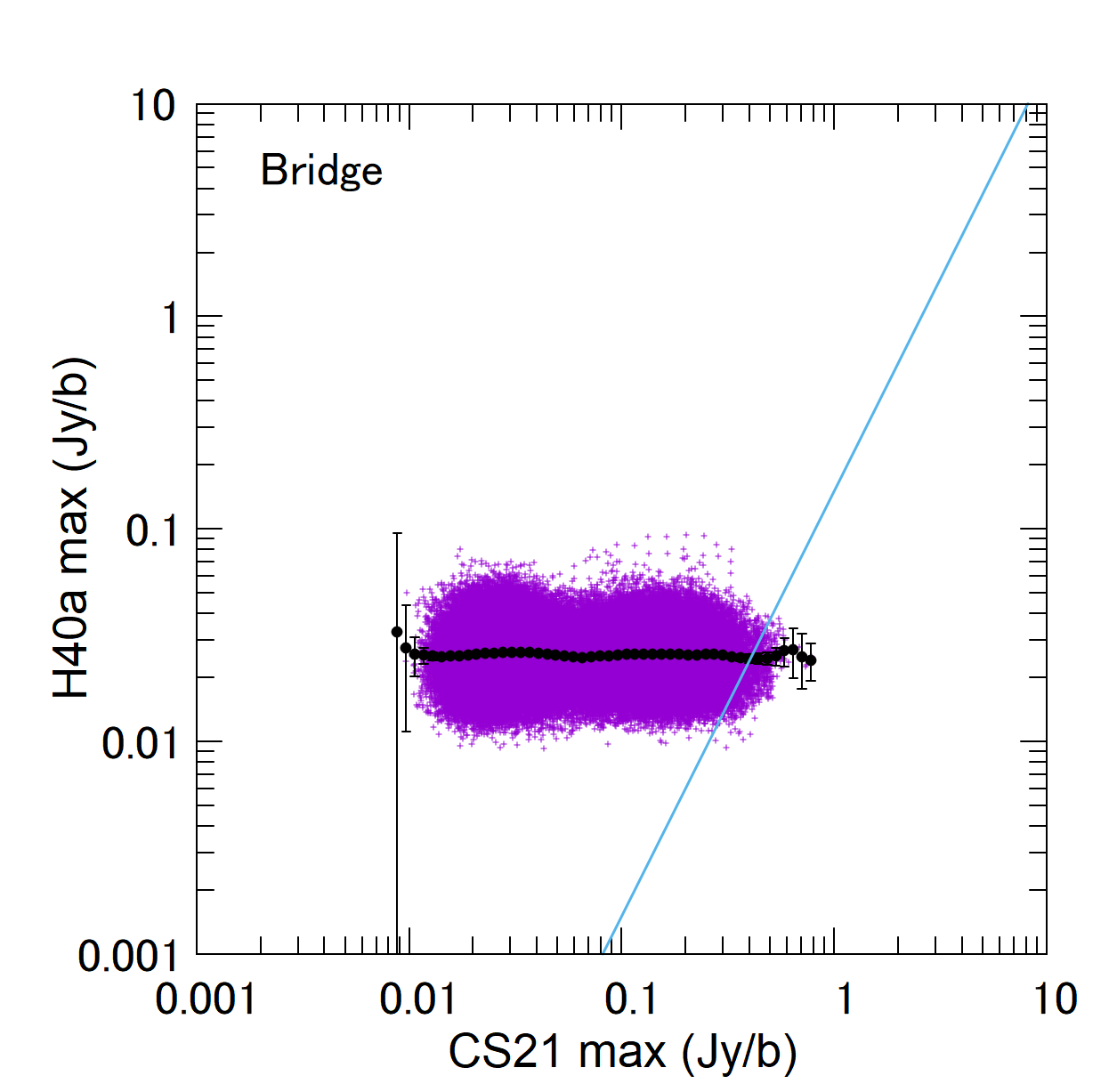}   
\includegraphics[width=.33\lw]{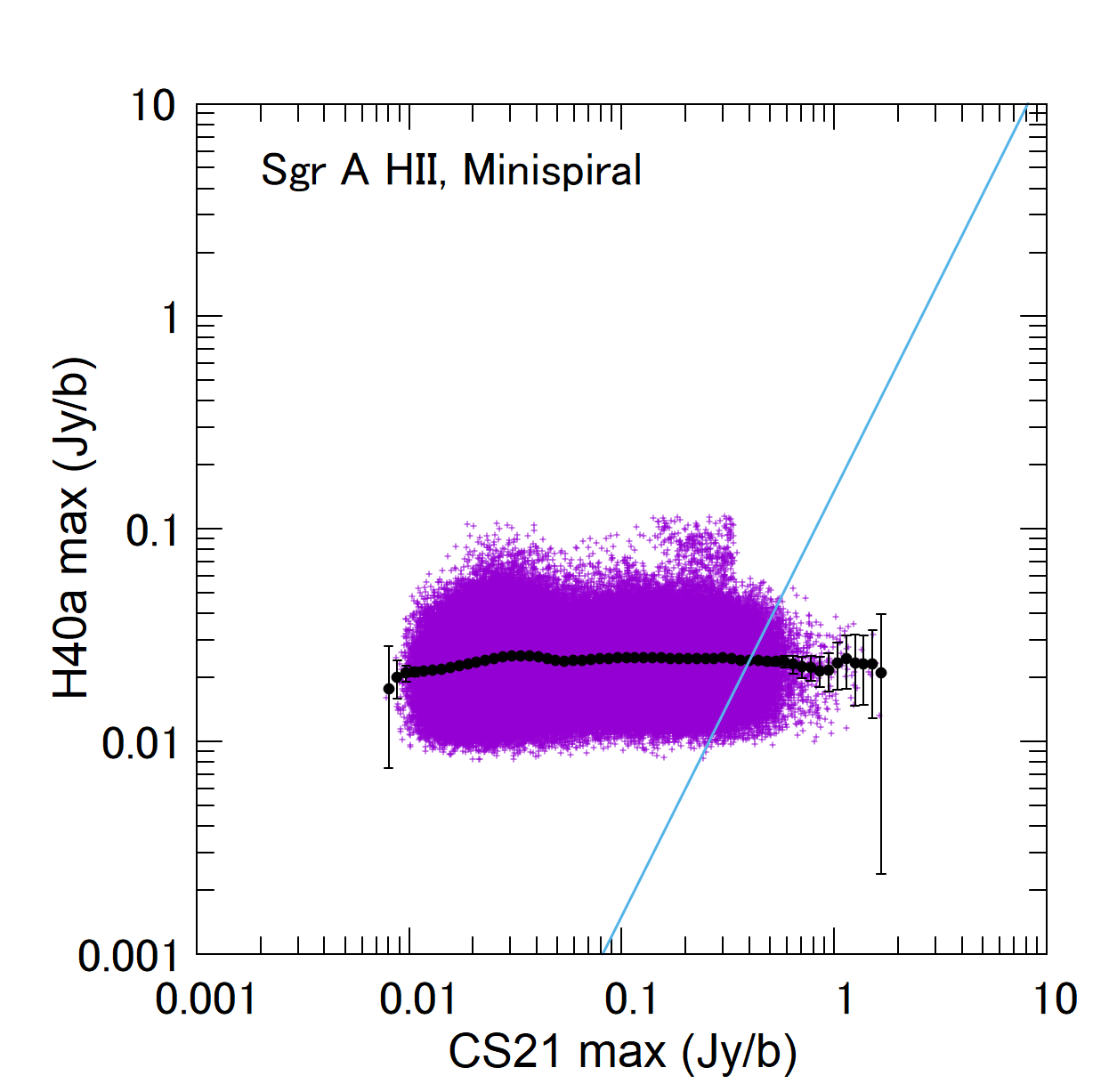}   
\end{center} 
\caption{{FMR} from PVDs.
{Alt text: Continuum map and LVD in \h40 and \cs line intensities. }
}
\label{fig:sch.pv}   
\end{figure*}

Nevertheless, we have created the {FMR}s and show the results in figure \ref{fig:sch.pv} for the individual squared regions indicated in figure \ref{fig:pvd}.
As expected, only Sgr B2 and the entire CMZ show a forward {FMR}, which is fitted with a slope index $\alpha \sim 2$, as indicated by the straight line.
Figure \ref{fig:sch.pv} shows the running mean of the relation for the forward branch, along with the line with $\alpha=2$.
On the other hand, the other regions do not exhibit clear relationships.

%%%%%%%%%%%%%%%%%%%%%%%%%%%%%%%%%%%%%%%%%%%
%\section{TT plots using different molecular lines}
%%%%%%%%%%%%%%%%%%%%%%%%%%%%%%%%%%%%%%%%%%%%%%%
\section{Star-formation relation }  
\ss{$EM$-based SF relation with $\alpha=2$}
We have obtained various $TT$ plots between the emission measure, 93.7 GHz radio continuum emission, \h40 peak and integrated intensities, and \cs\ integrated line intensity.
The former four quantities are shown to be linearly correlated with each other, and any of them can be used to represent the star formation rate.

Since the 93.7 GHz continuum map is most sensitive to thermal emission regions, such as HII regions, we used it to seek the general properties of the $TT$ plot over the CMZ. 
However, it is less directly representative of the SFR than \h40 and $EM$ maps.
The $EM$ map represents the star formation rate almost directly, as it measures the exciting UV photon densities from the newly born OB stars while being less sensitive to the extended and fainter HII regions.

\begin{figure*}
\begin{center}     
\includegraphics[width= .49\lw]{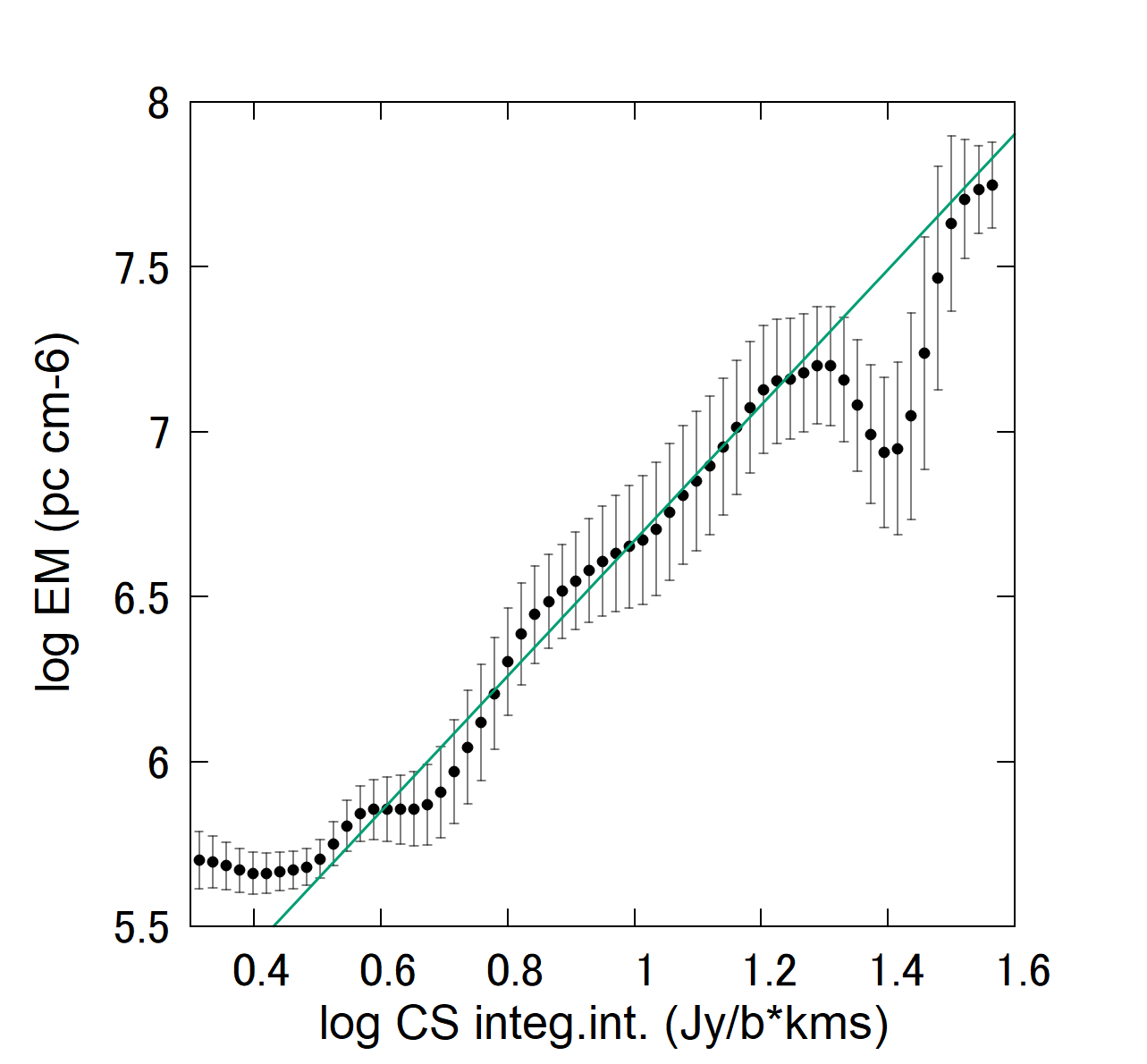}  \includegraphics[width= .49\lw]{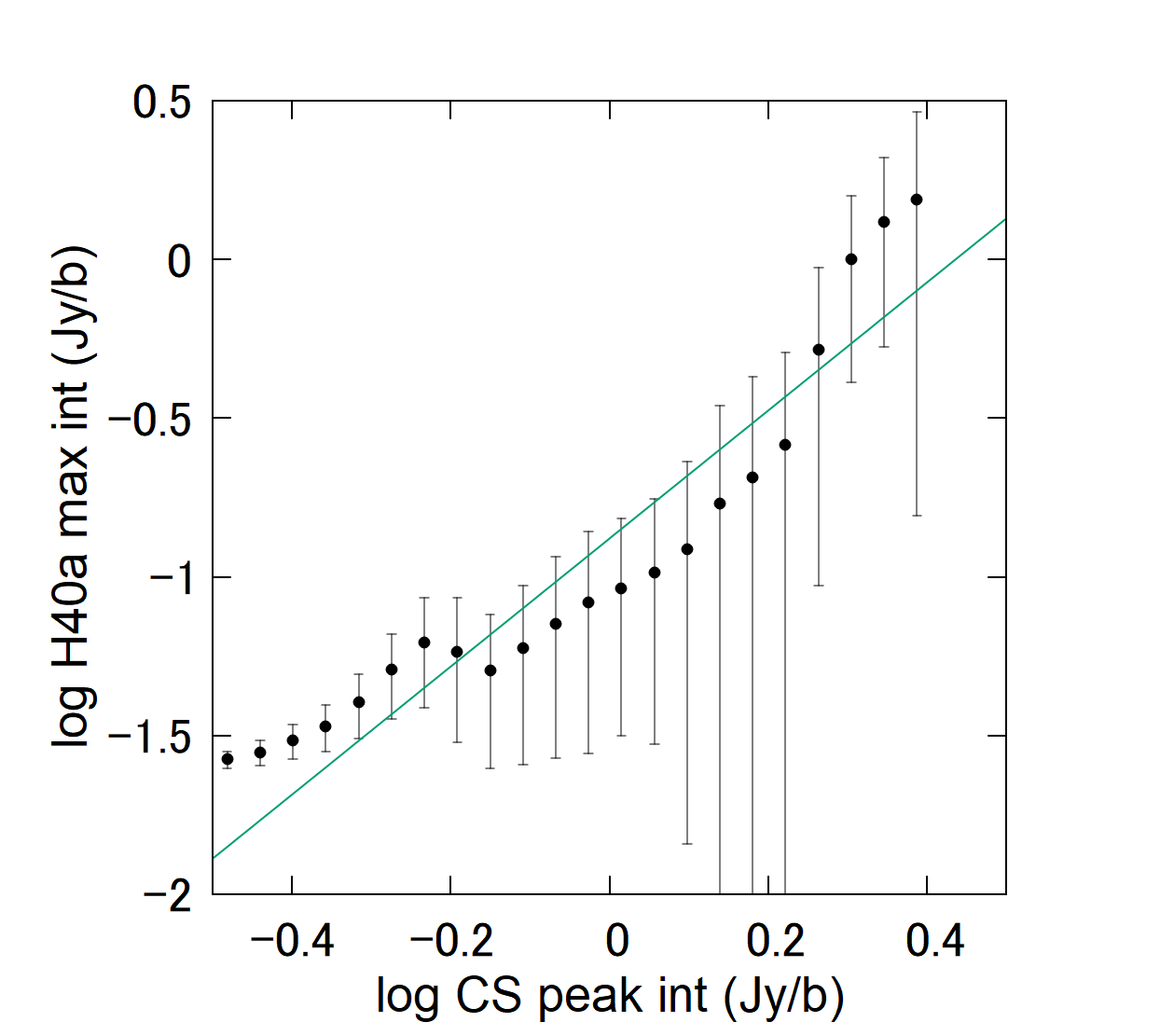} \\
\vskip -7cm {CMZ: on the sky \hskip 6cm CMZ: on the LVD}\\ 
\vskip 7cm
\end{center} 
\caption{Forward {FMR} in CMZ on the sky (top) and on the PVD (bottom). The lines are the least squares fit resulting in 
$\alpha=2.055\pm 0.044 $, $b=4.61342\pm 0.04103$ (top panel);
and 
$\alpha=2.01627\pm 0.1755 $; $b=-0.8800\pm 0.0419$ (bottom)
{Alt text: {FMR} law. }
}
\label{fig:sch.cmz.forward}   
\end{figure*}

Therefore, with the sacrifice of detecting faint HII regions, we employ $EM$ to construct an $EM$-\cs\ based {FMR} in order to obtain a more plausible star formation relation in the Galactic Center.
Figure \ref{fig:sch.cmz.forward} shows the result, which exhibits a good power-law relation with $\alpha=2.0$, as represented by the straight line resulting from least-squares fitting to the log-log plot using the increasing part of the plot at $I_{\rm CS21}\ge 3$ \Jbeam \kms and $I_{93.7GHz}\ge 0.001$ \Jbeam.
The fitting was obtained using the equation,
\be
\log {EM \over ({\rm pc~cm^{-6}})}= b + \alpha ~ \log {\Ics \over ({\rm Jy~beam^{-1}~km~s^{-1}})},
\label{eq:EMbyIcsii}
\ee
we obtain
$\alpha=2.055\pm 0.044 $
and
$b=4.613\pm 0.04$ (see also table \ref{tab:alpha}).

In the same way, we fitted the plot using \h40 peak intensity vs. CS peak intensity PVD, as shown in the bottom panel, by a function
\be
\log {I_{\rm H40,max} \over ({\rm pc~cm^{-6}})}= b + \alpha ~ \log {I_{\rm CS~peak} \over ({\rm Jy~beam^{-1}})},
\ee
and obtained $\alpha=2.016\pm 0.175 $
and
$b=-0.880\pm 0.042$.
Both the {FMR} indices, $\alpha$ on the sky and PVD, agree well with each other.
We conclude that the power law index of the forward {FMR} in the CMZ is $\alpha\simeq 2.0$.

\begin{table}[]
  \caption{
    The Schmidt-law index (slope) $\alpha$ fitted to the forward branches of the TT plots of CMZ  using continuum intensity and \cs integrated intensity on the sky and on the LVD using the peak intensities of \h40 abd \cs lines (figure \ref{fig:sch.cmz.forward})
   }
   \begin{tabular}{ccc}
\hline
\hline
Method   &  $\alpha$ &SFR coefficient $b$\\
\hline
TT on the sky  & $2.055\pm 0.044 $ & $4.613\pm 0.041$ \\
TT on the LVD  &$2.016\pm 0.175 $ & $-0.880\pm 0.042$ \\
\hline
\end{tabular}
   \label{tab:alpha}
\end{table}

\begin{figure}
\begin{center}       
\includegraphics[width=\lw]{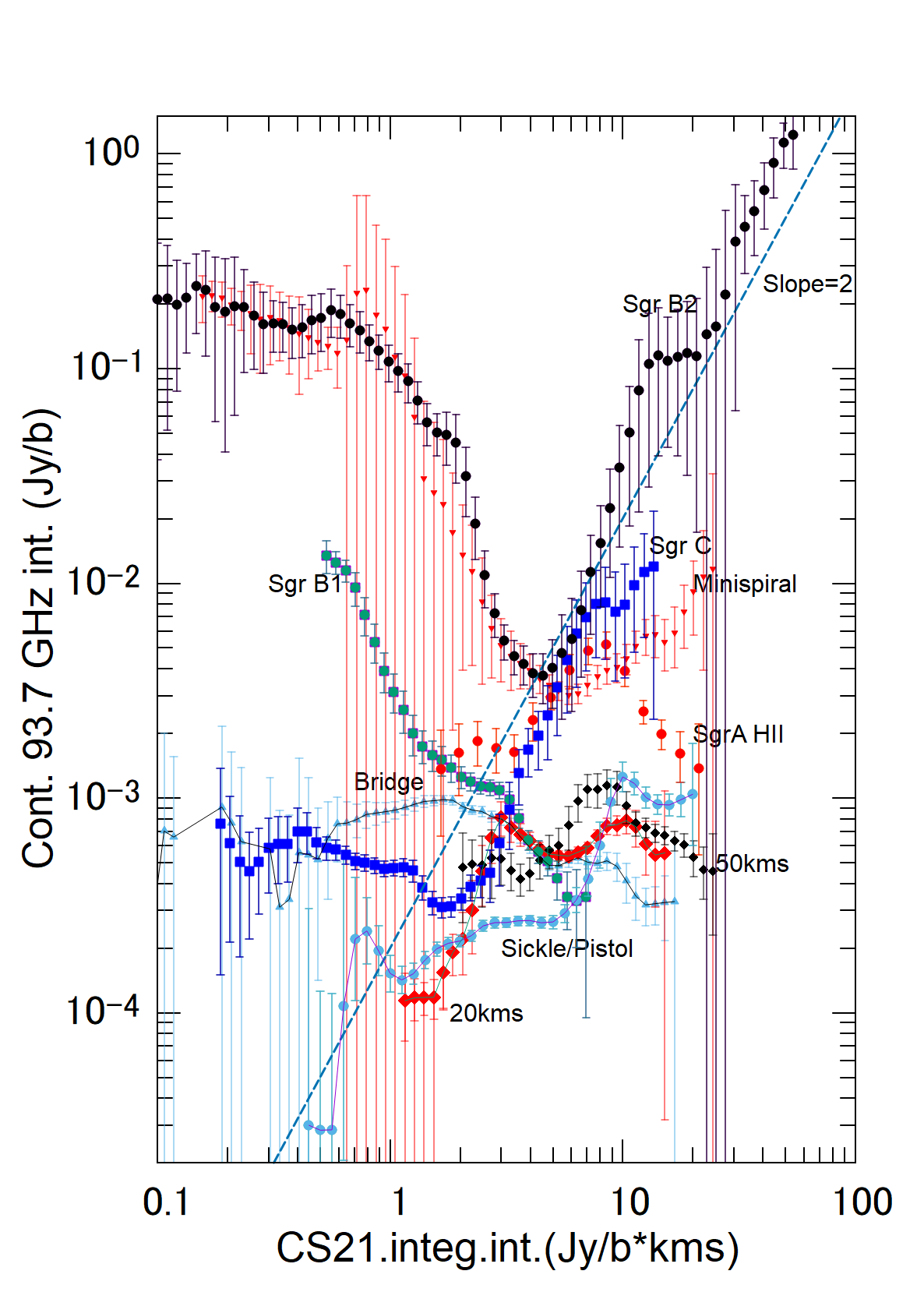}   
\end{center} 
\caption{Overlay of running averaged {FMR}s by 93.7 GHz continuum to CS21 integ. int. for various regions.
{Alt text: {FMR}s for various regions. }
}
\label{fig:sch.statis}   
\end{figure}

Figure \ref{fig:sch.statis} is a simultaneous plot of the running mean values presented in figure \ref{fig:sch.indiv} without error bars.
The straight line shows a relation with $\alpha=2$, as obtained for the EM-CS plot and \h40-\cs plot using PVD.
Although the absolute value varies from region to region, the increasing branches corresponding to the forward {FMR} are reasonably parallel to the $\alpha=2$ line.

\ss{{FMR} index $\alpha\simeq 2$ indicative of cloud collision trigger of star formation}

We have shown that the forward branches of the {FMR} in the CMZ, as well as in individual HII regions, have a common index value of $\alpha\simeq 2$.
This index (slope) \red{is consistent with the cloud and/or filament collision trigger of SF} in the CMZ.

This supports the pioneering finding of the cloud collision process in the Sgr B2 molecular cloud complex by the CO line observations with the Nobeyama 45-m telescope at $\sim 15'' (\sim 0.6~\epc)$ resolution 
\citep{1994ApJ...429L..77H}.
The collision scenario has also been suggested for the 20- and 50-\kms clouds 
\citep{
2015PASJ...67..109T,
2021PASJ...73S..91T}, 
but the present analysis was not sensitive enough to prove it in these clouds.

The cloud collision scenario is a natural consequence of the highly dynamical and turbulent circumstances in the Galactic Center 
\citep{
2019Natur.569..519K,
2019MNRAS.484.5734K, 
2019MNRAS.486.3307D,
2017MNRAS.469.2251R,
2022MNRAS.514L...1S,
2020MNRAS.499.4455T,
2024A&A...692A.216H}. 
In such circumstances, gravitational instability is suppressed due to strong shear motion.
High-velocity differential rotation in the deep gravitational potential of the CND also suppresses the regular instability \citep{2026PASJ...78..536S}.
Therefore, some external forces, such as collisions, may be required to compress a cloud to form stars.

This is in contrast to the $\alpha=1-1.5$ index generally observed in the disks of the Galaxy and spiral galaxies 
\citep{2009AJ....137..266F,
2015ApJ...809...87W,
2019A&A...622A..64B,
2021A&A...653A..63S,
2022ApJ...941..162E,
2017PASJ...69...19S, 
2017MNRAS.469.1647S,
2024PASJ...76L..15S},
indicative of stochastic star formation in steady giant molecular clouds due to self-regulating contraction by gravitational instability, where the Jeans time of the cloud is safely shorter than the dynamical timescale of galactic rotation.

\ss{CS-to-H$_2$ conversion factor, $X_{\rm CS21}$}

In order to represent the {FMR} in terms of the SFR and gas column density, we need to convert the observed \cs intensity into \htwo column density.
For this, we normalize the \cs\ intensity by that of the CO line emission well studied in the current CMZ studies.

The area-integrated CS-line intensity of CMZ on the sky is given by
\be
I_{\rm tot}= \int I_{\rm CS}dxdy=5.22\times 10^{3} ~[{\rm Jy ~beam^{-1}} ~\epc^2].
\label{eq:itot}
\ee
We then assume that this total intensity is proportional to the total molecular mass of $M_{\rm tot}=M_{\rm CMZ}=\gamma_{\rm gas} {10}^7\Msun$, which is $\gamma$ times the estimated molecular mass of the CMZ from the CO-to-H$_2$ conversion factor of 
$X_{\rm CO}=0.51\times 10^{20} {\rm H_2~cm^{-2} [K~km~s^{-1}]^{-1}}$ and the mean molecular weight of $\mu=1.4$
\citep{2022MNRAS.516..907S}.
Remembering that 1 \Jbeam = 26 K in our synthesized beam, we have a conversion relation between \htwo column density  and \cs integrated intensity as
\be
N_{\rm H_2}=\gamma X_{\rm CS} I_{\rm CS21},
\label{eq:xcs}
\ee
where 
\be
 X_{\rm CS} = 3.3\times 10^{22} ~\excsunit,
\ee
with $\gamma$ being a correction factor of the total molecular mass of CMZ in units of $10^7\Msun$. 

%%%%%%%%%%%%%%%%%%%%%%%%%%%%%%%%%%%%%%%%%%%%%%%%%%%%%%%
\ss{The SFR-$\Sigma_{\rm H_2}$ relation}
\label{ss:sfr-sigma}

The SFR is usually determined by the H$\alpha$ line luminosity \citep{1994ApJ...435...22K}.
Since the GC is almost totally opaque to the optical recombination lines, the radio recombination lines (RRL), which are optically thin, are an alternative to H$\alpha$.

We use the $EM$ based {FMR} given by equation (\ref{eq:EMbyIcsii}) to obtain the surface-SFR to surface-mass expression of the {FMR} given by equation \ref{eq:sch}.
First, we express the SFR in terms of the emission measure as
\be
{SFR\over(\Msun~\kpc^{-2}~yr^{-1})}
\sim \Gamma \times 7.7\times 10^{-6}
{EM \over({\rm pc~cm^{-6})}}  
\label{eq:sfrbyem}
\ee
where $\Gamma\sim 0.1$ is a correction factor defined by
\be
\Gamma= \gamma_{\rm cool}\gamma_{\rm disk}/\gamma_{\rm OB~mass}/\gamma_{\rm OB~Lum}/\gamma_{\rm UV}/\tau_6 \sim 0.1 
\ee
Here, 
\be\gamma_{\rm cool}=\Lambda(\Te)/10^{-23} {\rm erg~cm^{+3}~s^{-1}} \sim 0.1\ee is the correction for the cooling coefficient $\Lambda(\Te)$ at $\Te\sim 6000$ K 
\citep{
2016MNRAS.459..108S,
1976ApJ...204..290R,
2012ApJ...756..128F};
\be\gamma_{\rm disk} = b_{\rm disk}/a_{\rm disk}\sim 0.1\ee is the correction for the line of sight depth with $a_{\rm disk}$ and $b_{\rm disk}$ being the radius and half thickness of the disk, respectively, estimated from the latitudinal amplitude of the warped 120-pc molecular ring 
\citep{2022MNRAS.516..907S};
\be\gamma_{\rm OB~mass}=M_{\rm OB}/M_{\rm born~stars}\sim 0.1\ee is the ratio of OB to the total mass of newly born stars; 
\be\gamma_{\rm OB~lumi}=L_{\rm OB}/10^4\Lsun \sim 10\ee is the luminosity of the OB star in units of $10^4\Lsun$;
and
\be\gamma_{\rm UV}=L_{\rm HII}/L_{\rm OB}\sim 0.1\ee is the efficiency of UV photon absorption by the hydrogen gas, with $L_{\rm HII}$ as the cooling rate (luminosity) of the HII region; and 
\be\tau_6=\tau_{\rm OB}/10^6{\rm y}\sim 1\ee the lifetime of OB stars in units of $10^6$ y.

The surface mass density is calculated by
\be
{\Sigma \over \Msun~\epc^{-2}}
=\gamma_{\rm mol~mass} \gamma_{\rm disk} 
\times 1.9\times 10^{3} 
{I_{\rm CS21 integ.int}\over {\rm Jy ~beam^{-1} ~km~s^{-1}}}, 
\ee
where 
\be\gamma_{\rm mol~mass}=M_{\rm tot.mol.mass}/10^7 ~\Msun \sim 1\ee
is the correction factor for the total molecular gas mass of the CMZ related to intensity by equation \ref{eq:itot}. 

\begin{figure}
\begin{center}      
\includegraphics[width=\lw]{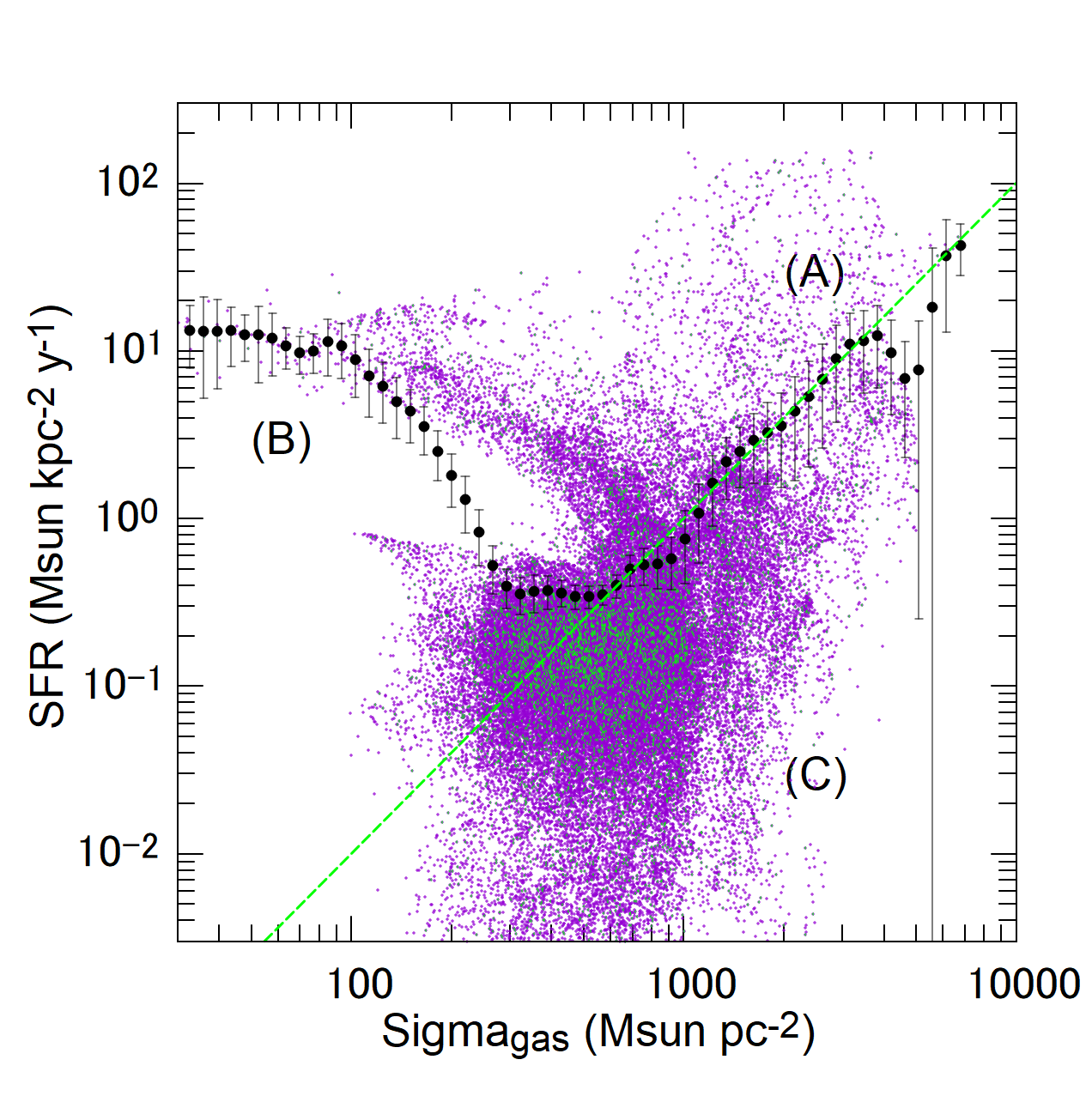}         
\includegraphics[width=\lw]{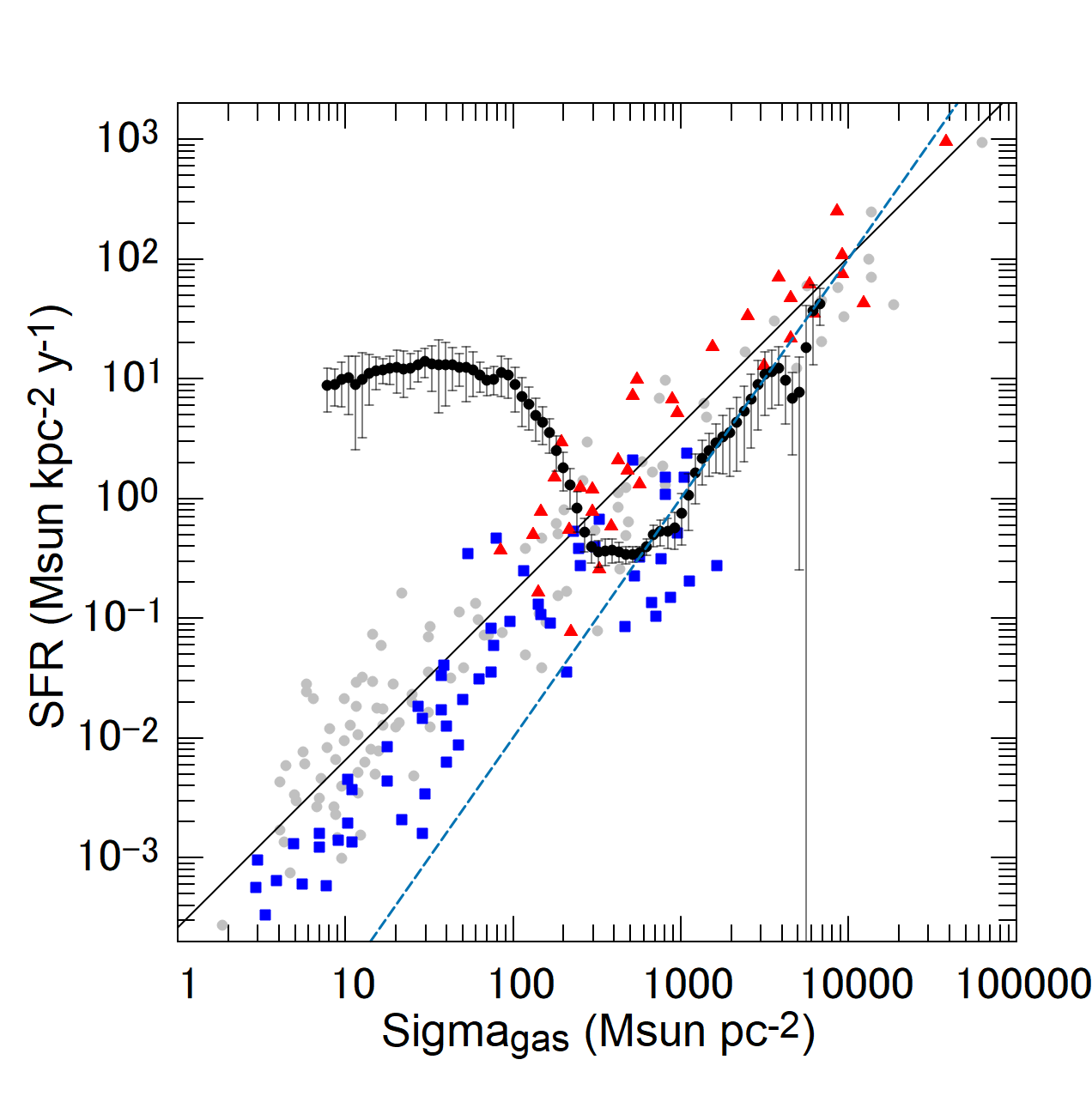}       
\end{center} 
\caption{[Top] The {FMR} for the CMZ fitted by region (A) with a slope of $\alpha=2.0$ by equation \ref{eq:sfr}, compared with [bottom] that for galaxies (grey dots and straight line with a slope of $\alpha=1.4$) 
\citep{1998ApJ...498..541K}, 
and normal galaxies (rectangles) and starburst (triangles), respectively 
\citep{2006PASJ...58..793K,
2005PASJ...57..733K}. 
The SF activity in CMZ is lower than that in galaxies and starbursts, while the slope is sharper at  $\alpha=2.0$.
{Alt txt: SFR for galaxies and CMZ.}}
\label{fig:sfr}   
\end{figure}

Using these formulations of the SFR and surface mass density of molecular gas, we re-plot the $EM$-based {FMR} in figure \ref{fig:sfr}. 
The forward branch can be fitted by a relation 
\be
{SFR\over \Msun~\ekpc^{-2}~{\rm y}^{-1}} \sim 1.0\times 10^{-6}\left(\Sigma \over \Msun~\epc^{-2}\right)^{2.0}.
\label{eq:sfr}
\ee
as shown by the dashed line in the figure.

\ss{Comparison with the current SF laws}

We compare the results with the SF laws for galaxies and starbursts 
\citep{
1998ApJ...498..541K,
2006PASJ...58..793K,
2005PASJ...57..733K}.
We find that:
\begin{itemize}
\item SFR in the forward branch in region (A) of the CMZ is lower than that for starbursts by a factor of 2 to 3, but it approaches the starburst values at the high end due to the steeper slope.
This means that Sgr B2 may be regarded as a local starburst site, while the entire CMZ is rather quiet.

\item The reverse branch of region (B) for post-SF sites runs distinctly displaced from the {FMR} for galaxies toward lower gas density.
This branch has been detected for the first time in the present work due to the resolved {FMR}.

\item Region (C) stands for the background gas of the CMZ, where SFR is lower than that expected from the {FMR} of normal galaxies.

\end{itemize}

{{\ss{{FMR} by sub-pc resolution}
One notable finding in the present analysis is that the {FMR} holds at a sub-parsec resolution, here at $2''.45 (0.097~\epc)$, which has already resolved the major clouds \red{on the sky}.
This means that the relation arises not only from the two dimensional spatial correlation between the HII regions and clouds projected on the Galactic disk, but also from the correlation between quantities integrated along the lines of sight, as illustrated in figure \ref{fig:illust.2D3d}.

 We emphasize that the CMZ size is on the order of 100-200 pc, which is smaller than a single pixel size of the current {FMR} works of galaxies. However, the CMZ is obviously not a single cloud, but it contains various SF regions enclosed by molecular clouds with highly localized dense clumps.
 Our sub-pc resolution analysis will also provides insights into such a localized SF activity.

Trivially, we do not intend to determine the Schmidt-Kennicutt law at kpc scale studied so far in galaxies. 
Instead, we aim to examine the dependency of the local SFR in the CMZ on the local gas density using the {FMR}.
 In this context, we point out that a higher-resolution Schmidt-law study has been attempted recently to resolve the spiral arms of nearby galaxies, obtaining a steep index of $\alpha\sim 1.85$ \citep{2026ApJ..1008..198C}, close to our result in CMZ.

\red{This situation contrasts with the 2D (face-on) {FMR} obtained for the low inclination disk of the spiral galaxy M33, where the {FMR} breaks down at scales smaller than the typical size of GMCs, $\sim 80$ pc \citep{2010ApJ...722L.127O}.
This result is consistent with the scale dependence of the molecular gas depletion around HII regions
\citep{2010ApJ...722.1699S,2014MNRAS.440.3370K,2014MNRAS.439.3239K,2022MNRAS.516.3006K,2023ASPC..534....1C}.}

{However, if the same galaxy is observed at a larger inclination, the GMC and HII regions will overlap on the lines of sight.
This will lead to a similar 3D Schmidt relation to that obtained for the CMZ, which is nearly edge on but is sufficiently thick compared to the observing beam.
Therefore, in more inclined or edge-on galaxies, the break down will be eased or disappear due to a practical smoothing along the line of sight, as illustrated in figure \ref{fig:illust.2D3d}, and the law will work using resolved $TT$ plots.}

\red{Finally, we comment that the present analysis does not represent a 3D sub-pc variation of the SF law, but we showed that the law works in the analysis using the sub-pc resolution data from high-resolution observations.
Namely, the "resolution of Schmidt law" in this paper is equal to the size of each region of the plots, from $\sim 10$ pc scale of the individual SF regions to $\sim 100$ pc scale of the entire CMZ.}

\begin{figure}
\begin{center}    
\includegraphics[width=\lw]{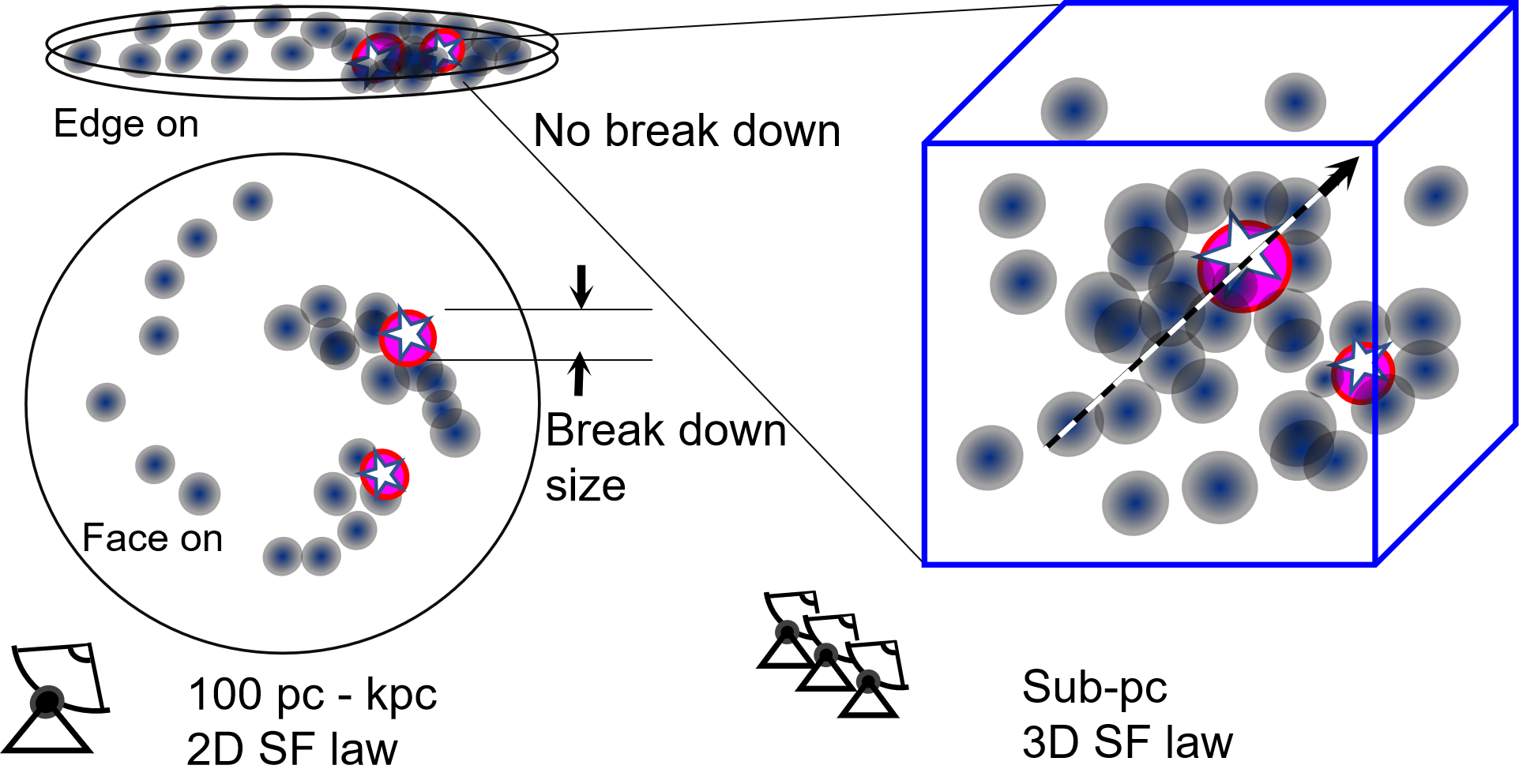}  
\end{center} 
\caption{{3D {FMR} of the CMZ (right box), which resolves one single pixel of the current 2D works for galaxies. 3D analysis also applies to edge-on disk (left).
{Alt text: 2D and 3D {FMR}s. }
}}
\label{fig:illust.2D3d}   
\end{figure}

%%%%%%%%%%%%%%%%%%%%%%%%%%%%%%%%%%%%%
\section{Discussion}

\ss{Uncertainty of SFR-$\Sigma_{\rm H_2}$ diagram}

The accuracy of the SFR-$\Sigma_{\rm H_2}$ relation ({FMR}) depends directly on the number of correction factors $\gamma_i$.
Therefore, the relation given by equation (\ref{eq:sfr}) is uncertain to an order of magnitude.
This situation also applies to any current studies of the KS laws in the literature.
Moreover, the present work uses pure radio data from the same telescope and in the same wave band, while other contemporary studies use optical (H$\alpha$) and radio (molecular line) observations from different telescopes in a hybrid manner 
\citep{2012ARA&A..50..531K}.
This means that the discussion comparing our results with the current {FMR} analysis for galaxies and starbursts is still not conclusive; hence, figure \ref{fig:sfr} may be considered provisional, and a more precise determination of the coefficients will be necessary for further quantitative discussions.

Below, we provide some possible considerations regarding the interpretation of the ACES SF diagram.

\ss{On-going SF region (A) with forward {FMR}}

The forward branch (A) of the CMZ is almost entirely attributed to the active star formation and dense molecular gas in Sgr B2, as shown in figure \ref{fig:sch.statis}.
This branch (A) aligns slightly below the SK law for starburst galaxies, as shown in figure \ref{fig:sfr}.
Therefore, Sgr B2 is an active star formation region comparable to that of disk-averaged starburst activity.
However, this does not mean that the entire CMZ is active; the SF activity is strongly localized to Sgr B2, while the other regions are generally quiet, comparable to or less than those in normal galaxy disks.
This is consistent with the currently reported low overall SF activity in the CMZ 
\citep{
2022MNRAS.516..907S,
H2023}.
The steep {FMR} index $\alpha=2.05\pm 0.04$ (table \ref{tab:alpha}) \red{is consistent with} the cloud-collision mechanism for the trigger of SF 
\citep{1994ApJ...429L..77H}.

\red{\ss{Inverse {FMR} branch: Shadow or cloud depletion by HII erosion}}

{A possible cause of the inverse {FMR} branch found in Sgr B2 North (figures \ref{fig:sch.cmz} -- \ref{fig:B2vsC} ) and the Minispiral (figure \ref{fig:sch.indiv}) is the absorption of the background bright HII continuum emission by the CS cloud in front of the continuum source.
This branch does not appear in the plot using the transparent HNCO (4--3) line as shown in figure \ref{fig:B2vsC}.
This particular feature appears only when the molecular cloud is located in front of the HII region and the continuum emission is strong enough as well, while the molecular line from the cloud beyond the HII region is not affected.
Statistically, half of the CS emission on the same line of sight to the HII region is affected by this effect.
This may have caused an artifact shift of the {FMR} branch toward left by a factor of 1/2, while the shape of the branch, hence the index $\alpha$ does not vary.}

{An alternative mechanism to create the inverse branch is the erosion and/or depletion of molecular clouds by expanding HII regions, as schematically modeled in figure 
\ref{fig:modelerosion}. 
In this case the branch appears even in a plot using a transparent line, which is in fact recognized as a faint inverse branch in the continuum-HNCO plot in figure \ref{fig:B2vsC}.
A similar inverse behavior is also expected in the absorption case.}
Since the inverse feature appears in relatively small areas in the analyzed regions, we neglect the effect as a whole to study the forward branch. 

A detailed analysis of backlight-absorption and erosion/depletion effects would be an interesting subject not only for Sgr B2 but also for general Schmidt-law studies, including those for the Milky Way disk and galaxies.
\red{In this context, we point out that this reverse FMR branch may represent a resolved behavior of the depletion process of molecular clouds, observed as the "tuning fork" for increasing/decreasing H$_\alpha$-to-CO intensity ratio with increasing resolution (decreasing aperture) towards HII regions/molecular clouds
\citep{2022MNRAS.516.3006K,2023ASPC..534....1C}. 
}

\begin{figure}

\begin{center}       
\includegraphics[width=.8\lw]{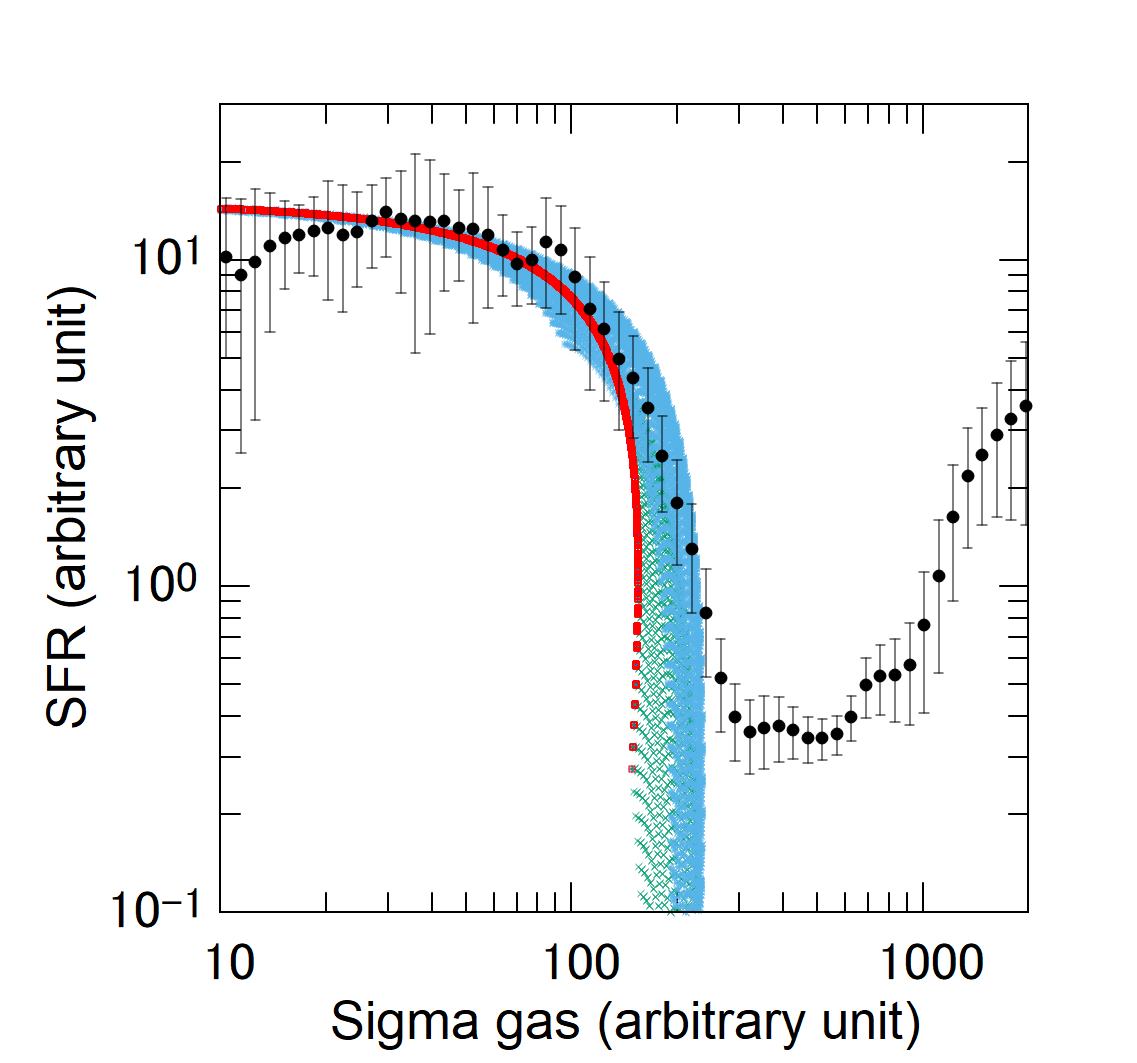}  \\
\vskip -4.cm ~~~~~~\includegraphics[width=0.2\lw]{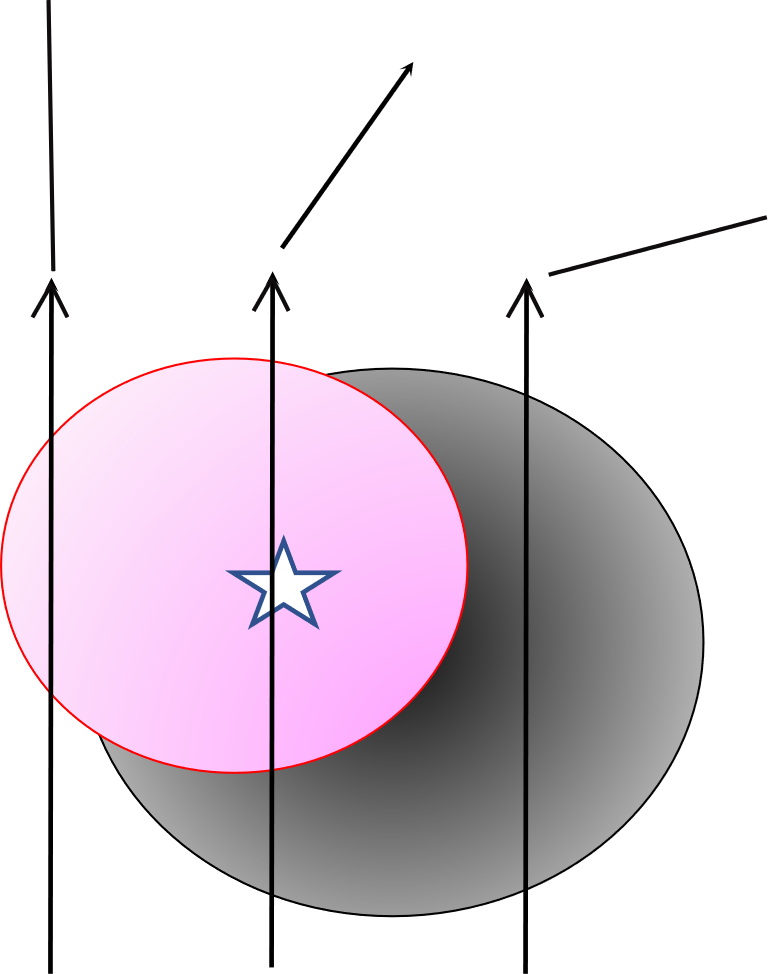} ~~~~~~~~~~~~~~~~~~~~~~~~~~ \\ 
\vskip 2cm
\end{center} 
\caption{A simple model for the inverse {FMR} branch for a molecular cloud eroded by an HII region, compared with the observation for the CMZ (in arbitrary axis scalings).
Insertion illustrates the lines of sight and corresponding positions of the branch. The red line represents a case for a concentric HII region.
{Alt txt: Simulation of inverse {FMR} branch.}}
\label{fig:modelerosion}   
\end{figure}  

\ss{Molecular reservoir (C) with low or zero SFR }
\label{regionC}

As demonstrated in figure \ref{fig:sfr}, the SFR in the basic molecular region (C) of the {FMR} is an order of magnitude lower than that in normal galaxies and starbursts.
This means that the efficiency of SF in the CMZ is generally lower compared to that in galaxies and starbursts.

The {FMR} can be used to estimate the mass fraction of the molecular gas that is currently being used for star formation by calculating the fraction of gas mass in the forward and reverse branches of the {FMR} compared with the remaining majority of gas content.
We divide the {FMR} into three areas, A, B and C as shown in figure \ref{fig:sch.cmz}: 
Region A is the on-going SF block with $I_{\rm CS}\ge 4$ \Jbeam \kms and $I_{\rm cont}\ge 0.003$ \Jbeam;
region B is CS line-absorbed region against background HII continuum emission with  $I_{\rm CS} < 4$ \Jbeam \kms and $I_{\rm cont} \ge 0.003$ \Jbeam;
and region C is the non-SF block with  $I_{\rm cont} < 0.003$ \Jbeam.
We then calculate the integrated intensity 
\be J_{\rm CS}=\Sigma I_{\rm CSdxdy} \ee 
in each block, where $dx=dy=0''.5~ R_0=0.02$ pc are the pixel sizes of the used map.

The calculated result is listed in table \ref{tab:Massfraction} for the conversion factor obtained in the previous section.
It is emphasized that the mass fraction of molecular gas directly related to star formation in the CMZ is extremely low at $\sim 2$ \% of the total molecular gas.
Conversely, the basic (as well as pre-SF) molecular gas in region (C) dominates the CMZ with a mass fraction as high as 98\%.
\red{
This behavior of FMR is in agreement with the decrease of the apparent star formation efficiency (H$_\alpha$-to-CO intensity ratio) with increasing resolutions (smaller scales) as observed in galaxies
\citep{2022MNRAS.516.3006K,2023ASPC..534....1C}.
}

\begin{table}[]
    \caption{{Mass fraction of molecular gas in (A) the forward FMR branch, (B) inverse branch, and (C) non-SF branch. }}
    \label{tab:Massfraction}
    \centering
    \begin{tabular}{cccc} 
    \hline \hline
Branch, property &CS integ. int. & Fraction &Mass\\
&{\tiny pc$^2$\Jbeam\kms}&\% &$\Msun$\\ 
\hline  
(A) On-going SF site&0.994E+02&     1.90 & 1.9E+5\\
(B) CS shadow, &0.246E+02  &   0.47 & 4.7E+4\\
depleted clouds\\
(C) Non SF reservoir & 0.510E+04  &  97.64 & 9.8E+6\\
\hline
Total& 0.522E+04  & 100.00 & 1.0E+7$^\dagger$\\

         \hline
    \end{tabular}\\
    $\dagger$ Half of the total mass of CMZ from CO-line measurement for a wider area.
\end{table}   

\ss{ACES SF law: generalized {FMR} }

The majority of the molecular clouds spend their lifetimes in region (C) as pre-SF clouds. By collision or self-gravitational instability, a small fraction of the clouds is forced to form stars in region (A), creating the forward branch.
This branch may mimic the main sequence of stellar evolution.

The ACES diagram is applicable to any interstellar region and galaxy, with an arbitrary resolution; here of 0.1 pc. This contrasts with current KS law analysis, which applies to smoothed data ranging from approximately 100 pc to kpc scales.
A paradigm shift in Schmidt's law may be necessary, where we can trace the evolutionary trajectory of SF from the fundamental cloud phase (C), which accounts for 98\% of the total gas, to the ongoing star-forming stage (A), which accounts for about 2\%.

{\ss{TT plots using different molecular lines}
We have shown the usage of the $TT$-plot method to analyze the relationship among different molecular lines. The ACES survey provides an ideal data set to produce such plots for various interesting molecular lines. In the appendix, we present some examples of such plots for the representative lines. As typical usage, we present plots of photo-dissociated regions (PDR) and shocked molecular gas using HCO+ and SiO lines.
}

\section{Summary}
\label{summary}

We have presented $TT$ plots of the 93.7 GHz continuum intensity against \cs-line intensity of the CMZ, which we call the \red{FMR or the ACES SF diagram}. 
The plots are categorized into three regions: 
(A) Forward branch showing {FMR} with a positive power law index of $\alpha\sim 2$ indicating active star formation. 
(B) Inverse branch caused by self and backlight continuum absorption. 
and (C) Non-SF (basic) clouds without correlation with star formation regions that dominate the CMZ.

We also applied the $TT$ analysis to individual SF regions and found that Sgr B2 contains both type (A) indicating on-going SF and (B) showing a fraction with back-light absorption and/or cloud erosion by HII regions;
Sgr B1 is dominated by the inverse branch (B); and
Sgr C is controlled by the forward branch (A), showing an on-going SF region, although the intensity of the SFR is mild.

We then constructed an $EM$-based {FMR} and compared it with the Schmidt-Kennicutt relations for normal galaxies and starbursts.
We find that the SFR for the forward-branch of the {FMR} of the CMZ, mostly attributable to Sgr B2, is on average a factor of two lower than, but comparable at the high end to that of the starbursts, while the SFR of the entire CMZ is comparable to or lower than that of normal galaxy disks.
The overall {FMR} index is as steep as $\alpha=2$,  \red{consistent with cloud collision trigger of star formation in the CMZ}.

%\section*{Supplementary data} 
\scriptsize{
\begin{ack}
This paper makes use of the following ALMA data: ADS/JAO.ALMA\#2021.1.00172.L. 
ALMA is a partnership of ESO (representing its member states), NSF (USA) and NINS (Japan), together with NRC (Canada), MOST and ASIAA (Taiwan), and KASI (Republic of Korea), in cooperation with the Republic of Chile. The Joint ALMA Observatory is operated by ESO, AUI/NRAO and NAOJ.
 The data analysis in this paper was performed at the Astronomical Data Center of the National Astronomical Observatories of Japan.\\
Y.S. and K.K. acknowledge support from JSPS KAKENHI Grant Number JP24H00004 and JP23K20035\\
%KK acknowledges the support by JSPS KAKENHI Grant Numbers JP23K20035 and JP24H00004. 
%
C.B. acknowledges  funding  from  NSF under Award  Nos. 2108938, 2206510, and CAREER 2145689, as well as from the National Aeronautics and Space Administration through the Astrophysics Data Analysis Program under Award ``3-D MC: Mapping Circumnuclear Molecular Clouds from X-ray to Radio,” Grant No. 80NSSC22K1125.\\
A.G. acknowledges support from the NSF under AAG 2206511 and CAREER 2142300.\\
X.L. acknowledges support from the Strategic Priority Research Program of the Chinese Academy of Sciences (CAS) Grant No.\ XDB0800300, the National SKA Program of China (2025SKA0140100), the National Natural Science Foundation of China (NSFC) through grant Nos.\ 12273090 and 12322305, and the National Key R\&D Program of China (No.\ 2022YFA1603101).\\
D.R-V acknowledges the financial support of DIDULS/ULS, through the project PR2653856.\\
J.W. gratefully acknowledges funding from the National Science Foundation under Award Nos. 2108938 and 2206510.\\
C.F.~acknowledges funding provided by the Australian Research Council (Discovery Projects DP230102280 and DP250101526), and the Australia-Germany Joint Research Cooperation Scheme (UA-DAAD).
%
%A.S.-M.\ acknowledges support from PID2023-146675NB-I00 (MCI-AEI-FEDER, UE) grant funded by MCIN/AEI/10.13039/501100011033 and by the European Union `Next GenerationEU’/PRTR, as well as the program Unidad de Excelencia María de Maeztu CEX2020-001058-M, and by the MaX-CSIC Excellence Award MaX4-SOMMA-IC.\\
Q.D.W.\ acknowledges support from NASA via grant GO3-24120X.\\
%J.K. is supported by the Royal Society under grant number RF\textbackslash ERE\textbackslash231132, as part of project URF\textbackslash R1\textbackslash211322\\
%Part of this research was carried out at the Jet Propulsion Laboratory, California Institute of Technology, under a contract with the National Aeronautics and Space Administration (80NM0018D0004). D.C.L. acknowledges financial support from the National Aeronautics and Space Administration (NASA) Astrophysics Data Analysis Program (ADAP).\\
%We thank the anonymous referee for reviewing the manuscript.
%
Part of this research was carried out at the Jet Propulsion Laboratory, California Institute of Technology, under a contract with the National Aeronautics and Space Administration (80NM0018D0004). DCL acknowledges financial support from the National Aeronautics and Space Administration (NASA) Astrophysics Data Analysis Program (ADAP).
\end{ack}
  
%\section*{Funding}
 %This research was supported by ...  
 
\section*{Data availability} 
The interferometer data were taken from the survey data from ALMA cycle 8 Large Program "ALMA Central Molecular Zone Exploration Survey" (ACES, 2021.1.00172.L).
% Sample Data Availability Statements 
% https://academic.oup.com/pages/open-research/research-data#Data%20Availability%20Statements
 
\section*{Conflict of interest}
The authors declare that there is no conflict of interest.

%%%%%%%%%%%%%%%%%%%%%%%%%%%%%%%%%%%%%%%
\begin{appendix}
\section{{Scatter (TT) plots of various pairs of molecular lines}}

We present TT (scatter) plots for CMZ between various molecular lines that may potentially be useful for further studies of interstellar physics and chemistry in the CMZ.
Figure \ref{fig:ttmatrix} shows the combination of the lines in the used data set.
Figure \ref{fig:ttmolmol} shows the individual plots corresponding to figure \ref{fig:ttmatrix}, but only for viewing on a computer monitor screen using the zoom tool.

\begin{figure}
\begin{center}       
\includegraphics[width=\lw]{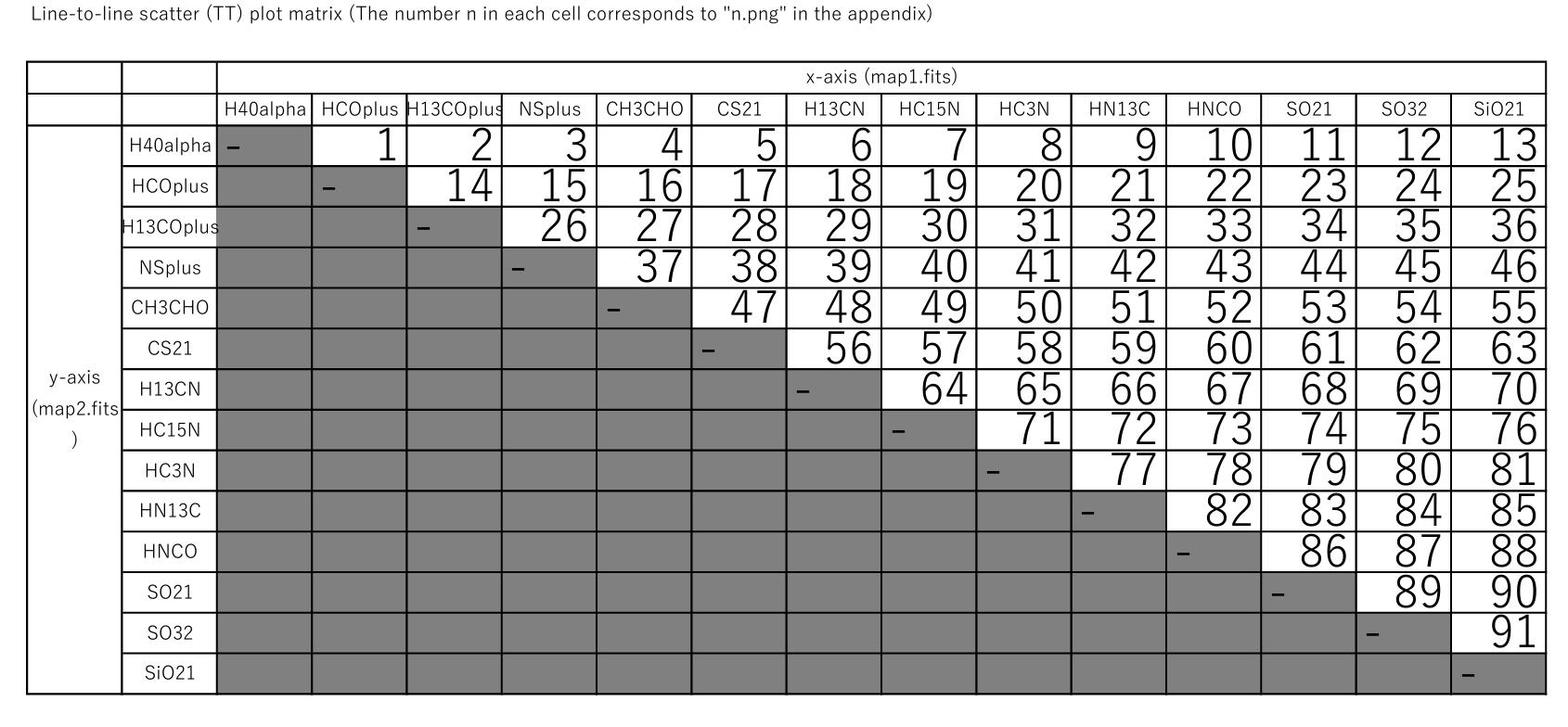} 
\end{center} 
\caption{Matrix of TT plots between various molecular lines  
{Alt txt: TT plots for various molecular lines.}}
\label{fig:ttmatrix}   
\end{figure}

\begin{figure*}
\begin{center}   
\includegraphics[width=\lw]{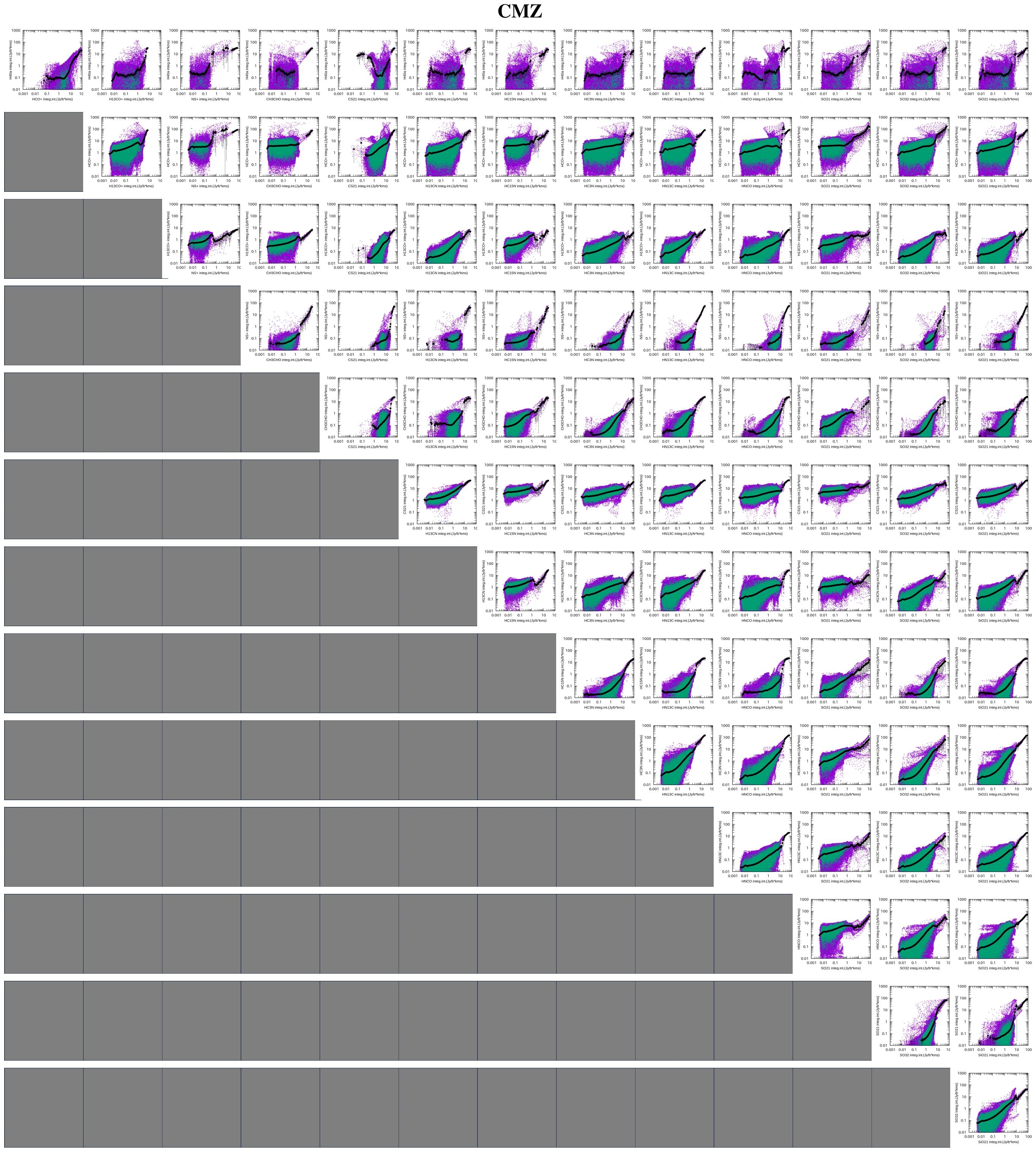}
\end{center} 
\caption{TT matrix for various molecular lines in the CMZ.
{Alt txt: TT plots for various molecular lines.}}
\label{fig:ttmolmol}   
\end{figure*}

\section{TT plots using different molecular lines}

This section describes TT plots among different molecular lines, although it is not directly related to the {FMR} analysis. We also present discussions of photo-dissociated regions (PDR) and shocked molecular gas using HCO+ and SiO lines.

\ss{TT between continuum and molecular lines}

We have so far used the \cs\ line to sample relatively extended clouds because of its higher intensity compared to the other lines.
Here, we compare the {FMR} with those created using different lines to examine how the plot behaves depending on the molecular species.
Figure \ref{fig:sch.lines} shows plots of 94 GHz continuum intensity against six different molecular line integrated intensities from ACES with the same array configuration as the \cs\ line.

Generally, the horizontal scatter decreases  with the mean intensity of the plots, such that the \cs line shows the tightest distribution and the SO($J=2-1$) line the broadest.
The forward branch is observed in all the panels with $\alpha\sim 2$ for CS, H$^{13}$CN, and SiO, whereas the HCO$^+$ line shows a shallower index with $\alpha \sim 1.5$.
We also note that this line does not show the reverse {FMR} branch.

Figure \ref{fig:line.line.hcop} shows a comparison between different molecular lines.
The plot of H$^{13}$CO vs. CS~(2--1) lines shows a linear correlation with $\alpha=1$, indicating that both represent the same molecular gas.
{We also present TT plots between more molecular lines in figures \ref{fig:ttmatrix} and \ref{fig:ttmolmol} for reference, which will be used in a separate paper in preparation discussing the molecular line properties.}

{\ss{Shocked molecular gas by SiO $(2-1)$ line}
SiO (J=2--1) line is known to be the tracer of shocked molecular gas 
\citep{2020MNRAS.499.4918A,
2026ApJS..286...33T}.
The 93.7 GHz continuum to SiO intensity plot in figure \ref{fig:sch.lines} exhibits a clear forward branch similar to those in the other line plots.
However, a notable point in this plot is the distinctly steeper slope with an index as large as 
$\alpha  =2.81 \pm0.04$ as indicated by the green straight line.
This may indicate that a cloud collision or a supersonic expansion of the HII region causes the shock wave to trigger the star formation.
}

\begin{figure*}
\begin{center}  
\includegraphics[width=\lw]{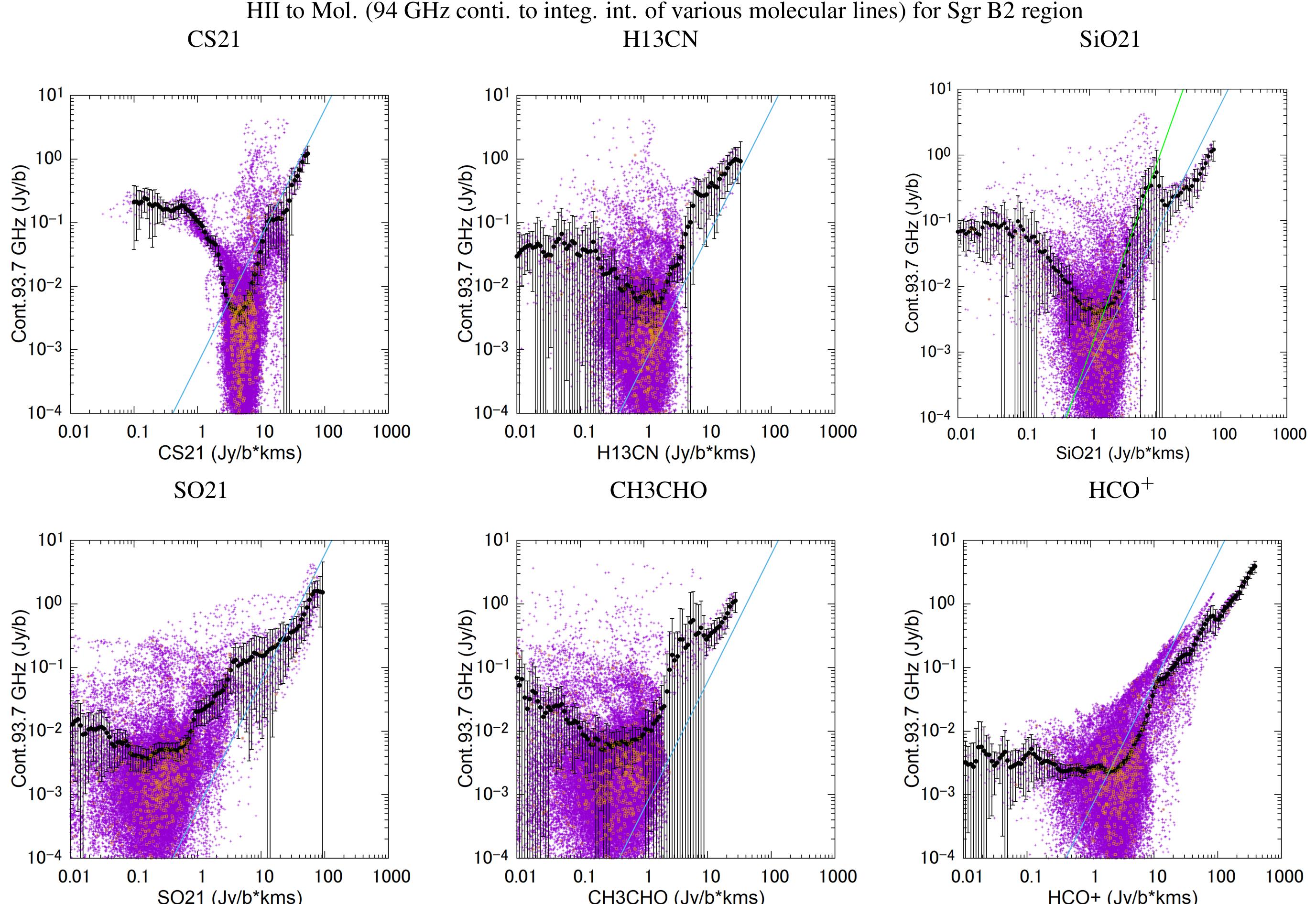}
\end{center} 
\caption{{FMR}s (ACES SF diagrams) between 93.7 GHz continuum and integrated intensity of six different molecular lines for the Sgr B2 region. The straight line indicates a power law with index 2 for reference. {(TT plot matrix for full comparison is given in Appendix for further usage, which are not directly used in this paper.)}
{Alt text: {FMR}s by different molecular lines. }
}
\label{fig:sch.lines}   
\end{figure*}  
\begin{figure*}
\begin{center}   
\includegraphics[width=\lw]{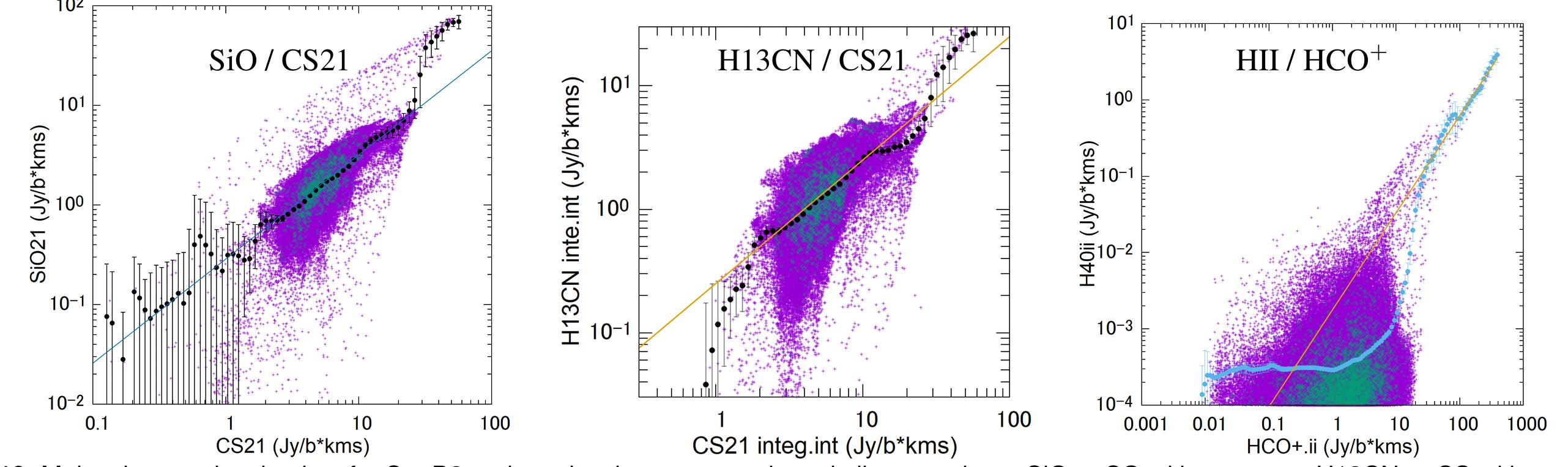}
\end{center} 
\caption{Molecule to molecule plots for Sgr B2 region, showing an approximately linear regions:
SiO to SO with $\alpha=1.05$, H13CN to CS with $\alpha=1$, and \h40 to H13CN with $\alpha \sim 1.2$.
 {(TT plot matrix for full comparison is given in Appendix.)}
{Alt text: TT plots by different molecular lines. }
}
\label{fig:line.line.hcop}   
\end{figure*}  

\ss{Photo-dissociation region (PDR) by HCO$+$ line}

The HCO$^+$ intensity plotted against CS~(2--1) intensity does not show a linear correlation and instead resembles that of the continuum vs. CS~(2--1) with $\alpha\sim 1.4$.
This may indicate that HCO$^+$ behaves similarly to the continuum and \h40 emissions, tracing ionized gas, as HCO$^+$ is considered a tracer of PDR (photo-dissociation region).
The \hcop emission likely traces warm UV-illuminated surfaces of molecular clouds, while CS traces denser, colder, better-shielded regions, and \h40 traces hotter and more extended ionized gas expanding outward.
The shallower $\alpha\sim 1.4$ index may be explained if the HCO$^+$ line comes from the PDR of the surfaces of more compact and strongly bound molecular clouds due to self gravitation.
HCO$^+$ usually has high opacities and can even be self-absorbed in the GC, so it could have an impact on its integrated intensity, making it more correlated to the molecular gas rather than to the HII region.

In figure \ref{fig:line.line.hcop} we compare the TT plots of \hcop and \h40 integrated intensities against \cs.
In figure \ref{fig:ttpdr} we show TT plots for HCO$^+$ against \cs integrated intensity for the central region of Sgr B2, the Minispiral, and Sgr C.   

The diagrams show that \hcop intensity is about two orders of magnitude higher than \h40, suggesting that \hcop and \cs may be a promising set for the SF analysis. 
However, \hcop and \h40 are not linearly correlated, as shown in the right panel of figure \ref{fig:line.line.hcop}.
Also, the HCO$^+$-to-\cs plots exhibit a shallower or more linear slope, as a natural consequence of the closer association of \hcop with the molecular gas.

\begin{figure*}
\begin{center}    
\includegraphics[width=.8\lw]{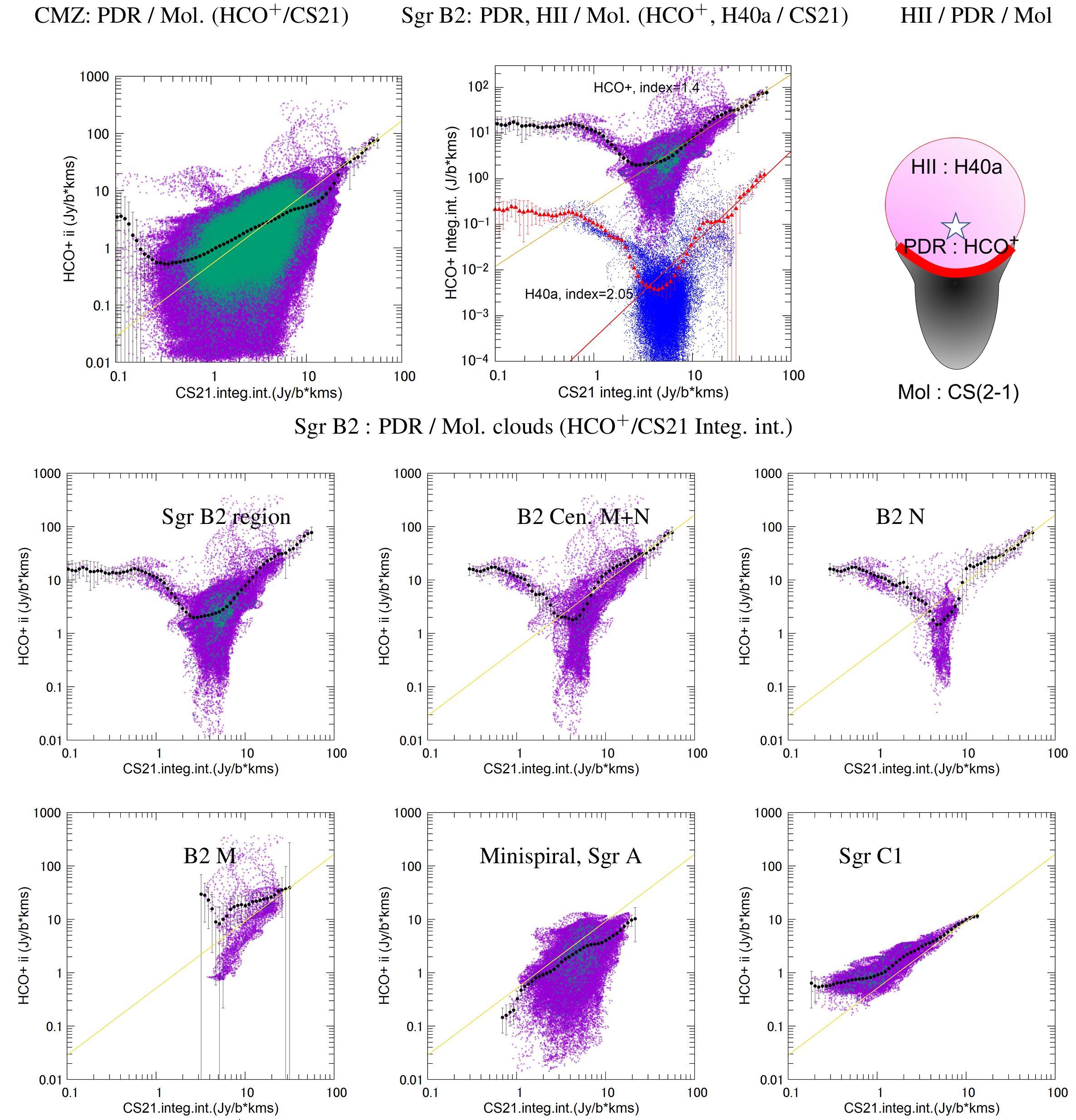}
\end{center} 
\caption{[Top panels] TT plots for \hcop (PDR) and \h40 (HII region) lines in the Sgr B2 region against \cs integrated intensity. Fitted slopes are $\alpha=1.4$ and 2.5, respectively. 
[Middle and bottom panels] TT plots of HCO+ vs CS21 in the central region of Sgr B2, the Minispiral, and Sgr C.
{Alt text: TT plot for PDR and HII regions. The straight lines indicates slope $\alpha=1.4$}
}
\label{fig:ttpdr}   
\end{figure*}  

\end{appendix}
\end{document}